\pdfoutput=1
\documentclass[12pt]{article}
\usepackage[margin=1in]{geometry}
\usepackage{amsmath,amssymb,amsthm}
\usepackage{booktabs}
\usepackage{array}
\usepackage{threeparttable}
\usepackage{graphicx}
\usepackage{caption}
\usepackage{setspace}
\usepackage{natbib}
\usepackage{xcolor}
\usepackage{float}
\usepackage{rotating}
\usepackage{enumitem}
\usepackage[hidelinks]{hyperref}
\hypersetup{pdftitle={Sorting Out the Weakest Link: Demand Sorting and the Market Value of Jagged AI Capabilities},pdfauthor={Yukun Zhang and Qiqi Xu}}
\usepackage{microtype}
\usepackage{lmodern}
\usepackage[T1]{fontenc}
\usepackage{iftex}
\ifPDFTeX\input{glyphtounicode}\pdfgentounicode=1\fi % searchable, extractable text under pdfLaTeX
\usepackage[section]{placeins}
\newtheorem{proposition}{Proposition}
\newcommand{\NModelsAA}{769}
\newcommand{\NFull}{261}
\newcommand{\NPriceObs}{2592}
\newcommand{\NPriceModels}{226}
\newcommand{\NLabs}{29}
\newcommand{\NMonths}{15}
\newcommand{\RhoH}{1.88}
\newcommand{\RhoHlo}{0.77}
\newcommand{\RhoHhi}{3.84}
\newcommand{\PrHge}{0.92}
\newcommand{\RhoHfree}{3.65}
\newcommand{\RtwoAdd}{0.223}
\newcommand{\RtwoMin}{0.061}
\newcommand{\RtwoCD}{0.197}
\newcommand{\RtwoFree}{0.335}
\newcommand{\KmRho}{1.59}
\newcommand{\KmRhoSe}{0.61}
\newcommand{\RaceMin}{\ensuremath{-}0.30}
\newcommand{\RaceMinSe}{0.11}
\newcommand{\RhoD}{1.39}
\newcommand{\RhoDlo}{\ensuremath{-}0.64}
\newcommand{\RhoDhi}{4.32}
\newcommand{\AlphaD}{\ensuremath{-}0.38}
\newcommand{\AlphaDse}{0.13}
\newcommand{\NDem}{5375}
\newcommand{\NDemModels}{107}
\newcommand{\RhoDcf}{2.17}
\newcommand{\FDcf}{1.6}
\newcommand{\RhoDfam}{1.01}
\newcommand{\RhoDfree}{11.12}
\newcommand{\RhoDols}{0.98}
\newcommand{\DemMzero}{2025-09}
\newcommand{\DemMone}{2026-10}
\newcommand{\NBoot}{200}
\newcommand{\NA}{12}
\newcommand{\RhoTau}{\ensuremath{-}0.18}
\newcommand{\RhoTaulo}{\ensuremath{-}8.97}
\newcommand{\RhoTauhi}{0.66}
\newcommand{\CVTauL}{0.60}
\newcommand{\CVTauIRT}{0.55}
\newcommand{\CVTauMIN}{0.24}
\newcommand{\RtwoTauMin}{0.271}
\newcommand{\RtwoTauAdd}{0.261}
\newcommand{\RtwoTauEq}{0.307}
\newcommand{\RhoTB}{0.77}
\newcommand{\RhoTBlo}{0.09}
\newcommand{\RhoTBhi}{1.26}
\newcommand{\CVTBL}{0.72}
\newcommand{\CVTBIRT}{0.70}
\newcommand{\CVTBMIN}{0.33}
\newcommand{\RhoGCode}{1.89}
\newcommand{\RhoGTech}{2.15}
\newcommand{\RhoGTechlo}{0.52}
\newcommand{\RhoGTechhi}{4.45}
\newcommand{\RhoFam}{0.86}
\newcommand{\RhoFamlo}{\ensuremath{-}0.02}
\newcommand{\RhoFamhi}{1.81}
\newcommand{\CorrOff}{0.77}
\newcommand{\PCone}{0.80}
\newcommand{\ResidMin}{0.27}
\newcommand{\ResidFive}{0.066}
\newcommand{\ResidMfive}{0.249}
\newcommand{\ShareLow}{0.27}
\newcommand{\CorrMeanAA}{0.9997}
\newcommand{\PDAA}{16.7}
\newcommand{\PDxAA}{27.8}
\newcommand{\WFAA}{27.8}
\newcommand{\PDEst}{16.7}
\newcommand{\PDxEst}{29.4}
\newcommand{\WFEst}{18.8}
\newcommand{\WFMin}{\ensuremath{-}7.3}
\newcommand{\PIgapMin}{9.8}

\newcommand{\EntPriceB}{0.16}
\newcommand{\EntPriceSe}{0.06}
\newcommand{\TcRho}{1.91}
\newcommand{\TcLo}{1.12}
\newcommand{\TcHi}{3.86}
\newcommand{\TvRho}{2.03}
\newcommand{\TvLo}{1.13}
\newcommand{\TvHi}{3.90}
\newcommand{\TcSdTok}{1.18}
\newcommand{\SpSdPoolB}{0.017}
\newcommand{\SpSdPoolSe}{0.007}
\newcommand{\SpSpecialistPoolB}{0.183}
\newcommand{\SpSpecialistPoolSe}{0.097}
\newcommand{\SpN}{261}
\newcommand{\SpFirst}{2024-04}
\newcommand{\SpLast}{2026-01}
\newcommand{\ApAll}{4.67}
\newcommand{\ApAlllo}{2.90}
\newcommand{\ApAllhi}{7.20}
\newcommand{\ApAllLLmin}{40.5}
\newcommand{\ApDiv}{5.31}
\newcommand{\ApHigh}{2.35}
\newcommand{\ApCaps}{210}
\newcommand{\ApApps}{52}
\newcommand{\ApMatch}{86}
\newcommand{\DsB}{10.96}
\newcommand{\DsSe}{3.58}
\newcommand{\DsStrB}{11.43}
\newcommand{\DsStrSe}{3.22}
\newcommand{\DsWkB}{1.55}
\newcommand{\DsWkSe}{4.67}
\newcommand{\DsDtB}{\ensuremath{-}2.27}
\newcommand{\DsDtSe}{6.35}
\newcommand{\EvB}{2.43}
\newcommand{\EvSe}{1.70}
\newcommand{\EvStrB}{3.09}
\newcommand{\EvStrSe}{1.09}
\newcommand{\EvWkB}{\ensuremath{-}5.46}
\newcommand{\EvWkSe}{2.96}
\newcommand{\EvPreB}{\ensuremath{-}0.47}
\newcommand{\EvPreSe}{1.94}
\newcommand{\EvAllB}{\ensuremath{-}0.04}
\newcommand{\EvAllSe}{0.21}
\newcommand{\EvPermExp}{0.53}
\newcommand{\EvPermStr}{0.05}
\newcommand{\EvSharePos}{0.55}
\newcommand{\EvN}{20}
\newcommand{\EvAllN}{42}
\newcommand{\AeB}{\ensuremath{-}0.05}
\newcommand{\AeSe}{12.48}
\newcommand{\AeApps}{40}
\newcommand{\AsAllLR}{9.3}
\newcommand{\AsAllLRlo}{\ensuremath{-}0.1}
\newcommand{\AsAllLRhi}{18.8}
\newcommand{\AsAllPpos}{0.96}
\newcommand{\AsConcLR}{4.5}
\newcommand{\AsConcPpos}{0.94}
\newcommand{\AsDivLR}{4.1}
\newcommand{\StPi}{0.99}
\newcommand{\StRealloc}{4.4}
\newcommand{\StWfEst}{43}
\newcommand{\StWfLock}{41}
\newcommand{\StMkCorr}{\ensuremath{-}0.05}
\newcommand{\StDsd}{\ensuremath{-}2.85}
\newcommand{\PoPU}{1.76}
\newcommand{\PoPUlo}{0.59}
\newcommand{\PoPUhi}{3.69}
\newcommand{\PoPUP}{0.070}
\newcommand{\PoPUPz}{0.014}
\newcommand{\PoCorrPU}{0.06}
\newcommand{\PoCorrPC}{0.83}
\newcommand{\PoConcNC}{3.9}
\newcommand{\NConcNC}{11}
\newcommand{\JpPU}{0.72}
\newcommand{\JPUA}{6.55}
\newcommand{\JpPUA}{0.038}
\newcommand{\PAppLePrice}{0.02}
\newcommand{\OsRaceDelta}{7.62}
\newcommand{\PfChSd}{0.137}
\newcommand{\PfChMean}{0.70}
\newcommand{\PfChDdiff}{0.017}
\newcommand{\PfFrN}{11}
\newcommand{\PfFrSd}{0.105}
\newcommand{\PfFrMean}{0.80}
\newcommand{\PfFrDdiff}{0.061}
\newcommand{\FrStr}{0.15}
\newcommand{\FrStrSe}{0.22}
\newcommand{\PfRatioD}{4.5}
\newcommand{\NlsM}{1.16}
\newcommand{\NlsMBase}{1.98}
\newcommand{\NlsFull}{1.88}
\newcommand{\DemRtwoMin}{0.030}
\newcommand{\DemRtwoAdd}{0.072}
\newcommand{\DemPleZero}{0.08}
\newcommand{\ApAllLLcd}{11.1}
\newcommand{\FamN}{98}
\newcommand{\FamModels}{226}
\newcommand{\FmP}{1.88}
\newcommand{\FmPlo}{0.77}
\newcommand{\FmPhi}{4.33}
\newcommand{\FmPUP}{0.090}
\newcommand{\FmPUPz}{0.015}
\newcommand{\EnFamSSe}{1.30}
\newcommand{\EnFamD}{4.27}
\newcommand{\EnFamDSe}{2.17}
\newcommand{\EnLabSSe}{1.11}
\newcommand{\EnClModS}{3.35}
\newcommand{\EnClModSSe}{0.88}
\newcommand{\EnClModW}{\ensuremath{-}2.60}
\newcommand{\EnClModWSe}{2.97}
\newcommand{\EnClFamD}{2.97}
\newcommand{\EnClFamDSe}{1.93}
\newcommand{\CsAll}{3.60}
\newcommand{\CsPrior}{5.19}
\newcommand{\TmIM}{0.056}
\newcommand{\TmIMSe}{0.053}
\newcommand{\TmIMP}{0.314}
\newcommand{\TmISM}{0.304}
\newcommand{\TmISMSe}{0.084}
\newcommand{\TmISMSeF}{0.087}
\newcommand{\TmISMP}{0.002}
\newcommand{\TmISS}{2.721}
\newcommand{\TmISSSe}{0.563}
\newcommand{\TmESS}{0.322}
\newcommand{\TmESSSe}{0.147}
\newcommand{\TmESSP}{0.052}
\newcommand{\TmCats}{6.3}
\newcommand{\TmNperm}{500}
\newcommand{\TmStdS}{0.169}
\newcommand{\EcCesPhrase}{in five of the seven designs}
\newcommand{\EcFlPhrase}{its 90th percentile never exceeds one in those designs}
\newcommand{\OwaPbot}{0.01}
\newcommand{\OwaPbotHi}{0.51}
\newcommand{\HoAM}{0.081}
\newcommand{\HoAMSe}{0.048}
\newcommand{\HoSM}{0.160}
\newcommand{\HoSMSe}{0.102}
\newcommand{\HoSMP}{0.098}
\newcommand{\HoSS}{2.170}
\newcommand{\HoSSSe}{0.720}
\newcommand{\HoSSP}{0.022}
\newcommand{\IuGap}{9.8}
\newcommand{\IuGaplo}{4.5}
\newcommand{\IuGaphi}{14.2}
\newcommand{\IuCGap}{15.7}
\newcommand{\IuCGaplo}{7.4}
\newcommand{\IuCGaphi}{24.4}
\newcommand{\IuCAA}{11.9}
\newcommand{\IuCAAlo}{0.9}
\newcommand{\IuCAAhi}{21.4}
\newcommand{\IuCoAA}{14.2}
\newcommand{\IuCoGap}{9.9}
\newcommand{\IuNnAA}{14.7}
\newcommand{\IuNnGap}{10.7}
\newcommand{\IuCnAA}{9.3}
\newcommand{\IuCnGap}{11.9}
\newcommand{\IuRestSep}{157}
\newcommand{\IuRestOct}{147}
\newcommand{\FlowAA}{756}
\newcommand{\FlowTen}{261}
\newcommand{\FlowPriced}{226}
\newcommand{\FlowDem}{107}
\newcommand{\FlowApp}{183}
\newcommand{\Mk}{1.78}
\newcommand{\MkFamlo}{\ensuremath{-}3.34}
\newcommand{\MkFamhi}{3.86}
\newcommand{\MkFamP}{0.336}
\newcommand{\MkTop}{\ensuremath{-}1.47}
\newcommand{\PrAcr}{2.24}
\newcommand{\PrAcrlo}{0.44}
\newcommand{\PrAcrhi}{4.20}
\newcommand{\PrAcrP}{0.068}
\newcommand{\PrAcrMin}{\ensuremath{-}0.38}
\newcommand{\PrAcrMinlo}{\ensuremath{-}0.65}
\newcommand{\PrAcrMinhi}{\ensuremath{-}0.06}
\newcommand{\PrAcrMinP}{0.006}
\newcommand{\PrWit}{1.58}
\newcommand{\PrWitlo}{\ensuremath{-}2.29}
\newcommand{\PrWithi}{2.65}
\newcommand{\PrWitMin}{\ensuremath{-}0.20}
\newcommand{\PrWitMinlo}{\ensuremath{-}0.46}
\newcommand{\PrWitMinhi}{0.15}
\newcommand{\PrBtwMin}{\ensuremath{-}0.55}
\newcommand{\PrBtwMinlo}{\ensuremath{-}0.97}
\newcommand{\PrBtwMinhi}{\ensuremath{-}0.08}
\newcommand{\IxLoRho}{0.44}
\newcommand{\IxHiRho}{4.20}
\newcommand{\IxMax}{1.2}
\newcommand{\IxBoundLo}{\ensuremath{-}0.9}
\newcommand{\IxBoundHi}{2.7}
\newcommand{\AfUF}{2.87}
\newcommand{\AfUFAlo}{\ensuremath{-}0.28}
\newcommand{\AfUFAhi}{5.14}
\newcommand{\AfUFAP}{0.090}
\newcommand{\AfUFAPz}{0.040}
\newcommand{\AfAF}{2.08}
\newcommand{\AfAFAP}{0.180}
\newcommand{\AfAFAPz}{0.025}
\newcommand{\SbR}{3.55}
\newcommand{\SbNR}{1.84}
\newcommand{\SbO}{0.04}
\newcommand{\LooPmin}{1.38}
\newcommand{\LooPmax}{2.78}
\newcommand{\LooRaceMin}{\ensuremath{-}0.27}
\newcommand{\LooRaceMax}{\ensuremath{-}0.36}
\newcommand{\LooEsig}{6}
\newcommand{\LooEtauS}{0.39}
\newcommand{\LooEtauSSe}{2.17}
\newcommand{\LooEotherMin}{2.24}
\newcommand{\LooEotherMax}{3.23}
\newcommand{\SpcN}{81}
\newcommand{\SpcChStrSig}{0.63}
\newcommand{\SpcCheap}{2.34}
\newcommand{\SpcCheapSe}{1.17}
\newcommand{\SpcDear}{3.47}
\newcommand{\SpcDearSe}{1.06}
\newcommand{\WkOnlyS}{2.88}
\newcommand{\WkOnlySSe}{1.08}
\newcommand{\WkDiff}{4.27}
\newcommand{\WkDiffSe}{1.60}
\newcommand{\WkExp}{\ensuremath{-}0.07}
\newcommand{\WkExpSe}{0.05}
\newcommand{\WkLooMax}{\ensuremath{-}1.62}
\newcommand{\WkLooSMin}{2.79}
\newcommand{\WkLooSMax}{3.60}
\newcommand{\WkPermD}{0.01}
\newcommand{\WkLooDrop}{Qwen (Alibaba) 2025-07-21}
\newcommand{\SimMfiveMed}{\ensuremath{-}1.23}
\newcommand{\SimMfiveMedThree}{\ensuremath{-}0.04}
\newcommand{\SimMfiveGe}{0.03}
\newcommand{\SimexRho}{1.88}
\newcommand{\PairMin}{\ensuremath{-}3.35}
\newcommand{\PairMinlo}{\ensuremath{-}5.82}
\newcommand{\PairMinhi}{\ensuremath{-}1.26}
\newcommand{\PairN}{12070}
\newcommand{\RhoCost}{2.92}
\newcommand{\RhoCrowd}{1.91}
\newcommand{\RhoSparse}{2.09}
\newcommand{\RhoQfirst}{1.34}
\newcommand{\RhoQlast}{3.15}
\newcommand{\QFirst}{2025Q3}
\newcommand{\QLast}{2026Q4}
\newcommand{\PcN}{12}
\newcommand{\EvElast}{\ensuremath{-}0.20}
\newcommand{\TruncRho}{1.85}
\newcommand{\McPriceB}{0.13}
\newcommand{\McPriceSe}{0.04}
\newcommand{\McUseB}{0.37}
\newcommand{\McUseSe}{0.16}
\newcommand{\McUseRmean}{0.072}
\newcommand{\McUseRmc}{0.090}
\newcommand{\McUseMeanB}{0.08}
\newcommand{\McUseMeanSe}{0.55}
\newcommand{\WCAA}{9.2}

\newcommand{\BlTau}{0.88}
\newcommand{\BlTaulo}{\ensuremath{-}1.96}
\newcommand{\BlTauhi}{2.18}
\newcommand{\BlTauMin}{0.48}
\newcommand{\BlTauMinlo}{0.11}
\newcommand{\BlTauMinhi}{0.88}
\newcommand{\BlTb}{0.79}
\newcommand{\BlTblo}{0.10}
\newcommand{\BlTbhi}{1.08}
\newcommand{\ScProdPct}{0.88}
\newcommand{\ScPrPct}{2.33}
\newcommand{\ScPlePct}{0.050}
\newcommand{\ScCvPct}{0.104}
\newcommand{\ScPleSh}{0.180}
\newcommand{\ScCvSh}{0.181}
\newcommand{\ScPleRaw}{0.390}
\newcommand{\ScCvRaw}{0.269}
\newcommand{\ScPleLz}{0.000}
\newcommand{\ScCvLz}{0.005}
\newcommand{\ScMinSig}{seven}
\newcommand{\FvCvAll}{66}
\newcommand{\FvCvPr}{44}
\newcommand{\FvMinAll}{66}
\newcommand{\FvMinPr}{65}
\newcommand{\FvNfam}{66}
\newcommand{\FvNmod}{210}
\newcommand{\FvCvRtwo}{0.06}
\newcommand{\FvMinRtwo}{0.09}
\newcommand{\FvParN}{133}
\newcommand{\FvParFam}{46}
\newcommand{\FvPriceWithin}{35}
\newcommand{\TwIf}{21}
\newcommand{\TwLcr}{18}
\newcommand{\TwCode}{47}
\newcommand{\TwKnow}{15}
\newcommand{\TwRho}{2.07}
\newcommand{\TwLo}{\ensuremath{-}0.47}
\newcommand{\TwHi}{3.84}
\newcommand{\TwP}{0.122}
\newcommand{\TwMin}{\ensuremath{-}0.32}
\newcommand{\TwMinlo}{\ensuremath{-}0.61}
\newcommand{\TwMinhi}{\ensuremath{-}0.020}
\newcommand{\TwMinP}{0.018}
\newcommand{\XpFr}{\ensuremath{-}0.054}
\newcommand{\XpFrSe}{0.038}
\newcommand{\XpFrTb}{0.016}
\newcommand{\XpFrTbSe}{0.019}
\newcommand{\XpFrN}{11}
\newcommand{\XpFrShare}{3.2}
\newcommand{\XpCh}{0.006}
\newcommand{\XpChSe}{0.048}
\newcommand{\XpChTb}{0.018}
\newcommand{\XpChTbSe}{0.008}
\newcommand{\XpChShare}{1.1}
\newcommand{\AgPtLo}{18}
\newcommand{\AgPtHi}{23}
\newcommand{\AgAaLo}{24}
\newcommand{\AgAaHi}{28}
\newcommand{\AgMinLo}{24}
\newcommand{\AgMinHi}{35}
\newcommand{\CbRhoMU}{2.87}
\newcommand{\CbXhUCD}{0.22}
\newcommand{\CbXhUCDlo}{0.00}
\newcommand{\CbXhUCDhi}{1.00}
\newcommand{\CbPnegU}{0.33}
\newcommand{\CbXsUCD}{0.65}
\newcommand{\CbRhoMA}{2.08}
\newcommand{\CbXsACD}{0.52}
\newcommand{\CbRhoP}{2.24}
\newcommand{\CbRhoPlo}{0.44}
\newcommand{\CbRhoPhi}{4.20}
\newcommand{\StNB}{100}

\newcommand{\FigSpec}{\begin{figure}[htbp]\centering
\includegraphics[width=\textwidth]{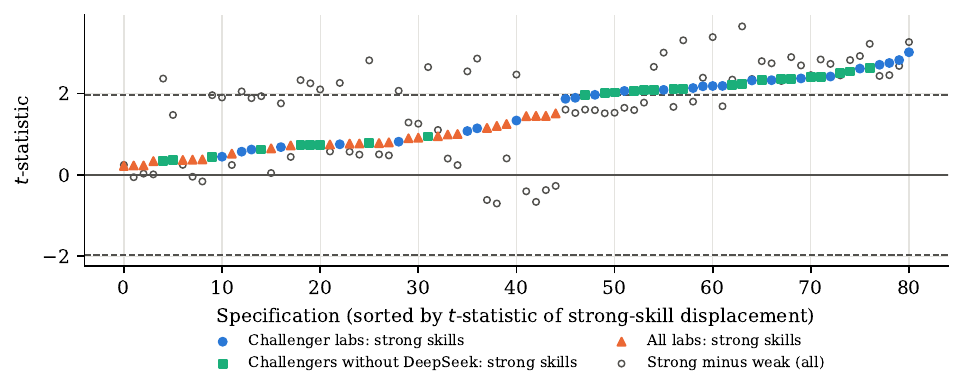}
\caption{Specification curve for the rival-entry design. Each point is one of \SpcN{} specifications (entrant labs, strong-release threshold, grouping window, temperature $\tau$), sorted by the $t$-statistic of strong-skill displacement; also shown is the $t$-statistic of the strong-minus-weak difference. Dashed lines: $\pm1.96$. Coefficient magnitudes depend on $\tau$, so the figure reports $t$-statistics.}\label{fig:spec}
\end{figure}}
\newcommand{\FigBound}{\begin{figure}[htbp]\centering
\includegraphics[width=\textwidth]{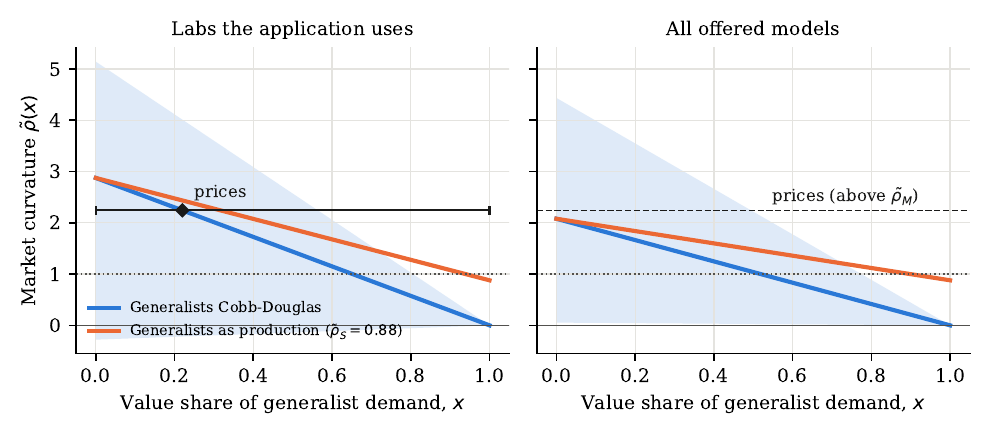}
\caption{Market curvature and the share of generalist single-homers, baseline estimates. $\tilde\rho(x)=(1-x)\tilde\rho_M+x\tilde\rho_S$ (Proposition~\ref{prop:mix}), with $\tilde\rho_M$ the flexible-level curvature revealed by application choices (left: labs the application uses; right: all offered models) and two values of the generalists' curvature $\tilde\rho_S$: Cobb-Douglas and the flexible-level production curvature of $\tau^2$-bench on percentile scores. Shaded: 95\% band for $\tilde\rho_S=0$ from bootstrap draws resampling model families and applications. Diamond: the flexible-level price curvature placed at the generalist share it implies for $\tilde\rho_S=0$, with the 95\% interval of that share from independent draws; dashed line: the price curvature where it exceeds $\tilde\rho_M$, so that no share $x$ reproduces it. Horizontal reference lines: additive aggregation (dotted) and Cobb-Douglas (solid).}\label{fig:bound}
\end{figure}}
\newcommand{\FigDs}{\begin{figure}[htbp]\centering
\includegraphics[width=\textwidth]{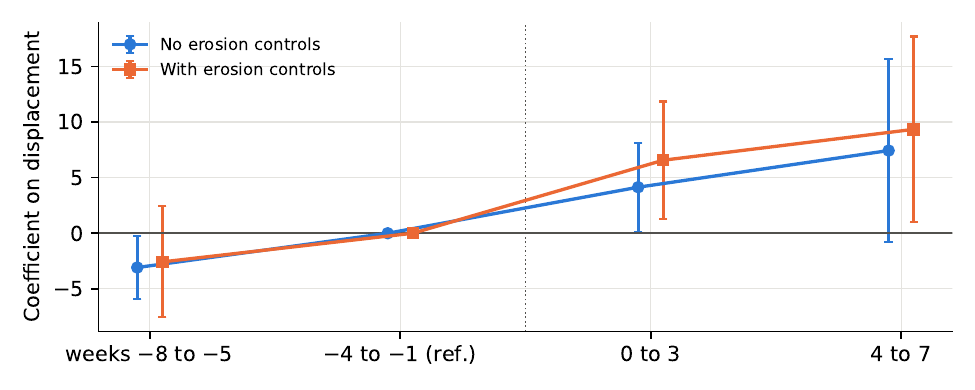}
\caption{Usage around DeepSeek releases. Coefficients on DeepSeek displacement interacted with event-time bins (weeks $-4$ to $-1$ omitted), with generic-exposure controls; ``with erosion controls'' adds other entrants' displacement, the incumbent's past erosion interacted with the bins and model age. 95\% intervals, SE clustered by model.}\label{fig:ds}
\end{figure}}

\newcommand{\FigEvent}{\begin{figure}[htbp]\centering
\includegraphics[width=\textwidth]{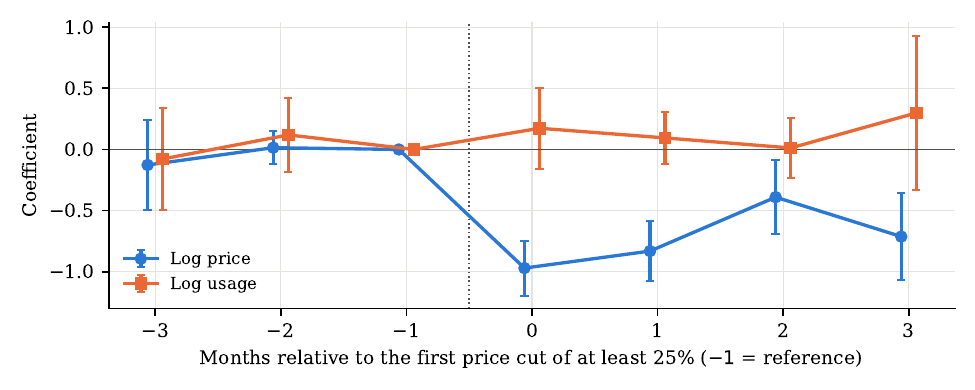}
\caption{Usage around large price cuts. Event-study coefficients (95\% intervals, SE clustered by model) for log blended price and log weekly tokens around the first month-on-month price cut of at least 25\%, with model and category-month fixed effects and log age; \PcN{} models have such a cut.}\label{fig:event}
\end{figure}}
\newcommand{\FigJagged}{\begin{figure}[htbp]\centering
\includegraphics[width=\textwidth]{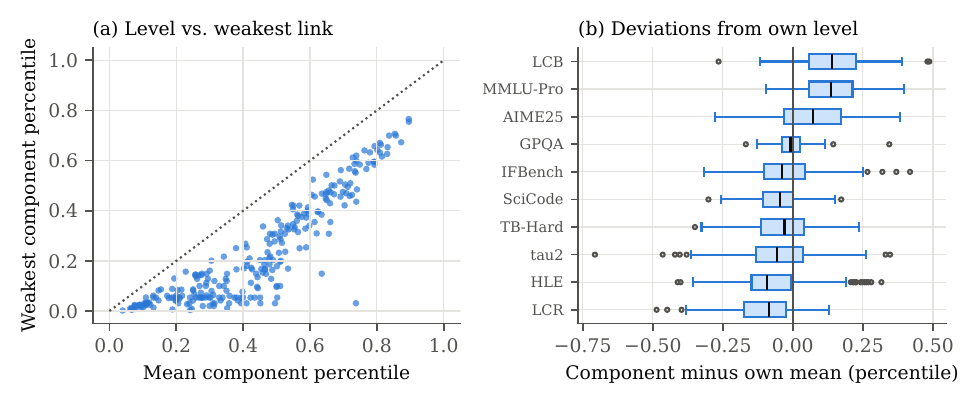}
\caption{Jagged capabilities. Panel (a): each dot is one of the \NFull{} AA models with all ten components; within-benchmark percentiles; dotted line is the 45-degree line. Panel (b): distribution across models of each component's percentile minus the model's own mean percentile. Labels: LCB, LiveCodeBench; LCR, AA-LCR (long-context reasoning); TB-Hard, Terminal-Bench Hard; tau2, $\tau^2$-bench; HLE, Humanity's Last Exam; AIME25, AIME 2025.}\label{fig:jagged}
\end{figure}}
\newcommand{\FigProfile}{\begin{figure}[htbp]\centering
\includegraphics[width=\textwidth]{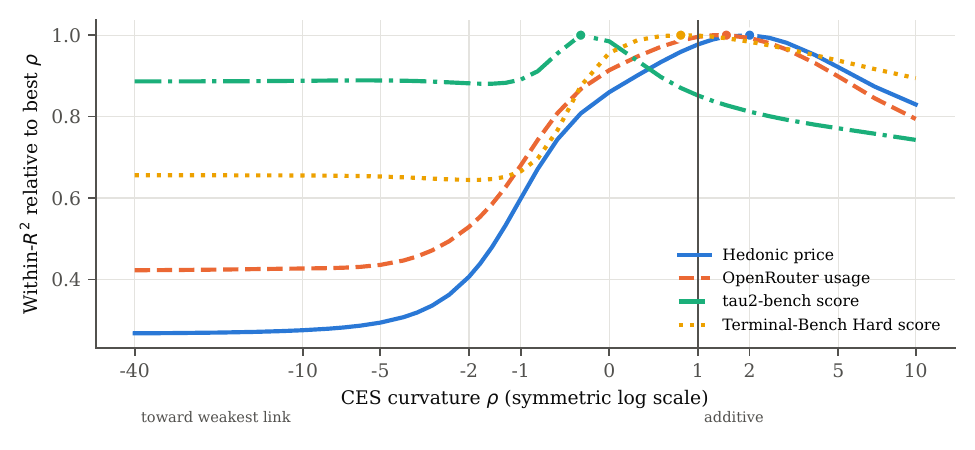}
\caption{Fit as a function of the CES curvature. Each line is the concentrated within-$R^2$ of an equation with equal-weight CES aggregate $\log V(\rho)$, relative to its maximum; dots mark $\hat\rho$. Hedonic: log price, month and lab fixed effects. OpenRouter usage: log weekly tokens net of the within-model price effect, category-month and lab fixed effects. Agentic scores: log score on the CES of the eight non-agentic components, release-quarter fixed effects.}\label{fig:profile}
\end{figure}}
\newcommand{\FigDemandCat}{\begin{figure}[htbp]\centering
\includegraphics[width=\textwidth]{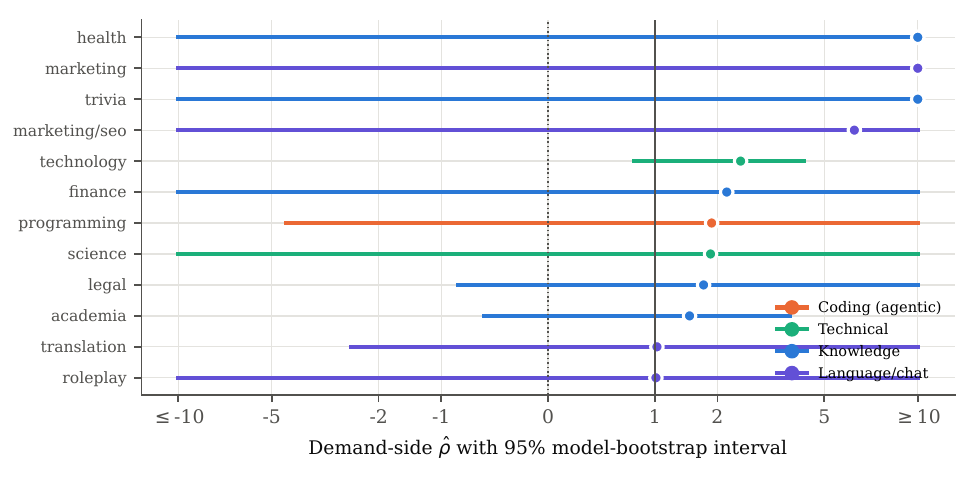}
\caption{Demand-side curvature by OpenRouter category. Dots: $\hat\rho$ from the two-step demand estimator estimated separately for each category; bars: 95\% percentile intervals from a bootstrap over models; colours give the category group. Intervals are truncated at $\pm10$.}\label{fig:demandcat}
\end{figure}}
\newcommand{\FigIndex}{\begin{figure}[htbp]\centering
\includegraphics[width=\textwidth]{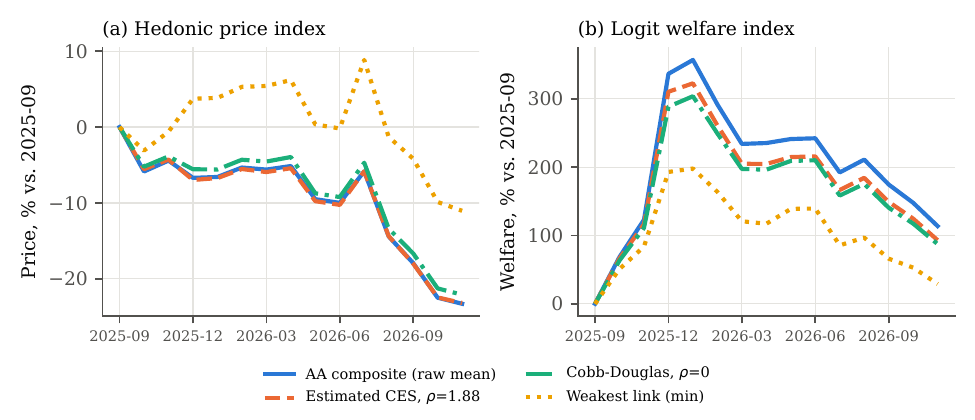}
\caption{Measured progress under alternative aggregators. Panel (a): time-dummy hedonic price index. Panel (b): logit welfare index (inclusive value over offered models divided by $|\hat\alpha|$), in percent price-equivalent relative to September 2025.}\label{fig:index}
\end{figure}}

\begin{document}

\hypersetup{pageanchor=false}
\begin{titlepage}
\singlespacing
\begin{center}
{\LARGE\bfseries Sorting Out the Weakest Link:\\[0.5ex] Demand Sorting and the Market Value\\[0.5ex] of Jagged AI Capabilities\par}
\vspace{0.5cm}
{\large
\begin{tabular}[t]{c}
Yukun Zhang\\[0.4ex]
{\normalsize The Chinese University of Hong Kong}\\
{\normalsize Hong Kong, China}\\
{\small\href{mailto:215010026@link.cuhk.edu.cn}{\nolinkurl{215010026@link.cuhk.edu.cn}}}
\end{tabular}\hspace{1.2cm}%
\begin{tabular}[t]{c}
Qiqi Xu\\[0.4ex]
{\normalsize Renmin University of China}\\
{\normalsize Beijing, China}\\
{\small\href{mailto:xuqiqi_cam@163.com}{\nolinkurl{xuqiqi_cam@163.com}}}
\end{tabular}\par}
\vspace{0.4cm}
{\large December 2026\par}
\vspace{0.5cm}
\begin{minipage}{0.92\textwidth}
\singlespacing\noindent\textbf{Abstract.} When attributes are complements in production, do markets penalise uneven products? AI models offer a natural test: their capabilities are jagged, agentic work is widely argued to be O-ring in component skills, and the industry ranks models by leaderboard averages. We show that when demand is matched to models task by task, through routing or specialised buyers, market valuation need not inherit the complementarity of production, and that buyers' routing and sellers' specialisation reinforce each other. Empirically, for models released through January 2026, markets do not value capabilities as O-rings: on each of four score scales, holding the mean fixed, the weakest component raises tool-use success in production but lowers prices. Across model families the weakest component carries a negative price premium, a contrast that also reflects how labs position and cost their product lines and that disappears within families. Application choices, which buyers make, independently reject Cobb-Douglas or stronger complementarity at about the 5\% level (one-sided). The results hold up to measurement error, selection on unobservables and task-mix weights, using an estimator that does not manufacture curvature in simulated data; whether markets actively reward peaks remains unsettled. Entrants from challenger labs take usage on the skills where they are strong, chiefly agentic tool use. For measurement, an O-ring quality index would understate the decline in quality-adjusted inference prices by \IuGap{} percentage points a year (95\% interval \IuGaplo--\IuGaphi), whereas the equal-weight composite stays within about \IxMax{} points a year of every aggregator the data allow.

\end{minipage}
\vspace{0.4cm}

\begin{minipage}{0.92\textwidth}
\singlespacing\noindent\textbf{JEL codes:} D43, L15, L86, O33, C43.\\
\textbf{Keywords:} artificial intelligence, O-ring, complementarity, sorting, specialisation, hedonic prices, price indexes, benchmarks.
\end{minipage}
\end{center}
\end{titlepage}
\hypersetup{pageanchor=true}

\section{Introduction}\label{sec:intro}

When the attributes of a product are complements in use, how does the market value products whose attributes are uneven? The O-ring logic of \citet{kremer1993} gives a sharp answer for production: if a task needs every input to succeed, output is limited by the weakest one, and an average of input qualities overstates value. Whether markets for multi-attribute products inherit that logic is a different question, and it matters wherever a scalar quality index summarises a vector of characteristics: in hedonic price indices \citep{rosen1974,pakes2003}, in demand systems \citep{lancaster1966,blp1995}, and in exposure-based forecasts of automation \citep{gansgoldfarb2026}.

Large language models offer an unusually clean setting for this question. Their capabilities are measured on many dimensions with a common harness \citep{aa2026}, and they are jagged \citep{dellacqua2023}. Anthropic's Claude 4 Sonnet in its non-reasoning mode, for instance, ranks at the 87th percentile of all evaluated models on MMLU-Pro but at the 10th on Humanity's Last Exam. Agentic work chains many such capabilities, which is where O-ring complementarity should bind \citep{ord2025,zhong2024weakest}, yet the industry ranks models by equal-weight leaderboard averages. \citet{gansgoldfarb2026} argue on O-ring grounds that linear exposure indices overstate job displacement, and \citet{gans2026ajiw} that benchmark averages can misstate the deployment value of jagged AI. This paper asks how the market actually aggregates capabilities, and why.

We first build a model in which every task is O-ring in a model's skills but tasks differ in which skill binds. If buyers commit one model to all of their tasks, the market inherits the complementarity of production: the revealed curvature of value lies between the curvature of production and one. If instead demand is matched to models task by task, either because buyers route each task to the model that is best at it or because buyers are themselves specialised, a model's value becomes a sum of convex, rival-relative contributions, and the market rewards peaks even though every task is O-ring. Because the share of task-matched demand is not observed, the model can rationalise a range of market curvatures; we therefore derive restrictions that hold whatever that share is, and test them. The model delivers a closed-form revealed curvature, a measure of each model's contribution relative to its rivals, a test based on rival entry, and a bound on how much unobserved generalist demand would change the market's aggregator. When buyers choose whether to route, routing pays only if models differ in what they are good at, so buyers' routing and sellers' specialisation reinforce each other.

The evidence comes from the Artificial Analysis benchmark panel (ten capabilities for \NFull{} models, all released by January 2026, after which AA stopped reporting three of the ten benchmarks for new models), list prices for \NPriceModels{} models over \NMonths{} months, OpenRouter token usage by use category, and a panel of individual applications that we reconstruct from archived OpenRouter pages.

Inside the benchmark battery, tool-use success is complementary in component skills, although far from the weakest-link limit. Markets do not carry this complementarity over. Holding mean capability flexibly fixed, a model's weakest component carries a \emph{negative} price premium (\PrAcrMin, 95\% interval $[\PrAcrMinlo,\PrAcrMinhi]$ with a bootstrap over model families), and on each of four score scales the weakest component raises tool-use success in production while lowering list prices. List prices also reflect how labs position and cost their product lines, and the price result comes from comparisons across model families; within families the coefficient is smaller and not significant (\PrWitMin, $[\PrWitMinlo,\PrWitMinhi]$). Prices alone therefore cannot show that buyers ignore weak links. Application choices, which buyers make, supply that evidence. When model families and applications are resampled together, only a share \AfUFAPz{} of bootstrap draws put the curvature of application choices at or below zero (\AfAFAPz{} when every offered model is in the choice set). These results hold up to a Monte Carlo calibrated to each benchmark's item count, to selection on unobservables several times as strong as selection on the observed controls, and to weighting components by buyers' task mix. They rest on an estimator chosen because, in data simulated from the model, it does not manufacture a premium for peaks, as the standard non-linear CES estimator does. Platform-wide usage shares add little, because they become very noisy once the same models are allowed to recur across uses.

Whether markets go further and reward peaks is harder to establish. Point estimates of curvature exceed one in prices (\PrAcr, with a share \PrAcrP{} of draws at or below one) and inside applications (\AfUF{} and \AfAF{} under the two choice sets), but once inference allows for correlated model families the premium is not established, and the estimates are compatible with almost any share of generalist demand. One coding agent shows what such a premium looks like in practice. In early May 2026, among the models with all ten benchmark scores, the coding agent Roo Code sent more tokens to each of Claude 4.5 Sonnet, Gemini 3 Flash (preview) and DeepSeek V3.2 than to gpt-oss-120b, although gpt-oss-120b had the highest mean percentile of the four and by far the lowest list price; all three rank above it on Terminal-Bench Hard, the agentic coding benchmark. A single application in a single month could reflect many other differences between these models, which is why the estimates pool hundreds of application-months.

To see why production and valuation diverge, we turn to how usage sorts across uses and how it changes when rivals release new models. The usage of a given model is higher in the use categories where the model leads its rivals on the relevant skills, provided the benchmarks cover the category (permutation $p=\TmISMP$). A pre-specified test over all categories, including uses that no benchmark measures, finds nothing, and the pattern recurs only partly in an independent earlier period. When jagged challenger labs release new models, incumbents lose usage where the entrant is strong, mostly in agentic tool use, while launches by frontier labs leave no comparable trace. Demand therefore sorts by skill and by use. These data never show where an individual request is sent, so they cannot separate applications that route tasks across models from specialised buyers who each pick one.

For measurement, the results are reassuring about current practice. The equal-weight composite stays within \IxMax{} percentage points a year of the price index under any curvature the baseline estimates allow, whereas an O-ring aggregate would cut measured deflation by \IuGap{} points a year (95\% interval \IuGaplo--\IuGaphi). More broadly, complementarity in production need not become complementarity in market valuation. Sorting removes the penalty on uneven profiles and can turn it into a premium for specialisation, which matters for what firms build and how quality is measured. The O-ring logic should bind where demand is generalist and locked in, a segment that public data do not cover and that may grow as AI agents take on broader work.

The paper contributes to the theory of complementarity and weak links, recently applied to AI automation \citep{gansgoldfarb2026}, to assignment models and the characteristics approach to demand, and to the measurement of AI quality and prices; Section~\ref{sec:lit} reviews these literatures.

The paper proceeds as follows. Section~\ref{sec:lit} reviews the related literature, Section~\ref{sec:model} presents the model, Section~\ref{sec:framework} the empirical framework and Section~\ref{sec:data} the data. Section~\ref{sec:inside} documents complementarity in production. Sections~\ref{sec:hedonic} and~\ref{sec:demand} estimate the market aggregator. Section~\ref{sec:mech} tests the sorting mechanism, Section~\ref{sec:general} pools the evidence, tests the model's restrictions and bounds the role of unobserved generalist demand, and Section~\ref{sec:index} draws the consequences for measurement. Section~\ref{sec:conclusion} concludes.

\section{Related literature}\label{sec:lit}

Several literatures answer by assumption the question this paper studies, namely how a market turns a vector of attributes into a scalar value. Three of them are closest.

\subsection{Complementarity, tasks and assignment}

In the O-ring model of \citet{kremer1993}, a product fails if any task fails, so value is multiplicative in input quality and the best inputs are matched together. \citet{milgromroberts1990} formalise complementarities among a firm's choices, \citet{jones2011} shows how weak links in chains of intermediate goods amplify productivity differences, and \citet{beckermurphy1992} stress the opposing gains from specialisation, which coordination costs limit. \citet{autor2015} uses O-ring complementarity to explain why automating some tasks raises the value of those that remain. Task-based models allocate tasks between labour and machines \citep{acemogluautor2011,acemoglurestrepo2018}, exposure measures map AI capabilities to occupations \citep{felten2021,eloundou2024}, and \citet{acemoglu2025} uses task exposure to bound the macroeconomic effects of AI. Two recent contributions bring the O-ring logic to AI directly. \citet{gansgoldfarb2026} argue that linear indices of task exposure overstate job displacement when tasks are complements, and \citet{gans2026ajiw,gans2026model} argue that the jaggedness of AI capabilities makes benchmark averages a poor guide to deployment value. On the engineering side, \citet{kwa2025} document that the success of AI agents declines with the length of the software tasks they attempt, and \citet{ord2025} shows that the decline is consistent with a constant failure rate per step, the multi-step failure that the O-ring model describes. The agentic benchmarks analysed in Section~\ref{sec:inside} show this complementarity in production for tool use, although far from the weakest-link limit; the question here is whether it survives in how models are valued.

The answer depends on how demand is matched to supply, which is the subject of assignment models. Matching heterogeneous demand to heterogeneous ability rewards specialised ability convexly: in \citet{rosen1981} small differences in talent become large differences in earnings when the best performer can serve a large market, \citet{sattinger1993} surveys assignment models of the earnings distribution, \citet{costinotvogel2010} match skills to tasks in a world economy, and in \citet{garicano2000} problems are routed to the agents best placed to solve them. The closest formal analogue to the routing model of Section~\ref{sec:model} is Ricardian trade with random productivities \citep{eatonkortum2002}, in which each good is bought from the source that is best at it and extreme-value heterogeneity yields closed-form shares. Each task in the model is likewise routed to the model that does it best, logit shares play the role of trade shares, and the premium for peaks is the demand-side counterpart of the gains from comparative advantage. The same logic shapes what sellers build. In \citet{mussarosen1978} a monopolist chooses a menu of qualities to screen buyers and in \citet{shakedsutton1982} firms differentiate to relax price competition, in both cases along a scalar quality. With a vector of capabilities and a convex revealed aggregator, a lab facing a capability frontier prefers a specialised profile, which is consistent with the rising specialisation of new releases documented in Section~\ref{sec:mech}.

\subsection{Demand for characteristics, multi-homing and routing}

The characteristics approach \citep{lancaster1966,rosen1974} and its empirical implementations \citep{berry1994,blp1995,nevo2001,bajaribenkard2005} usually let utility depend on a linear index of characteristics inside a logit or random-coefficients model \citep{train2009}. Hedonic price functions are reduced forms that combine buyers' valuations with sellers' costs and markups \citep{pakes2003} and are in general non-linear, and that non-linearity is what identifies preferences and technology from a single market \citep{ekeland2004}. A linear index is natural when each buyer makes a single choice. \citet{hendel1999} instead models buyers who purchase several differentiated products for different tasks, the closest antecedent to the routing buyer here, \citet{dube2004} models consumers who buy several varieties at once, and \citet{gentzkow2007} estimates whether goods are complements or substitutes in demand. In platform markets, buyers who use several platforms at once change the nature of competition \citep{rochettirole2003,armstrong2006}. For language models, \citet{fradkin2025} documents with OpenRouter data that popular applications multi-home across models and that some new releases mainly take demand from incumbents while others mainly expand the market. Computer scientists treat routing queries to cheaper or stronger models, or cascading them across models, as a design problem \citep{chen2024frugalgpt,ding2024hybrid,hu2024routerbench,ong2025routellm}; their routers take the models as given and choose among them query by query. This paper is concerned with the market consequence of such routing, and it estimates the aggregator rather than assuming one.

\subsection{Measuring AI capabilities, prices and markets}

Hedonic indices adjust prices for changes in characteristics \citep{griliches1961,triplett2006}; \citet{feenstra1995} gives conditions under which such indices are exact, and \citet{byrne2016} quantify the mismeasurement of quality change in information technology and find it too small to explain the post-2004 productivity slowdown. Welfare measures for new goods \citep{trajtenberg1989,petrin2002} depend in the same way on how quality is summarised. For AI, \citet{gundlach2025} estimate how the cost of reaching a given benchmark score falls over time, \citet{zhu2026price} constructs quality-adjusted price indices for inference, and \citet{demirer2025,demirer2026jep} document pricing, supply and demand in the market for models; all three measure vertical quality with a single score or index. Section~\ref{sec:index} shows that the choice of aggregator matters for such indices: an O-ring index would understate the decline in quality-adjusted inference prices by about \PIgapMin{} percentage points a year, while the equal-weight composite is close to every aggregator the data allow.

Those indices rest on benchmark evaluations, whose structure matters for identification. Benchmark scores are strongly correlated across models, with a general factor \citep{ilic2024} or a few correlated factors \citep{burnell2023}, and a low-dimensional capability space predicts performance across benchmarks \citep{ruan2024}, so identification here rests on jaggedness, the variation of profiles at a given level. \citet{zhong2024weakest} find that performance on tasks requiring several capabilities is limited by the weakest of them. Multi-metric evaluation \citep{liang2023helm} and agentic benchmarks for tool use and command-line work \citep{yao2024taubench,barres2025tau2,terminalbench2025} supply the components used here through the battery of \citet{aa2026}, and human-preference evaluations \citep{chiang2024} complement them. Because test contamination can inflate scores on public benchmarks \citep{sainz2023}, the entry results are re-estimated without the benchmarks most exposed to it.

Finally, the paper adds to work on competition and adoption in AI markets. Economies of scale and scope in training frontier models may push the market toward concentration \citep{korinekvipra2025}, while pricing, supply and demand differ widely across providers and models \citep{demirer2025,demirer2026jep}. Field and laboratory evidence documents productivity effects of generative AI that vary across workers \citep{noyzhang2023,brynjolfsson2025} and across tasks inside and outside a jagged frontier \citep{dellacqua2023}, and as with any general-purpose technology \citep{bresnahantrajtenberg1995}, value depends on how capabilities are deployed across uses. The entry evidence in Section~\ref{sec:mech} speaks to the dimension along which models compete: entrants take usage from incumbents on the particular skills where they are strong, mostly agentic tool use.

Taken together, the paper estimates the aggregator that a market applies to a multi-attribute product from prices, quantities and buyers' choices; shows in a simple assignment model how the organisation of demand determines whether complementarity in production survives in valuation, with restrictions that discipline the model; and draws the implications for measuring the quality-adjusted prices of AI.

\section{A model of jagged capabilities and task routing}\label{sec:model}

This section builds a simple model in which production is O-ring at the level of each task but the market's valuation of a model need not be. The model shows when markets inherit the complementarity of production and when they reverse it, and it delivers the measures and tests used in Sections~\ref{sec:hedonic}--\ref{sec:mech}.

\subsection{Environment}

A model $j$ has capabilities $s_j=(s_{j1},\dots,s_{jK})\in(0,1]^K$. Buyers have tasks of $K$ types in equal proportion; in a type-$k$ task, skill $k$ is the task-specific bottleneck. The probability that model $j$ completes a type-$k$ task is
\begin{equation}\label{eq:prod}
P_{jk}=s_{jk}^{\theta}\,G_j^{1-\theta},\qquad G_j=\Big(\frac1K\sum_{l=1}^K s_{jl}^{\,r}\Big)^{1/r},\qquad \theta\in[0,1],\ r\le0 .
\end{equation}
Every task draws on every skill through $G_j$, a CES mean of order $r$ that plays the role of the O-ring term of \citet{kremer1993}: $r=0$ is the geometric mean (Cobb-Douglas, independent component failures), and $r\to-\infty$ is the weakest link. $\theta$ measures how much tasks differ in which skill binds. At $\theta=0$ all tasks need all skills equally and production in every task is the CES of order $r$; at $\theta=1$ each task needs only its own skill.

A buyer who assigns a task of type $k$ to model $j$ obtains $vP_{jk}-p_j+\sigma\varepsilon_{ijk}$, where $\varepsilon$ is i.i.d.\ type-I extreme value and $\sigma$ measures how noisy the buyer's matching of tasks to models is. Two regimes are considered.
\begin{itemize}[leftmargin=*,itemsep=1pt]
\item \emph{Single-homing (S).} The buyer commits one model to all tasks (for example because integrating a second model is costly), with utility $U_j=v\bar P_j-p_j+\sigma\varepsilon_{ij}$, $\bar P_j=\frac1K\sum_kP_{jk}$. Model $j$'s share is $W_j=e^{U_j/\sigma}/\sum_ie^{U_i/\sigma}$.
\item \emph{Multi-homing (M).} The buyer routes each task type to a model separately. Model $j$'s share of type-$k$ tasks is $w_{jk}=e^{u_{jk}/\sigma}/\sum_ie^{u_{ik}/\sigma}$ with $u_{jk}=vP_{jk}-p_j$.
\end{itemize}
The value of model $j$ to buyers is the expected surplus they would lose if $j$ were withdrawn, holding prices fixed \citep{trajtenberg1989,petrin2002}. With logit errors this is
\begin{equation}\label{eq:value}
\Delta^S_j=-\sigma\log(1-W_j),\qquad \Delta^M_j=\frac1K\sum_{k=1}^K\big[-\sigma\log(1-w_{jk})\big].
\end{equation}
$\Delta^M_j$ is the model's contribution relative to its rivals, skill by skill. Replacing $vP_{jk}-p_j$ by the capability score and $\sigma/v$ by a temperature $\tau$ gives the empirical measure $MC_j$ of Section~\ref{sec:mech}, equation~\eqref{eq:mc}.

\subsection{Revealed curvature}

To compare the model with the CES estimates, define the \emph{revealed curvature} $\tilde\rho$ of a value function $\Delta(s)$ at a balanced profile $s=\bar s\,\mathbf 1$ by matching its second-order expansion to that of a CES aggregator \eqref{eq:kmenta}. Writing $s_k=\bar s(1+x_k)$ with $\sum_kx_k=0$ and $CV^2=\frac1K\sum_kx_k^2$,
\[
\Delta(s)\approx\Delta(\bar s\mathbf 1)+\frac{\partial\Delta}{\partial\log\bar s}\Big[d\log\bar s+\frac{\tilde\rho-1}{2}\,CV^2\Big].
\]
$\tilde\rho$ depends only on the level sets of $\Delta$ and is therefore invariant to monotone transformations of value, which is what makes it comparable across prices and quantities. Proofs are in Appendix~\ref{app:proofs}.

\begin{proposition}[Single-homing passes complementarity through]\label{prop:single}
Under single-homing the revealed curvature is $\tilde\rho_S=\theta^2+(1-\theta)\,r$, which lies between $r$ and one.
\end{proposition}

When buyers commit one model to all their tasks, a model's value depends on its average success, and the O-ring term in production makes balanced profiles more valuable. At $\theta=0$ the market inherits the curvature $r$ of production, which may be well below zero; with a geometric O-ring term ($r=0$), $\tilde\rho_S=\theta^2$, and the market is additive only if tasks have entirely separate bottlenecks.

\begin{proposition}[Routing turns complementarity into a premium for peaks]\label{prop:multi}
Under multi-homing, at a balanced profile where model $j$'s share of each task type is $\bar w<1$,
\[
\tilde\rho_M=\tilde\rho_S+\theta^2\eta,\qquad \eta=\frac{(1-\bar w)\,v\bar s}{\sigma}\ \ge0 .
\]
Hence $\tilde\rho_M\ge\tilde\rho_S$, with equality only if $\theta=0$, and $\tilde\rho_M>1$ if and only if $\theta^2\eta>1-\tilde\rho_S$. With $r=0$, $\tilde\rho_M=\theta^2(1+\eta)$.
\end{proposition}

The general $r$ is used for the qualitative predictions and for the simulations of Section~\ref{sec:general}. The empirical analysis does not estimate $r$: the structural illustration in the appendix imposes $r=0$, and comparisons with production use the curvature of $\tau^2$-bench in its components, a noisy proxy for $r$ measured on a different normalisation of scores.

Routing makes a model's value a sum over task types of a convex function of its success on each type: a model earns little on task types where a rival is better and a lot on the types it leads. If tasks differ in their bottlenecks ($\theta>0$), routing is sharp relative to quality differences (small $\sigma$) and the model faces competition ($\bar w<1$), the market rewards peaks even though every single task is O-ring. If every task needs every skill ($\theta=0$), routing cannot help and the market keeps the curvature $r$ of production.

\emph{Unequal task weights.} Buyers' task mix need not be uniform. If type-$k$ tasks have weight $\omega_k$ ($\sum_k\omega_k=1$) in buyers' work and in the O-ring term $G_j$, Propositions~\ref{prop:single} and~\ref{prop:multi} hold unchanged once the revealed curvature is defined relative to the $\omega$-weighted CES aggregator, with $s_k=\bar s_\omega(1+x_k)$, $\sum_k\omega_kx_k=0$ and $CV_\omega^2=\sum_k\omega_kx_k^2$: the proofs only replace $1/K$ by $\omega_k$, and the first-order terms still vanish because $\sum_k\omega_kx_k=0$. An estimator that weights components equally then measures dispersion in the wrong metric when buyers' work is concentrated on a few skills, and Section~\ref{sec:general} re-estimates the price curvature with weights taken from OpenRouter's token shares by use. The within-model test of Section~\ref{sec:mech} is the task-by-task counterpart: under task-matched demand, a model's usage in a use category should follow its rival-relative standing on the skills that carry weight in that category.

\emph{Specialised buyers.} Proposition~\ref{prop:single} assumes that each single-homing buyer has the full mix of tasks. Suppose instead that single-homing buyers specialise: a buyer of type $k$ has only type-$k$ tasks and commits one model to them. Model $j$'s share among type-$k$ buyers is then $w_{jk}$, and its value summed over buyer types is exactly $\Delta^M_j$ in equation~\eqref{eq:value}. Proposition~\ref{prop:multi} therefore also describes a market of specialised single-homers: the market routes by sorting buyers to models even if no buyer routes. The balanced-profile prediction of Proposition~\ref{prop:single} applies to generalist single-homers only.

\begin{proposition}[Routing costs]\label{prop:mix}
Suppose a share $\pi(\kappa)$ of buyers multi-home, decreasing in the cost $\kappa$ of integrating several models. The revealed curvature of aggregate value is $\tilde\rho(\kappa)=\tilde\rho_S+\lambda(\kappa)\,(\tilde\rho_M-\tilde\rho_S)$, where $\lambda(\kappa)\in[0,1]$ is the multi-homers' share of the marginal value of capability level and is decreasing in $\kappa$.
\end{proposition}

\emph{Who routes.} Proposition~\ref{prop:mix} takes the share of task-matched demand as given. Let buyers instead choose whether to integrate several models, at a cost $\kappa_i$ drawn from a distribution $F$. With $u_{jk}=vP_{jk}-p_j$ and $\bar u_j=\frac1K\sum_ku_{jk}$, the expected gain from routing is
\[
\Gamma=\sigma\Big[\frac1K\sum_{k=1}^K\log\sum_je^{u_{jk}/\sigma}-\log\sum_je^{\bar u_j/\sigma}\Big],
\]
and buyer $i$ routes if $\kappa_i\le\Gamma$, so that the share of routing demand is $\pi=F(\Gamma)$.

\begin{proposition}[The demand for routing]\label{prop:routing}
(i) $\Gamma\ge0$, with equality if and only if no model has a comparative advantage, that is, if $u_{jk}-\bar u_j$ is the same for all models $j$ in every task type $k$. (ii) Scaling up comparative advantages, replacing $u_{jk}$ by $\bar u_j+\lambda(u_{jk}-\bar u_j)$ with $\lambda>1$, raises $\Gamma$. (iii) Hence the routing share $\pi$, and by Proposition~\ref{prop:mix} the market's revealed curvature, rise when models' capability profiles become more jagged relative to one another and fall when integration costs rise.
\end{proposition}

\emph{Per-task routing frictions.} Integration costs need not be fixed. Sending one step of a task to a different model can lose context, add latency or require re-verification, and these frictions are larger for long, stateful work such as multi-step tool use than for self-contained queries. Let a buyer pay $\phi_k$ per type-$k$ task routed away from its primary model, and write the routing gain type by type, $\Gamma_k=\sigma\log\sum_je^{u_{jk}/\sigma}-S_k$, where $S_k$ is the single-homer's expected surplus on type-$k$ tasks, so that $\frac1K\sum_k\Gamma_k=\Gamma$. Ignoring the re-optimisation of the primary model, a buyer routes exactly the types in $R=\{k:\Gamma_k\ge\phi_k\}$. Routing is then partial and skill-specific: dispersion in the skills that bind in routed types is valued as in Proposition~\ref{prop:multi}, dispersion in the skills that bind in unrouted types as in Proposition~\ref{prop:single}, and the market's revealed curvature is a mixture as in Proposition~\ref{prop:mix} with weights given by the routed types' share of marginal value. This is a heuristic extension, not a separate result, but it has a testable implication: where switching models mid-task is costly, demand should look closer to generalist single-homing, and the premium for peaks should be weaker in those skills. The friction applies to switching models in the middle of a task, between the steps of an agent's trajectory for instance. It does not prevent a buyer from assigning whole tasks, tickets or workflows to different models, nor specialised applications from each choosing the model that suits their workload. Sorting at that level is compatible with high switching costs within a trajectory, and it is the kind of sorting that the evidence in Section~\ref{sec:mech} detects.

Routing pays only if models differ in what they are good at. Together with the positioning result below, the proposition implies that buyers' routing and sellers' specialisation reinforce each other: more specialised models make routing more valuable, and more routing makes specialised models more valuable. A fall in the cost of integrating several models, for example through routing services or agent frameworks that call different models for different steps, should therefore raise the market's curvature and the specialisation of new releases, and it may concentrate each task type on fewer models while spreading usage across more models overall.

\begin{proposition}[Rival entry]\label{prop:entry}
Let a rival with success profile $(P_{e1},\dots,P_{eK})$ enter. Under multi-homing, the change in model $j$'s value equals the change in $\Delta^M_j$ computed skill by skill and is concentrated on the task types in which the entrant is strong relative to $j$'s existing competitors. Under single-homing, the change in $\Delta^S_j$ depends on the entrant only through its aggregate utility and on $j$ only through $W_j$: two models with the same share lose the same value regardless of which skills the entrant excels in.
\end{proposition}

\emph{Product positioning.} The curvature also governs what labs choose to build. Suppose a lab chooses a profile on a capability frontier $\sum_k s_k=\bar S$ to maximise value. Near a balanced profile, value rises with dispersion if $\tilde\rho>1$ and falls if $\tilde\rho<1$ (by the definition of $\tilde\rho$). Under single-homing ($\tilde\rho_S\le1$) balanced profiles are locally optimal; when routing makes $\tilde\rho_M>1$, specialised profiles are preferred. As routing spreads (Proposition~\ref{prop:mix}), new releases should therefore become more specialised at a given capability level.

Proposition~\ref{prop:entry} gives a test that does not rely on the CES form. Holding a model's generic standing fixed, rival-driven changes in its skill-specific contribution should move its usage and price only if buyers route.

\emph{Prices and costs.} The revealed curvature is defined on value, and the hedonic estimates use prices. Markups and costs link the two (derivations in Appendix~\ref{app:proofs}). With Bertrand pricing and one price per task, the multi-homing markup is $\sigma/(1-H_j)$ with $H_j=\sum_kw_{jk}^2/\sum_kw_{jk}$, which rises with the dispersion of a model's shares across task types; markups therefore do not reverse the ranking of profiles implied by value. If, in addition, serving cost rises with a model's capability level but not with its dispersion, the curvature estimated from prices without cost controls satisfies $\hat\rho-1=(\tilde\rho-1)\,\beta_v/(\beta_v+\beta_c)$, where $\beta_v$ and $\beta_c$ are the value and cost slopes in the level of capability. Cost pulls price-based estimates toward one, from either side, and controlling for cost moves them toward the curvature of value. List prices also reflect pricing strategy that the model does not describe, which is why the paper relies on revealed curvature rather than on a supply side, and why usage, which buyers choose, is the second source of evidence.

\subsection{Testable restrictions}\label{sec:restrictions}

The model is flexible in one respect: by Proposition~\ref{prop:mix}, any market curvature between $\tilde\rho_S$ and $\tilde\rho_M$ can be rationalised by a suitable share of task-matched demand, and that share is not observed. A low aggregate curvature therefore does not reject the model, and a high one does not confirm it. The model nonetheless imposes restrictions that the data could violate:
\begin{enumerate}[label=(R\arabic*),leftmargin=*,itemsep=1pt]
\item \emph{Production.} Within a task, success is complementary in component skills (production curvature at most one). Violated if agentic scores aggregate their components additively or convexly.
\item \emph{Market at least as convex as production.} Revealed market curvature is never below the curvature of the shared O-ring term ($\tilde\rho_M\ge\tilde\rho_S\ge r$). Violated if markets penalise weak links more than the production technology does.
\item \emph{Where entry bites.} Under task-matched demand, an entrant reduces an incumbent's value through the task types in which the entrant is strong (Proposition~\ref{prop:entry}); under generalist single-homing, the skill composition of displacement is irrelevant. Violated if displacement on the entrant's weak skills hurt incumbents as much as displacement on its strong skills.
\item \emph{Rival-relative value.} Under task-matched demand, usage depends on where a model leads its rivals ($\Delta^M_j$) rather than on its own level. Violated if the own level dominated the rival margin.
\item \emph{Ordering by buyer type.} Buyers who spread tasks across models reveal at least as much curvature as generalist buyers who concentrate on one (Propositions~\ref{prop:single}--\ref{prop:mix}); specialised buyers behave like routers.
\end{enumerate}
In addition, if routing spreads, new releases should become more specialised at a given capability level. (R1) is tested in Section~\ref{sec:inside}, (R2) in Sections~\ref{sec:hedonic}--\ref{sec:demand} and~\ref{sec:general}, (R3)--(R5) in Section~\ref{sec:mech}. (R5) is the weakest: generalist single-homers are rare in public data, so it is tested only on the closest available proxy.

\section{Empirical framework}\label{sec:framework}

The model implies that the market's aggregation of capabilities is an equilibrium object that can lie anywhere between the curvature of production and well above one. The empirical strategy is to estimate this revealed curvature directly, without imposing a market structure, and then to test the model's mechanism separately.

\subsection{A CES capability aggregator}

Model $j$ has a vector of capabilities $s_j=(s_{j1},\dots,s_{jK})$, measured by its scores on $K$ benchmarks and normalised to $(0,1]$. The value of the model to a user is a function of a scalar aggregate,
\begin{equation}\label{eq:ces}
V_j(\rho,w)=\Big(\sum_{k=1}^K w_k\, s_{jk}^{\rho}\Big)^{1/\rho},\qquad w_k\ge0,\ \ \sum_k w_k=1 .
\end{equation}
The curvature $\rho$ governs how capabilities substitute for each other \citep{arrow1961}. At $\rho=1$ the aggregate is the weighted mean, which is what a composite leaderboard index assumes. As $\rho\to0$ it becomes the Cobb-Douglas (geometric) mean, and as $\rho\to-\infty$ it becomes $\min_k s_{jk}$: the model is only as good as its weakest component. This is the O-ring limit \citep{kremer1993,jones2011}. If a task requires every component to succeed, and component failures are independent, the task success rate is $\prod_k s_{jk}$, which has unitary elasticity in each component, like the Cobb-Douglas case. Values of $\rho>1$ mean that the market pays for peaks: one outstanding capability is worth more than balanced competence at the same mean.

The elasticity of substitution between capabilities is $1/(1-\rho)$. The parameter is the model-side counterpart of the task complementarity in \citet{gansgoldfarb2026}, who argue that linear exposure indices overstate job displacement when tasks are O-ring complements, and of the benchmark-deployment mismatch in \citet{gans2026ajiw}. Both papers are theoretical; this paper estimates $\rho$.

\subsection{Mapping to prices and quantities}

\emph{Hedonic prices.} In a hedonic equilibrium \citep{rosen1974} the log price of model $j$ in month $t$ is
\begin{equation}\label{eq:hedonic}
\log p_{jt}=\lambda_t+\mu_{\ell(j)}+x_j'\gamma+\beta\log V_j(\rho,w)+\varepsilon_{jt},
\end{equation}
with month effects $\lambda_t$, lab effects $\mu_{\ell(j)}$ and controls $x_j$ (open weights, reasoning mode). The price function is a reduced form that reflects demand together with costs and markups, not any single user's utility \citep{pakes2003}. Estimating $(\rho,w,\beta)$ by non-linear least squares asks which aggregation of capabilities best explains how firms price their models.

\emph{Demand.} Let $q_{jcm}$ be the tokens model $j$ processes in use category $c$ and month $m$ on OpenRouter. A logit market-share equation \citep{berry1994} within category-months gives
\begin{equation}\label{eq:demand}
\log q_{jcm}=\eta_{cm}+\mu_{\ell(j)}+x_{jm}'\gamma+\alpha\log p_{jm}+\beta_c\log V_j(\rho_c,w)+\xi_{jcm},
\end{equation}
where $\eta_{cm}$ absorbs category size and the outside option. The curvature can differ by category, and on the O-ring logic it should: tasks that chain many steps (agentic coding) should be closer to the O-ring limit than tasks in which one strong capability suffices (trivia, translation).

\subsection{Identification}

Identification depends on the following features of the data.

\emph{The general factor.} Benchmark scores are highly correlated across models \citep{burnell2023,ilic2024}. If capabilities were perfectly collinear, every $V_j(\rho,w)$ would be a monotone transform of the same index and $\rho$ would only be identified through functional form. What identifies $\rho$ is \emph{jaggedness}: variation in the dispersion of a model's capabilities at a given level. A second-order expansion of \eqref{eq:ces} around equal scores \citep{kmenta1967} makes this explicit. With equal weights,
\begin{equation}\label{eq:kmenta}
\log V_j\approx\log\bar s_j+\frac{\rho-1}{2}\,CV_j^2 ,
\end{equation}
where $\bar s_j$ is the mean score and $CV_j$ the coefficient of variation across components. Holding the mean fixed, a more jagged model is worth less if $\rho<1$ and more if $\rho>1$. The coefficient on $CV^2$ relative to the coefficient on $\log\bar s$ identifies $\rho$; Section~\ref{sec:data} shows how much of this variation the data contain.

\emph{Normalisation, prices and weights.} Benchmarks differ in difficulty, so the baseline maps each score to its percentile among all models evaluated on that benchmark (robustness checks use the raw score, the share of the best score and a logit-z transform; Appendix~\ref{app:est}). Equation~\eqref{eq:hedonic} is an equilibrium relation in which markups, costs and lab strategy enter $\varepsilon$; lab and family fixed effects absorb level differences in pricing strategy, and the demand side, which uses quantities chosen by users, gives an independent estimate. The baseline imposes equal weights, as the Artificial Analysis composite does; weights from buyers' task mix and free weights are checks, and the latter are partly substitutable with the curvature.

\subsection{The baseline estimator}\label{sec:estimator}

Equations~\eqref{eq:hedonic} and~\eqref{eq:demand} can be estimated by non-linear least squares or maximum likelihood over $\rho$. That estimator is the natural first step, and it ranks aggregators by fit, but it has a defect that matters here: capability enters in logs, and when the outcome is convex in the level of capability and level and dispersion are correlated across models, convexity in the level loads onto the curvature. Section~\ref{sec:general} shows, with data simulated from the model of Section~\ref{sec:model}, that this estimator places curvature well above one even when the truth is below one. The baseline estimates in this paper therefore use a \emph{flexible-level} estimator that identifies curvature only from dispersion at a given level. For an outcome $y$ (log price, a token share or an application's share),
\begin{equation}\label{eq:flex}
y_{j\cdot}=f(\log\bar s_j)+\gamma\,CV_j^2+\text{fixed effects and controls}+e_{j\cdot},\qquad \hat{\tilde\rho}=1+\frac{2\hat\gamma}{\overline{f'}},
\end{equation}
where $f$ is a cubic in standardised log mean capability and $\overline{f'}$ its average slope. By equation~\eqref{eq:kmenta}, $\hat{\tilde\rho}$ is the local revealed curvature. A companion regression replaces $CV^2$ by the log of the weakest component, given the same cubic: a negative coefficient means that, at a given level, a model with a lower floor is valued more, which is incompatible with weak-link aggregation whatever the functional form. For prices the regression is linear; for usage shares and application choices it is a fractional multinomial logit \citep{papkewooldridge1996,mullahy2015} within choice sets. In usage shares simulated from the model, the median estimate is below one in every design in which the true curvature is below one, and the estimator understates curvature when the truth is above one, so it is conservative about a premium for peaks.

\emph{Inference.} The same models appear in many months, categories and applications, and versions of a model line share training data and design. All baseline intervals therefore resample model families; a resampled family enters every month, category or choice set in which it is offered, with multiplicity weights, and application-level intervals resample families and applications together. Intervals that resample months, category-months or applications alone are much narrower and are not used. The non-linear CES estimates, their pooling across sources and the comparisons of fit across aggregators are reported in Appendix~\ref{app:ces}.

\section{Data}\label{sec:data}

\subsection{Capabilities and prices}

The capability data come from Artificial Analysis (AA), which evaluates language models on a common battery of benchmarks under identical conditions, revised between versions of its index, and publishes the scores, the composite Intelligence Index and list prices \citep{aa2026}. We assemble an archive of AA's public leaderboard pages from captures in the Internet Archive's Wayback Machine \citep{wayback2026}, available on most days from January 2024 to October 2026, and from daily snapshots of AA's free API from late October 2026, and collapse it to a model-by-month panel. Over its full span it covers \NModelsAA{} models. The baseline component set is the ten benchmarks of version 3 of the Intelligence Index, which AA weights equally: MMLU-Pro, GPQA Diamond, Humanity's Last Exam (HLE), LiveCodeBench, SciCode, AIME 2025, IFBench, AA-LCR (long-context reasoning), $\tau^2$-bench (agentic tool use) and Terminal-Bench Hard (agentic coding). \NFull{} models have all ten scores. AA does not report MMLU-Pro, LiveCodeBench or AIME 2025 for models released after January 2026, so the full-component models were all released by January 2026; the panels below follow them as newer models enter the market. For each model and benchmark we take the median score over the months in which it is reported, so the capability vector is a fixed model characteristic. The equal-weight mean of the raw scores reproduces the published v3 index almost exactly (correlation \CorrMeanAA), and we use it as the ``AA composite'' throughout.

Prices are AA's blended list prices in US dollars per million tokens, with input and output tokens weighted 3:1. The hedonic sample contains every model-month with a positive price and all ten components between September 2025 (when the v3 battery was complete) and November 2026: \NPriceObs{} model-months, \NPriceModels{} models from \NLabs{} labs over \NMonths{} months. An extended sample from July 2024 uses the same models' earlier prices. The archive's September and October 2026 snapshots lack AA's model identifiers. We restore them by matching each model's slug to the identifier it carries in the other months, which recovers \IuRestSep{} and \IuRestOct{} priced model-months; capability scores use only months with native identifiers, so the restoration changes the price panel and nothing else. November 2026 is a single snapshot taken on 4 November, and trends are computed on calendar months. Of the \FlowAA{} models that AA lists between September 2025 and November 2026, \FlowTen{} have all ten components, \FlowPriced{} of them have a positive price, \FlowDem{} appear in the OpenRouter category data with a price, and \FlowApp{} appear in the application panel.

\subsection{Usage}

OpenRouter routes API traffic to models from most major developers, and its Data API reports weekly token counts for the 50 or so most-used models in each of twelve use categories, one of which (SEO) is a subcategory of marketing \citep{openrouter2026}. Matching these to AA gives \NDem{} model-category-month observations for \NDemModels{} models with all ten components and a price, between \DemMzero{} and \DemMone. Because models released after January 2026 lack the full battery, the share of category tokens that goes to full-component models falls from about 90\% in late 2025 to about a third in March 2026 and below 5\% from August 2026, so in later months the estimates rest on the relative usage of older models. The categories range from programming, the main agentic use on the platform, to roleplay, translation and trivia. We group them into coding, technical (technology, science), knowledge (academia, health, legal, finance, trivia) and language/chat (translation, roleplay, marketing). A second usage source is OpenRouter's public application pages, which list each application's top models and their monthly tokens; captures in the Wayback Machine give an application-by-model panel for April--November 2026 (Section~\ref{sec:mech}). AA also reports how many input and output tokens each model used to run its benchmark battery, which converts per-token prices into per-task costs; we take each model's median count over snapshots, so the battery behind the count follows the index version in force when the model was evaluated. LMArena Elo ratings \citep{chiang2024}, which measure pairwise preferences of chat users, are available for only \NA{} of the full-component models and serve as a side check.

\subsection{How jagged are models?}

Appendix Table~\ref{tab:desc} describes the components. The general factor is strong: the mean pairwise correlation of percentile scores is \CorrOff, and the first principal component accounts for a share \PCone{} of the variance. Jaggedness is nonetheless substantial. Appendix Figure~\ref{fig:jagged}(a) plots each model's weakest component against its mean: at a given mean the minimum varies by 20 to 40 percentile points, and for \ShareLow{} of models the weakest component lies more than 25 points below the mean. Claude 4 Sonnet without reasoning, for example, ranks at the 87th percentile on MMLU-Pro and the 69th on Terminal-Bench Hard but at the 10th on HLE, and DeepSeek V3.2 Speciale, with a mean percentile of 0.74, sits at the 3rd percentile on $\tau^2$-bench. Long-context reasoning and HLE are the most frequent weakest links, followed by $\tau^2$-bench and IFBench. Panel (b) shows that every benchmark contributes deviations of both signs.

The relevant question for identification is how much a CES aggregate at a given $\rho$ differs from the mean. Regressing $\log V_j(\rho)$ on $\log\bar s_j$ across models, the residual share of variance is \ResidMfive{} at $\rho=-5$ and \ResidMin{} at the min, but only \ResidFive{} at $\rho=5$. Aggregators that punish weak links are therefore distinguishable from the mean in these data; aggregators that reward peaks are harder to distinguish, which shows up below as wide upper confidence bounds.

\section{Production: complementarity inside tasks}\label{sec:inside}

The O-ring view of agents is a claim about production: a multi-step task fails if any step fails \citep{ord2025}, and tasks that combine capabilities are held back by the weakest of them \citep{zhong2024weakest}, so agentic success should be a multiplicative or min-like function of the component skills it uses. The AA battery allows a direct check, because two of its components are agentic ($\tau^2$-bench, tool use in customer-service simulations; Terminal-Bench Hard, multi-step command-line tasks) and eight are not. If the O-ring view is right, agentic scores should be explained better by a weakest-link or multiplicative function of the eight non-agentic scores than by an additive, IRT-style function.

\begin{table}[htbp]\centering
\small
\caption{Are agentic scores a weakest-link function of component capabilities?}\label{tab:mult}
\begin{threeparttable}
\begin{tabular}{lcccc}
\toprule
& \multicolumn{2}{c}{$\tau^2$-bench} & \multicolumn{2}{c}{Terminal-Bench Hard} \\
\cmidrule(lr){2-3}\cmidrule(lr){4-5} Functional form & In-sample $R^2$ & CV $R^2$ & In-sample $R^2$ & CV $R^2$ \\
\midrule
Linear in scores & 0.644 & 0.603 & 0.754 & 0.719 \\
Linear in logits (IRT-style) & 0.614 & 0.553 & 0.727 & 0.695 \\
Cobb-Douglas (free exponents) & 0.493 & 0.432 & 0.702 & 0.680 \\
CES, equal weights & 0.417 & 0.375 & 0.588 & 0.576 \\
CES, free weights & 0.486 & 0.437 & 0.652 & 0.622 \\
Weakest link ($\min_k$) & 0.287 & 0.237 & 0.350 & 0.333 \\
\addlinespace
CES $\hat\rho$, equal weights [95\% CI] & \multicolumn{2}{c}{\ensuremath{-}0.18 [\ensuremath{-}8.97, 0.66]} & \multicolumn{2}{c}{0.77 [0.09, 1.26]} \\
CES $\hat\rho$, free weights & \multicolumn{2}{c}{\ensuremath{-}1.50} & \multicolumn{2}{c}{2.57} \\
\bottomrule
\end{tabular}
\begin{tablenotes}[flushleft]\footnotesize
\item \textit{Notes:} Model-level regressions for the 261 AA models with all ten components; regressors are the eight non-agentic components, plus release-quarter fixed effects. Predictions are evaluated on the raw score scale. CV: 10-fold cross-validation by model, repeated 5 times. CES and min forms use scores as a share of the best score.
\end{tablenotes}
\end{threeparttable}
\end{table}

Table~\ref{tab:mult} compares functional forms by in-sample and 10-fold cross-validated $R^2$, evaluated on the raw score scale. The weakest-link form is the worst predictor of both agentic scores (CV $R^2$ \CVTauMIN{} for $\tau^2$-bench and \CVTBMIN{} for Terminal-Bench Hard). The additive forms predict best out of sample, linear in scores (\CVTauL{} and \CVTBL) and linear in logits (\CVTauIRT{} and \CVTBIRT). Within the CES family, which is fitted in logs, the curvature is \emph{below} one. For $\tau^2$-bench $\hat\rho=\RhoTau$ (interval $[\RhoTaulo,\RhoTauhi]$), close to Cobb-Douglas and excluding additivity; for Terminal-Bench Hard $\hat\rho=\RhoTB$ ($[\RhoTBlo,\RhoTBhi]$). The $\tau^2$-bench interval needs care, however. In logs, the weakest-link aggregate fits it about as well as the additive aggregate (within-$R^2$ \RtwoTauMin{} against \RtwoTauAdd, and \RtwoTauEq{} at $\hat\rho$; Appendix Figure~\ref{fig:profile}), so the profile is flat to the left of Cobb-Douglas and the lower bound of the interval is far out. The min form loses on the level scale and out of sample, which is where Table~\ref{tab:mult} evaluates it.

The flexible-level estimator used for market outcomes in the rest of the paper, applied to production on percentile scores with inference over model families, gives \BlTau{} for $\tau^2$-bench ($[\BlTaulo,\BlTauhi]$) and \BlTb{} for Terminal-Bench Hard ($[\BlTblo,\BlTbhi]$; Table~\ref{tab:baseline}, panel a). The coefficient on the log weakest component is positive for $\tau^2$-bench (\BlTauMin, $[\BlTauMinlo,\BlTauMinhi]$), as complementarity in production implies, and the opposite of its sign in prices. Production curvature is imprecise, and its level depends on the scale on which scores enter; Section~\ref{sec:general} compares production and market curvature on common scales.

Tool use, the agentic skill that $\tau^2$-bench measures, is therefore complementary in its inputs, in the sense that a balanced profile of component skills produces more tool-use success than the same average with gaps, but it is far from the weakest-link limit. The free-weight CES puts most of the weight for $\tau^2$-bench on IFBench (instruction following) and GPQA, and for Terminal-Bench Hard on HLE, SciCode and long-context reasoning; these are plausible bottlenecks for the respective tasks. The contrast with Section~\ref{sec:hedonic} is the paper's central tension: complementarity is visible in how tool-use performance is \emph{produced}, but it is not visible in how models are \emph{priced}.

\section{What markets reveal: prices}\label{sec:hedonic}

\begin{table}[htbp]\centering
\scriptsize
\caption{Baseline estimates: flexible-level local curvature}\label{tab:baseline}
\begin{threeparttable}
\begin{tabular}{lccccc}
\toprule
& $\hat{\tilde\rho}$ & 95\% CI & $\Pr^*(\tilde\rho\le1)$ & $\beta_{\min}$ [95\% CI] & Resampled \\
\midrule
\multicolumn{6}{l}{\textit{(a) Production: agentic success on the eight non-agentic components}}\\
$\tau^2$-bench & 0.88 & [\ensuremath{-}1.96, 2.18] & 0.585 & 0.48 [0.11, 0.88] & families \\
Terminal-Bench Hard & 0.79 & [0.10, 1.08] & 0.925 & 0.13 [\ensuremath{-}0.06, 0.40] & families \\
\addlinespace
\multicolumn{6}{l}{\textit{(b) List prices, ten components}}\\
Lab effects (baseline) & 2.24 & [0.44, 4.20] & 0.068 & \ensuremath{-}0.38 [\ensuremath{-}0.65, \ensuremath{-}0.06] & families \\
Family effects (within families) & 1.58 & [\ensuremath{-}2.29, 2.65] & 0.406 & \ensuremath{-}0.20 [\ensuremath{-}0.46, 0.15] & families \\
Family-month means (between families) & 3.71 & [\ensuremath{-}1.68, 6.75] & 0.080 & \ensuremath{-}0.55 [\ensuremath{-}0.97, \ensuremath{-}0.08] & families \\
\addlinespace
\multicolumn{6}{l}{\textit{(c) Usage: OpenRouter category-month token shares}}\\
All categories & 1.78 & [\ensuremath{-}3.34, 3.86] & 0.336 &  & families \\
Without the five highest-usage models & \ensuremath{-}1.47 & [\ensuremath{-}6.53, 1.01] & 0.970 &  & families \\
\addlinespace
\multicolumn{6}{l}{\textit{(d) Application choices}}\\
Labs the application uses & 2.87 & [\ensuremath{-}0.28, 5.14] & 0.090 &  & fam.\ + apps \\
All offered models & 2.08 & [0.05, 4.44] & 0.180 &  & fam.\ + apps \\
\bottomrule
\end{tabular}
\begin{tablenotes}[flushleft]\footnotesize
\item \textit{Notes:} Flexible-level estimator of equation~\eqref{eq:flex}: outcome on a cubic in standardised log mean percentile capability and $CV^2$; $\hat{\tilde\rho}=1+2\hat\gamma/\overline{f'}$. $\beta_{\min}$: coefficient on the log weakest component given the same cubic (negative = a lower floor is valued more). Panel (a): log success rate, release-quarter effects. Panel (b): log list price, month and lab effects (or family effects, or family-month means), open-weights and reasoning controls. Panels (c)--(d): fractional multinomial logit within category-months or application-months with log price, open-weights and reasoning controls. Intervals and $\Pr^*$ from bootstrap draws resampling model families (98 in the price panel; 200 draws for production, 500 for prices and usage) or, in panel (d), families and applications together (200 draws); a resampled family enters every choice set in which it is offered.
\end{tablenotes}
\end{threeparttable}
\end{table}

Table~\ref{tab:baseline} collects the baseline estimates from every source, and this section discusses prices (panel b). Holding mean capability flexibly fixed, a model's weakest component carries a \emph{negative} price premium. The coefficient on its log is \PrAcrMin{} ($[\PrAcrMinlo,\PrAcrMinhi]$, bootstrap over model families; a share \PrAcrMinP{} of draws at or above zero). At a given average, a model with a lower floor sells at a higher price, which no weak-link aggregator can produce. The local curvature is \PrAcr{} ($[\PrAcrlo,\PrAcrhi]$), at or below one in a share \PrAcrP{} of draws. List prices thus point to a premium for peaks without establishing it at conventional levels.

Raw comparisons show why the regressions condition on lab effects. In August 2026 Claude 4 Sonnet without reasoning, with a mean percentile of 0.51 and its weakest score at the 10th percentile, listed at \$6.00 per million blended tokens, against \$0.26 for gpt-oss-120b at low reasoning effort, which has a similar mean (0.53) and no score below the 31st percentile. DeepSeek V3.2 Speciale points the other way. In January 2026 it listed at \$0.43, against \$3.44 for Gemini 2.5 Pro, whose mean is the same (0.74) but whose weakest score is at the 55th percentile rather than the 3rd. Pairs like these mix capability profiles with each lab's pricing strategy, and the estimates above compare profiles net of lab effects.

Comparing how well different aggregators fit prices leads to the same conclusion. Fitting the CES aggregator by non-linear least squares (Appendix Table~\ref{tab:hedonic}), the weakest-link aggregate has a within-$R^2$ of \RtwoMin, against \RtwoAdd{} for the arithmetic mean, and the Cobb-Douglas form, which independent component failures would imply, fits worse than the mean (\RtwoCD). The fit profile is flat between roughly 1 and 3 and falls steeply for negative values (Appendix Figure~\ref{fig:profile}); weak-link aggregators are far from the mean in these data (Section~\ref{sec:data}), so the market's indifference to them is informative. The non-linear estimator places the curvature at \RhoH, but Section~\ref{sec:general} shows that it overstates curvature in data simulated from the model, so its magnitudes are not used.

\emph{Per-token prices or per-task costs?} List prices are per token, but models differ greatly in how many tokens they spend on the same work: the standard deviation of log output tokens used to run AA's benchmark battery is \TcSdTok, and reasoning models spend the most. Using AA's token counts, we compute each model's cost of running the battery at each month's list prices. With per-task cost as the dependent variable (Appendix Table~\ref{tab:cost}), capability explains a third more of the variation and the non-linear estimate of the curvature rises to \TcRho{} ($[\TcLo,\TcHi]$); a verbosity control in the per-token regression gives \TvRho{} ($[\TvLo,\TvHi]$). The direction is the same as in list prices; the magnitudes inherit the upward bias of the non-linear estimator.

\subsection{Threats to interpretation}

\emph{Measurement error.} The minimum of noisy scores is noisier than their mean, so a weakest-link market could look additive if scores were noisy enough. A Monte Carlo that keeps the observed scores as the truth, simulates prices under a known $\rho$ and perturbs the scores with binomial noise based on each benchmark's item count shows the opposite (Appendix Table~\ref{tab:meas}): noise pulls the estimator toward the middle of the range, a true $\rho=-5$ is estimated at a median of \SimMfiveMed{} (\SimMfiveMedThree{} with three times the noise), and at most \SimMfiveGe{} of replications from complementary truths produce $\hat\rho\ge1$. A SIMEX correction \citep{cookstefanski1994} leaves the estimate essentially unchanged (\SimexRho), and among \PairN{} same-month pairs with nearly equal means, the model with the higher minimum sells at a \emph{lower} price (\PairMin, $[\PairMinlo,\PairMinhi]$).

\emph{Costs, controls and inference.} Controlling for serving-cost proxies \emph{raises} the estimate to \RhoCost, as the cost remark in Section~\ref{sec:model} predicts, and in more than twenty specifications (Appendix Tables~\ref{tab:robust} and~\ref{tab:ident}) the weakest-link form is never close to the best fit. The weakest-link coefficient in the horse race is negative in every control set, in every leave-one-benchmark-out sample (\LooRaceMin{} to \LooRaceMax) and under clustering by family or lab, and unobservables would have to be \OsRaceDelta{} times as important as the observed controls to remove it \citep{oster2019}. The premium for peaks is more fragile. With month effects only the curvature is \NlsM; it reaches \NlsMBase{} once the reasoning and open-weights indicators enter and \NlsFull{} with lab effects as well. Since reasoning mode shapes capability profiles, conditioning on it could be questioned; estimated separately within classes, the curvature is \SbNR{} for non-reasoning and \SbR{} for reasoning models, above one but imprecise, and open-weight prices, set by competing hosts close to serving cost, are uninformative (\SbO). Resampling the \FamN{} model families rather than the \FamModels{} models leaves the price curvature at \FmP{} ($[\FmPlo,\FmPhi]$; Appendix Table~\ref{tab:family}). The price evidence comes from comparisons across model families (Table~\ref{tab:baseline}, panel b). On family-month means the weakest-link coefficient is \PrBtwMin{} ($[\PrBtwMinlo,\PrBtwMinhi]$); with family effects it is \PrWitMin{} ($[\PrWitMinlo,\PrWitMinhi]$) and the curvature \PrWit{} ($[\PrWitlo,\PrWithi]$). This is not for lack of variation within families: among the \FvNmod{} full-component models in the \FvNfam{} families with more than one member, \FvCvAll\% of the variance of $CV^2$ and \FvMinAll\% of the variance of the log weakest component, net of a cubic in mean capability, lie within families (\FvCvPr\% and \FvMinPr\% among priced models). Within-family dispersion is also not simply a by-product of scale or reasoning mode: family-demeaned regressions on reasoning mode, release order and log parameter count explain \FvCvRtwo{} of the within-family variance of $CV^2$ and \FvMinRtwo{} of that of the log minimum (\FvParN{} models in \FvParFam{} families with reported sizes). Jaggedness therefore varies within families, and the within-family estimates are imprecise for a different reason. They rest on fewer and noisier price comparisons (among family-months with at least two priced models, \FvPriceWithin\% of the month-demeaned variance of log prices lies within the family-month). The price results therefore describe how list prices vary with capability profiles across product lines, and that variation need not reflect buyers' valuation alone. A lab that builds a line for agentic coding or deep reasoning may face higher serving costs per request, amortise more post-training, or target buyers with a higher willingness to pay than a lab building a general-purpose line, and any of these would appear as a price premium for specialised profiles across families. The demand-side evidence that buyers do not penalise weak links comes from application choices (Section~\ref{sec:mech}).

\emph{Prices set by rule of thumb.} If labs priced models by their leaderboard average, prices would favour the average mechanically, whatever buyers value. Outcomes chosen by buyers address this. In OpenRouter usage, the weakest-link aggregate explains less than half as much as the mean (within-$R^2$ \DemRtwoMin{} against \DemRtwoAdd), although usage alone does not reject the Cobb-Douglas form (a share \DemPleZero{} of draws at or below zero). In application choices, the weakest-link and Cobb-Douglas aggregates fall short of the best fit by \ApAllLLmin{} and \ApAllLLcd{} log-likelihood points. Buyers' own choices therefore reject weak-link aggregation as well.
\section{What markets reveal: usage}\label{sec:demand}

Because list prices reflect lab positioning and cost structures as well as willingness to pay, we turn next to quantities that users choose. Fitting the flexible-level fractional logit of equation~\eqref{eq:flex} to OpenRouter's monthly token shares within each use category, with log price, open-weights and reasoning controls (Table~\ref{tab:baseline}, panel c), gives the market-level curvature. It is \Mk, but usage shares are too noisy to be informative once the same models are allowed to recur across categories and months: resampling model families gives an interval of $[\MkFamlo,\MkFamhi]$, with a share \MkFamP{} of draws at or below one, and dropping the five highest-usage models turns the estimate negative (\MkTop). Intervals that resample category-months are much narrower because the same models appear in every category, and they understate the uncertainty. On its own, platform-wide usage neither establishes a premium for peaks nor rejects complementary aggregation.

The ranking of aggregators by fit is more informative than the magnitude. In a log-linear demand equation with a price coefficient from within-model price changes and category-month and lab effects (Appendix~\ref{app:ces}), the weakest-link aggregate explains less than half as much of usage as the mean (within-$R^2$ \DemRtwoMin{} against \DemRtwoAdd), and with free weights usage loads on Terminal-Bench Hard and $\tau^2$-bench: buyers reward agentic capability. The price coefficient used there is small, $\hat\alpha=\AlphaD$ (SE \AlphaDse); an event study around price cuts of at least 25\% (\PcN{} models) shows no pre-trend and an implied elasticity of \EvElast{} (Appendix Figure~\ref{fig:event}), and differentiation instruments in the spirit of \citet{gandhihoude2019} have weak first stages (Appendix Table~\ref{tab:cf}). The flexible-level estimates above do not depend on $\alpha$, because log price enters the share equation directly; the welfare figures of Section~\ref{sec:index} do, and Appendix Table~\ref{tab:alpha} reports them for price coefficients between $-0.4$ and $-2.5$.

OpenRouter's category data list each category's top 50 models by week, so small models drop out of the choice sets in some weeks. Restricting to models observed in at least six months, which limits this truncation, leaves the ranking of aggregators unchanged (Appendix~\ref{app:ces}). O-ring theories predict lower curvature for agentic uses, but no category estimate is significantly below one (Appendix Figure~\ref{fig:demandcat}).

\section{The mechanism: sorting demand to strengths}\label{sec:mech}

The model attributes the premium for peaks to demand that is matched to models task by task, either because buyers route or because specialised buyers choose the model that is best at their task. It implies that a model's value depends on where it leads its rivals and falls when an entrant overtakes it on those skills (Proposition~\ref{prop:entry}), and that, as this kind of demand spreads, labs build more specialised models. This section tests these implications. The data can show whether demand sorts by skill and by use, across models, within models across uses and over time as entrants arrive. None of the tests observes which model each request is sent to. They cannot distinguish routing within a buyer from the sorting of specialised buyers, which the model treats alike, and they do not show that applications route individual tasks to different models, so routing within applications remains one reading of the evidence that the tests can support but not establish.

\subsection{Rival-relative contribution}

The empirical counterpart of $\Delta^M_j$ in equation~\eqref{eq:value} replaces $vP_{jk}-p_j$ by the capability score and $\sigma/v$ by a temperature $\tau$:
\begin{equation}\label{eq:mc}
MC_j=-\tau\sum_k\log\big(1-w_{jk}\big),\qquad w_{jk}=\frac{e^{s_{jk}/\tau}}{\sum_i e^{s_{ik}/\tau}} ,
\end{equation}
the loss in routed value when model $j$ is withdrawn from the month's offered set. It is large for models that lead on some skill and near zero for models that lead on none, however balanced.

In usage, the rival margin alone explains more than the model's own level (within-$R^2$ \McUseRmc{} against \McUseRmean{} at $\tau=0.10$), and once both enter, the own level is no longer significant (\McUseMeanB, SE \McUseMeanSe) while the rival margin is (\McUseB, SE \McUseSe; Appendix Table~\ref{tab:mech}). In prices the rival margin adds explanatory power (\McPriceB, SE \McPriceSe) but the own level remains the main determinant.

\subsection{Task matching within models}

The cross-section and the entry designs compare different models, which may differ in quality, price, reliability or lab strategy in ways the controls miss. OpenRouter reports usage separately for twelve use categories, and a model appears on average in \TmCats{} of them each month. This allows a comparison \emph{within} a model across tasks, in which model-by-month fixed effects absorb everything common to the model across uses, including its price, brand and overall quality. Task-matched demand, whether through routing or through specialised buyers, predicts that a model's usage is higher in the categories where it is strong relative to its rivals. Generalist single-homing predicts no such pattern, because a single-homer's choice does not depend on the use.

For each category we compute the model's rival-relative contribution on the components relevant to that category, the counterpart of equation~\eqref{eq:mc} restricted to those components, and regress log weekly tokens on it with model-by-month and category-by-month fixed effects and category-specific slopes on the model's mean capability and log price. The mapping from categories to components was written down before any estimate was run: coding and agentic coding benchmarks for programming and technology, knowledge benchmarks for academia, health, law, finance and trivia, mathematics for science and finance, long-context reading for academia, law and finance, and instruction following for the language and chat categories. The Artificial Analysis battery has no multilingual or creative-writing benchmark, so translation, roleplay and the two marketing categories are mapped only to instruction following, and were flagged in advance as weakly mapped.

\begin{table}[htbp]\centering
\scriptsize
\caption{Task matching within models across use categories}\label{tab:taskmatch}
\begin{threeparttable}
\begin{tabular}{lcccc}
\toprule
 & (1) & (2) & (3) & (4) \\
Outcome & \multicolumn{1}{c}{Log tokens} & \multicolumn{1}{c}{Log tokens} & \multicolumn{1}{c}{In top 50} & \multicolumn{1}{c}{In top 50} \\
Categories & \multicolumn{1}{c}{all categories} & \multicolumn{1}{c}{well-mapped} & \multicolumn{1}{c}{all categories} & \multicolumn{1}{c}{well-mapped} \\
\midrule
\multicolumn{5}{l}{\textit{Category-relevant rival-relative contribution, $\log MC_{jcm}$}}\\
Coefficient & 0.056 & 0.304 & \ensuremath{-}0.019 & 0.026 \\
SE, model & (0.053) & (0.084) & (0.013) & (0.024) \\
SE, family & [0.050] & [0.087] & [0.014] & [0.026] \\
Permutation $p$ & 0.314 & 0.002 & 0.780 & -- \\
\addlinespace
\multicolumn{5}{l}{\textit{Category-relevant mean percentile, $S_{jc}$}}\\
Coefficient & 0.518 & 2.721 & \ensuremath{-}0.051 & 0.322 \\
SE, model & (0.358) & (0.563) & (0.098) & (0.147) \\
Permutation $p$ & 0.164 & $<$0.002 & -- & 0.052 \\
\midrule
Observations & 5375 & & 10224 & \\
Models & 107 & & & \\
\bottomrule
\end{tabular}
\begin{tablenotes}[flushleft]\footnotesize
\item \textit{Notes:} Each column is a regression of an outcome for model $j$ in OpenRouter use category $c$ and month $m$ on the model's capability on the skills relevant to $c$, with model-by-month and category-by-month fixed effects and category-specific slopes on the model's mean capability and log price. Model-level quality, price, brand and lab strategy are absorbed by the model-by-month effects. The mapping from categories to AA components was fixed and recorded before estimation (Appendix~\ref{app:data}); column (1) is the pre-specified primary specification. Well-mapped categories exclude translation, roleplay and the two marketing categories, for which AA v3 has no matching benchmark. Columns (3)--(4): indicator that the model is among a category's top 50, over all categories for model-months observed in at least one. Permutation $p$: share of 500 random mappings with the same number of components per category that give a coefficient at least as large.
\end{tablenotes}
\end{threeparttable}
\end{table}

The pre-specified primary specification, over all twelve categories, does not detect task matching: the coefficient is \TmIM{} (SE \TmIMSe), and a share \TmIMP{} of random mappings with the same number of components per category give a larger one (Table~\ref{tab:taskmatch}, column 1). In the eight categories for which the battery contains matching benchmarks, the pre-specified secondary specification, the coefficient is \TmISM{} (SE \TmISMSe{} by model, \TmISMSeF{} by family), and only a share \TmISMP{} of random mappings give one as large (column 2). A model's usage is higher in the categories where it leads its rivals on the relevant skills, by about \TmStdS{} log points for a within-model standard deviation of the regressor. The category-relevant mean percentile gives the same pattern (\TmISS, SE \TmISSSe), and none of the \TmNperm{} random mappings gives a coefficient as large. On the extensive margin, whether the model is among a category's top 50, the effect is small and appears only in the well-mapped categories with the mean percentile (\TmESS, SE \TmESSSe; $p=\TmESSP$). The evidence for task matching within models is therefore strong where the benchmarks measure the skills a category uses, and absent where they do not, although it cannot by itself distinguish routing within buyers from sorting of specialised buyers, which the model treats alike. In an independent period, May--August 2025, which no other estimate uses, the same pre-specified test gives a similar but weaker picture. The primary specification is again null (\HoAM, SE \HoAMSe), and in the well-mapped categories the category-relevant mean percentile has a coefficient of \HoSS{} (SE \HoSSSe; permutation $p=\HoSSP$), while the rival-relative measure is smaller and marginal (\HoSM, SE \HoSMSe; $p=\HoSMP$).

The cross-section cannot rule out that models which lead on some skill differ in unobserved ways. Entry provides within-model variation. For each release, the treatment of an incumbent is the change in its $\log MC_j$ that results from adding only the entrant's models to the previous month's offered set ($D_{je}\le0$). Entrants' profiles are jagged, so the treatment can be split into displacement on the skills where the entrant is strong and on those where it is weak, and the latter serves as a within-release placebo. We estimate stacked difference-in-differences \citep{cengiz2019} on weekly OpenRouter usage, eight weeks either side of each release, with model-category-release and category-week-release effects. All specifications control for generic exposure (the entrant is close in mean capability, close in price, or better on average), for displacement by other entrants over the same window, for the incumbent's own erosion before the release, and for model age.

\begin{table}[htbp]\centering
\scriptsize
\caption{Incumbents' usage responses to rival entry}\label{tab:events}
\begin{threeparttable}
\begin{tabular}{lcccc}
\toprule
& DeepSeek & \multicolumn{2}{c}{Challenger labs} & All labs \\
\cmidrule(lr){3-4}
& (3 releases) & (1) & (2) & (42 releases) \\
\midrule
Displacement $\times$ post & 10.96 & 2.43 & & \ensuremath{-}0.04 \\
 & (3.58) & (1.70) & & (0.21) \\
\quad on the entrant's strong skills & 11.43 & & 3.09 & \\
 & (3.22) & & (1.09) & \\
\quad on the entrant's weak skills & 1.55 & & \ensuremath{-}5.46 & \\
 & (4.67) & & (2.96) & \\
\addlinespace
Pre-period coefficient (weeks $-8$ to $-5$) & \ensuremath{-}2.58 & \ensuremath{-}0.47 & & \\
 & (2.55) & (1.94) & & \\
Permutation $p$: exposure shuffled within release & & 0.53 & & \\
Permutation $p$: random strong-skill sets & & & 0.05 & \\
Share of releases with positive estimate & & 0.55 & & \\
Leave-one-release-out range & & [1.59, 4.56] & & \\
Observations & 14916 & 113324 & 113324 & 235624 \\
Releases (events) & 3 & 20 & 20 & 42 \\
\bottomrule
\end{tabular}
\begin{tablenotes}[flushleft]\footnotesize
\item \textit{Notes:} Stacked difference-in-differences of log weekly OpenRouter tokens (model by category), weeks $-8$ to $+7$ around each release, two-way demeaned for model-category-release and category-week-release effects, with generic-exposure controls (similar capability, similar price, entrant better on average), other entrants' displacement, the incumbent's past erosion and model age, all interacted with post. Challenger labs: DeepSeek, Alibaba (Qwen), Z AI (GLM), Kimi, MiniMax, Xiaomi, InclusionAI and ByteDance Seed; an event is a lab's strong releases (top 40\% of mean capability) within 14 days, July 2025--January 2026. All labs: releases in the top 30\% by any lab. Permutation tests use long differences (post minus pre means) with category-release effects; 500 exposure permutations and 200 skill-set draws. SE clustered by model.
\end{tablenotes}
\end{threeparttable}
\end{table}

We start with three DeepSeek releases, whose timing is set by DeepSeek's development schedule rather than by incumbents' demand (first column of Table~\ref{tab:events}; details in Appendix Table~\ref{tab:ds} and Figure~\ref{fig:ds}). Incumbents more displaced by a DeepSeek release lose usage (\DsB, SE \DsSe), entirely on DeepSeek's strong skills (\DsStrB, SE \DsStrSe), with no effect of displacement on its weak skills (\DsWkB, SE \DsWkSe) and no effect of generic exposure.

Extending the design to all \EvN{} strong releases by challenger labs between July 2025 and January 2026 tests whether the DeepSeek result generalises. It does so only in part. The pooled effect of displacement has the same sign but is smaller and imprecise (\EvB, SE \EvSe). Estimates vary across releases (a share \EvSharePos{} are positive) and shuffling exposure across incumbents within releases gives a permutation $p$-value of \EvPermExp. The skill-specific contrast holds up, however. Displacement on the entrant's strong skills reduces usage (\EvStrB, SE \EvStrSe) while displacement on its weak skills does not (\EvWkB, SE \EvWkSe), and the strong-skill coefficient exceeds that obtained with randomly drawn skill sets of the same size in all but a share \EvPermStr{} of draws. There is no pre-trend in the pooled event study (\EvPreB, SE \EvPreSe). Across \EvAllN{} releases by all labs, including frontier labs whose launches come with large shifts in attention, displacement has no detectable effect (\EvAllB, SE \EvAllSe). List prices do not respond within three months in either sample, although month-on-month first differences over the full sample show that prices fall when a model's rival-relative contribution erodes (elasticity \EntPriceB, SE \EntPriceSe; Appendix Table~\ref{tab:entry}).

\emph{Robustness of the skill contrast.} The strong-skill coefficient is significant on its own (\WkOnlyS, SE \WkOnlySSe), stays between \WkLooSMin{} and \WkLooSMax{} whichever release is dropped, remains significant when standard errors are clustered by model family (SE \EnFamSSe) or lab (\EnLabSSe), and is positive in all \SpcN{} combinations of entrant labs, release threshold, grouping window and temperature (Appendix Figure~\ref{fig:spec}), significant in a share \SpcChStrSig{} of the challenger-lab designs. It is similar for incumbents that the entrant undercuts on price (\SpcCheap, SE \SpcCheapSe) and for those it does not (\SpcDear, SE \SpcDearSe), so entrants take usage where they are better and not merely where they are cheaper. A closer look at the benchmark battery narrows the mechanism considerably. Almost the entire effect operates through agentic tool use: omitting $\tau^2$-bench from the capability exposure collapses the strong-skill coefficient to \LooEtauS{} (SE \LooEtauSSe), whereas dropping any other single component leaves it between \LooEotherMin{} and \LooEotherMax. Agentic tool use is also where switching models in the middle of a task is most costly (Section~\ref{sec:model}). That entry bites hardest there suggests that the sorting operates across whole tasks, workflows and applications, with coding agents choosing models suited to agentic work, and not by switching models between the steps of a single trajectory. Moreover, once standard errors are clustered by model family the difference between strong- and weak-skill displacement is only marginally significant (\EnFamD, SE \EnFamDSe), partly because the weak-skill coefficient is itself negative. Market expansion (\WkExp, SE \WkExpSe), complementary use and the mechanics of splitting skills do not account for that negative coefficient. In the baseline it is driven by a single release (dropping the \WkLooDrop{} event moves it to \WkLooMax), and it attenuates to \EnClModW{} (SE \EnClModWSe) once AIME 2025 and LiveCodeBench, the two benchmarks most exposed to test contamination, are excluded, leaving a noisy negative residual without an obvious economic interpretation.

\emph{Frontier launches.} Releases by OpenAI, Anthropic, Google and xAI (\PfFrN{} events) are better across the board (mean percentile of the entrants' best profile \PfFrMean{} against \PfChMean{} for challengers), less jagged (dispersion \PfFrSd{} against \PfChSd) and displace incumbents about \PfRatioD{} times as much on average. The null does not reflect a lack of variation, since the spread of strong-minus-weak displacement across incumbents is larger for frontier releases (\PfFrDdiff{} against \PfChDdiff). On frontier releases alone, strong-skill displacement has no effect (\FrStr, SE \FrStrSe). One explanation would be that frontier launches expand the market rather than take share from incumbents. With category-week-release effects, the stacked regressions in log tokens are identical to regressions in log shares, so they cannot speak to this. We therefore regress the logarithm of each category's total tokens on a post-release indicator, a common pre-trend and a break in trend, with category-release effects. This finds no significant level shift after frontier launches (\XpFr, SE \XpFrSe; \XpFrN{} releases) or challenger releases (\XpCh, SE \XpChSe), although the trend in total tokens steepens after challenger releases (\XpChTb, SE \XpChTbSe) but not detectably after frontier launches (\XpFrTb, SE \XpFrTbSe). Frontier entrants take \XpFrShare\% of category tokens in the eight weeks after launch (challengers \XpChShare\%). Market expansion after frontier launches, at least within OpenRouter's top-50 lists, is therefore not the explanation. The skill-specific pattern is a feature of jagged challenger entry in 2025--26 and runs through agentic tool use. Whether it extends beyond the transition to agentic workloads of this period cannot be tested with these data, and why broad frontier launches leave no comparable trace in usage is a question this design cannot answer.
The entry evidence therefore supports the model's prediction about \emph{where} entrants hurt incumbents, on the skills the entrant is good at, more firmly than it supports a large average effect of entry on usage.

\subsection{Inside applications}

OpenRouter's public application pages list each application's top models with their monthly tokens. We reconstruct a panel from Wayback captures of these pages, whose server-rendered payload preserves the model-level counts: \ApApps{} applications in \ApCaps{} application-months between April and November 2026, with \ApMatch\% of tokens matched to AA models. The estimates use only the models with all ten components, which received 14\% of these applications' tokens in April and May 2026 and under 3\% from August, as applications moved to models released after January 2026. For each application-month we fit the flexible-level fractional multinomial logit of equation~\eqref{eq:flex} to the application's token shares across the models it could have chosen, with log price, open-weights and reasoning controls.

With the models of the labs each application uses as its choice set, the local curvature is \AfUF{} (Table~\ref{tab:baseline}, panel d). Resampling model families and applications together, a share \AfUFAP{} of draws are at or below one and \AfUFAPz{} at or below zero. The choice set defined by the labs an application uses conditions on its choices; with all full-component models offered in the month, the curvature is \AfAF, with shares \AfAFAP{} and \AfAFAPz{} of draws at or below one and zero. Application choices therefore reject Cobb-Douglas or stronger complementarity at about the 5\% level in a one-sided test (with the labs each application uses, the two-sided 95\% interval, $[\AfUFAlo,\AfUFAhi]$, just includes zero) and point to a premium for peaks without establishing it. The non-linear estimator gives larger and more precise estimates (\ApAll, $[\ApAlllo,\ApAllhi]$ resampling applications only; Appendix Table~\ref{tab:apps}), which fall with concentration, from \ApDiv{} for applications that spread traffic across many models to \ApHigh{} for those that send most of it to one or two, and are similar under consideration sets that do not condition on the application's choices (\CsAll{} with all offered models, \CsPrior{} with the labs used in earlier months). Those magnitudes are upper-biased, and their intervals ignore the recurrence of models across applications.

Coding agents give a concrete sense of the choices behind these estimates. In early May 2026, of the tokens it sent to models with all ten components (16\% of its traffic; its most-used model was the newer Claude 4.6 Sonnet), Roo Code sent 36\% to Claude 4.5 Sonnet, 28\% to Gemini 3 Flash (preview), 24\% to DeepSeek V3.2 and 13\% to gpt-oss-120b at high reasoning effort. Of the four, gpt-oss-120b had the highest mean percentile (0.71, against 0.59 to 0.69) and the lowest list price (\$0.26 per million blended tokens, against \$0.78 to \$6.56), but it ranked lowest on Terminal-Bench Hard, the agentic coding benchmark (64th percentile, against 71st to 77th). Two months later Cline divided the corresponding traffic, 2\% of its total, between gpt-oss-120b (61\%) and Claude 4.5 Sonnet (39\%). Such snapshots cannot separate capability profiles from reliability, latency or integration, which is why the estimates pool all application-months and control for price and model class.

Appendix Table~\ref{tab:appstruct} adds two tests. Fitting the routing model directly to application choices, the share of task-matched demand goes to its upper bound in every group, and the likelihood favours pure task-matched demand over pure generalist single-homing ($2\Delta\ell=\AsAllLR$ overall, \AsDivLR{} for diversified and \AsConcLR{} for concentrated applications). The evidence is suggestive, since the bootstrap interval of the overall likelihood gain is $[\AsAllLRlo,\AsAllLRhi]$, positive in a share \AsAllPpos{} of draws, and for concentrated applications the gain is positive in only \AsConcPpos{} of draws. This is the specialised-buyer case of the model, in which an application with a narrow task mix picks the model that is best at it even if it uses only one. Within applications, however, month-on-month changes in model shares do not respond detectably to rival-driven displacement (\AeB, SE \AeSe), nor to DeepSeek V4 and V4.1 displacement; with four monthly transitions for \AeApps{} applications this test has little power. Generalist single-homers, for which Proposition~\ref{prop:single} predicts a premium for balance, are rare in these data (Section~\ref{sec:general}).

\subsection{Product positioning}

If demand rewards peaks, labs should build more specialised models. Among the \SpN{} full-component models released between \SpFirst{} and \SpLast, the dispersion of a model's percentile profile, controlling flexibly for its mean, rises by \SpSdPoolB{} per year (SE \SpSdPoolSe) against an average of about 0.13, and the share of specialists rises by \SpSpecialistPoolB{} per year (SE \SpSpecialistPoolSe). Within labs the trends are similar but imprecise. Particular weak links are not robustly penalised in any use. The one suggestive pattern is a penalty on agentic shortfalls in coding usage, significant at the 10\% level (Appendix Table~\ref{tab:gaps}).

\section{How strong and how general is the evidence?}\label{sec:general}

The baseline estimates are individually imprecise above one, and most of the demand evidence comes from OpenRouter, a platform whose users are developers who can switch models at little cost. This section shows why the baseline estimator is the right one, asks what the estimates imply jointly, which of the model's restrictions survive, and how the market-level evidence relates to demand that is matched task by task. Not every check reported here was part of the original plan.\footnote{The curvature estimates by source, the restrictions (R1)--(R5), the strong/weak split of entry displacement, the pooling of sources and the measurement-error simulation were planned from the start and were first carried out with the non-linear CES estimator (Appendix~\ref{app:ces}). The simulation check of that estimator, and with it the flexible-level baseline, came later, as did the robustness checks summarised in Table~\ref{tab:robsum}, which concern dependence within families, selection on unobservables, control sets, individual benchmarks, consideration sets, test contamination, score scales, task weights and the price coefficient; these are robustness checks rather than tests of new hypotheses. The within-model test of task matching (Section~\ref{sec:mech}) was also added later, but its mapping from categories to benchmarks and its primary specification were fixed before estimation.}

\subsection{Does the estimator recover the model's curvature?}

\begin{table}[htbp]\centering
\scriptsize
\caption{Does the estimator recover the model's curvature?}\label{tab:estcheck}
\begin{threeparttable}
\begin{tabular}{lcccccc}
\toprule
\multicolumn{7}{l}{\textit{(a) Monte Carlo from the routing model: median estimate (true local curvature)}}\\
$\theta$ & $r$ & $\pi$ & True $\tilde\rho$ & CES & Flexible, OLS & Flexible, logit \\
\midrule
0.5 & \ensuremath{-}1 & 0.0 & \ensuremath{-}0.25 & 1.29 & 0.30 & \ensuremath{-}0.13 \\
0.5 & \ensuremath{-}1 & 0.5 & 0.20 & 1.25 & 0.27 & \ensuremath{-}0.01 \\
0.5 & \ensuremath{-}1 & 1.0 & 0.66 & 1.24 & 0.24 & 0.02 \\
0.5 & 0 & 0.0 & 0.25 & 1.51 & 0.70 & 0.42 \\
0.5 & 0 & 0.5 & 0.70 & 1.55 & 0.68 & 0.51 \\
0.5 & 0 & 1.0 & 1.16 & 1.49 & 0.63 & 0.63 \\
0.9 & \ensuremath{-}1 & 0.0 & 0.71 & 1.75 & 0.92 & 0.73 \\
0.9 & \ensuremath{-}1 & 0.5 & 2.18 & 1.82 & 0.95 & 0.99 \\
0.9 & \ensuremath{-}1 & 1.0 & 3.65 & 1.94 & 0.93 & 1.13 \\
0.9 & 0 & 0.0 & 0.81 & 1.68 & 0.91 & 0.91 \\
0.9 & 0 & 0.5 & 2.28 & 2.00 & 1.07 & 1.19 \\
0.9 & 0 & 1.0 & 3.75 & 2.20 & 1.18 & 1.36 \\
\midrule
\multicolumn{7}{l}{\textit{(b) Flexible-level estimates in the data}}\\
& \multicolumn{2}{c}{Local curvature} & \multicolumn{2}{c}{95\% CI} & \multicolumn{2}{c}{$\Pr^*(\tilde\rho\le1)$} \\
Prices, resampling families & \multicolumn{2}{c}{2.24} & \multicolumn{2}{c}{[0.44, 4.20]} & \multicolumn{2}{c}{0.068} \\
Log usage (OLS), resampling families & \multicolumn{2}{c}{1.90} & \multicolumn{2}{c}{[\ensuremath{-}36.36, 36.77]} & \multicolumn{2}{c}{0.420} \\
Category shares, resampling families & \multicolumn{2}{c}{1.78} & \multicolumn{2}{c}{[\ensuremath{-}3.34, 3.86]} & \multicolumn{2}{c}{0.336} \\
Category shares, resampling cat.-months$^\dagger$ & \multicolumn{2}{c}{1.78} & \multicolumn{2}{c}{[1.57, 2.02]} & \multicolumn{2}{c}{0.000} \\
Apps, labs used, families and apps & \multicolumn{2}{c}{2.87} & \multicolumn{2}{c}{[\ensuremath{-}0.28, 5.14]} & \multicolumn{2}{c}{0.090} \\
Apps, all models, families and apps & \multicolumn{2}{c}{2.08} & \multicolumn{2}{c}{[0.05, 4.44]} & \multicolumn{2}{c}{0.180} \\
Log minimum, prices & \multicolumn{2}{c}{\ensuremath{-}0.38} & \multicolumn{2}{c}{[\ensuremath{-}0.65, \ensuremath{-}0.06]} & \multicolumn{2}{c}{} \\
Log minimum, log usage & \multicolumn{2}{c}{\ensuremath{-}0.19} & \multicolumn{2}{c}{[\ensuremath{-}0.47, 0.33]} & \multicolumn{2}{c}{} \\
\midrule
\multicolumn{7}{l}{\textit{(c) Ordered weighted average: weight on ranked components}}\\
& \multicolumn{2}{c}{Lowest three} & \multicolumn{2}{c}{Highest three} & \multicolumn{2}{c}{$\Pr^*$(highest $>$ lowest)} \\
Prices & \multicolumn{2}{c}{0.01 [0.00, 0.51]} & \multicolumn{2}{c}{0.10 [0.00, 0.72]} & \multicolumn{2}{c}{0.74} \\
Usage & \multicolumn{2}{c}{0.01 [0.00, 0.99]} & \multicolumn{2}{c}{0.00 [0.00, 0.99]} & \multicolumn{2}{c}{0.24} \\
\bottomrule
\end{tabular}
\begin{tablenotes}[flushleft]\footnotesize
\item \textit{Notes:} Panel (a): shares generated from the routing model of Section~\ref{sec:model} with the observed capability profiles, offered sets and prices of the usage panel, success $P_{jk}=s_{jk}^\theta G_r^{1-\theta}$ with a CES O-ring term of order $r$, a share $\pi$ of task-matched demand and $\tau=0.12$; 20 draws per cell. True $\tilde\rho$ is the local curvature implied by Propositions~\ref{prop:single}--\ref{prop:mix}. ``CES, log level'': the concentrated CES estimator of the main text, with capability entering in logs. ``Flexible level'': a cubic in the log mean capability plus $CV^2$, so that curvature is identified only from dispersion at a given level; local curvature $1+2\hat\gamma_{CV^2}/\overline{\partial\hat g/\partial\log\bar s}$, estimated by OLS on log usage or by fractional logit on shares. Panel (b): the flexible-level estimators in the data; prices, category shares and applications use the same estimates and bootstrap draws as Table~\ref{tab:baseline}; ``log minimum'' is the coefficient on the log weakest component given the flexible mean. $^\dagger$Category-months share the same models, so this interval is too narrow and is shown only for comparison. Panel (c): the value is a weighted mean of a model's ranked component scores with free weights on the order statistics; bootstrap over model families.
\end{tablenotes}
\end{threeparttable}
\end{table}

The non-linear CES estimator enters capability in logs, whereas in the model usage is linear in success probabilities. When the outcome is convex in the level of capability and level and dispersion are correlated across models, that convexity can load onto the curvature. To see how much this matters, we generate shares from the model of Section~\ref{sec:model} itself, using the observed capability profiles, offered sets and prices, and apply the estimators to the simulated data (Table~\ref{tab:estcheck}, panel a). The non-linear estimator orders the designs correctly but compresses them toward a value near two. Among the designs in which the true local curvature is below one, it places curvature above one with high confidence (10th percentile above one) \EcCesPhrase. The flexible-level estimator of Section~\ref{sec:estimator}, which identifies curvature only from dispersion at a given level, has a median estimate below one in every design in which the truth is below one, and \EcFlPhrase. It understates curvature when the truth is above one. It does not manufacture a premium for peaks, which is why it is the baseline. Panel (b) of Table~\ref{tab:estcheck} compares the two estimators on the data. An ordered weighted average \citep{yager1988} of a model's ranked component scores, which imposes no functional form beyond monotonicity, puts little weight on the lowest components in prices (\OwaPbot{} on the lowest three), but its weights are poorly identified (upper end of the interval \OwaPbotHi).

\subsection{Market-level and task-matched curvature}

The model distinguishes two objects. Within an application, demand is matched task by task, so application choices reveal the curvature of task-matched demand, $\tilde\rho_M$; list prices and platform-wide usage aggregate over all buyers and reveal the market mix of Proposition~\ref{prop:mix}. With the baseline estimator (Table~\ref{tab:baseline}), both reject weak-link aggregation where they are informative, application choices also reject Cobb-Douglas or stronger complementarity at about the 5\% level in a one-sided test, and neither establishes a premium for peaks. Prices give \PrAcr{} with a share \PrAcrP{} of family-bootstrap draws at or below one; application choices give \AfUF{} and \AfAF{} under the two choice sets, with shares \AfUFAP{} and \AfAFAP{} at or below one; market-wide usage shares give \Mk{} but are uninformative once families are resampled. The ordering $\tilde\rho_M\ge\tilde\rho$ that (R5) predicts holds in the point estimates with the labs each application uses, not with all offered models, and is imprecise in both. With the non-linear estimator, application choices reveal much more curvature than prices and usage and a common curvature is rejected (Appendix~\ref{app:ces}); with the baseline estimator that gap is not established.

\emph{Task weights.} The baseline weights components equally. If buyers' work is concentrated on some skills, dispersion should be measured with the weights of their task mix (Section~\ref{sec:model}). Spreading OpenRouter's token shares by use category over each category's pre-specified components gives weights of \TwCode\% on the four coding and agentic components, \TwIf\% on instruction following, \TwLcr\% on long-context reading and \TwKnow\% on the four knowledge and mathematics components. With these weights in the mean and in $CV^2$, the weakest-link coefficient is \TwMin{} ($[\TwMinlo,\TwMinhi]$; a share \TwMinP{} of draws at or above zero) and the price curvature \TwRho{} ($[\TwLo,\TwHi]$; a share \TwP{} of draws at or below one). Weighting by buyers' task mix leaves the sign pattern unchanged and makes the estimates less precise.

\subsection{Testable restrictions}

\begin{table}[htbp]\centering
\scriptsize
\caption{Production and price curvature on common scales}\label{tab:scale}
\begin{threeparttable}
\begin{tabular}{lccccccc}
\toprule
& \multicolumn{2}{c}{Production ($\tau^2$)} & \multicolumn{2}{c}{Prices (8 comp.)} & Prices (10) & $\Pr^*$(pr.\,$\le$\,prod.) & Med.\ $CV^2$ \\
\cmidrule(lr){2-3}\cmidrule(lr){4-5}
Scale & Estimate & 95\% CI & Estimate & 95\% CI & Estimate & & \\
\midrule
\multicolumn{8}{l}{\textit{Panel A. Coefficient on the log weakest component, given the same cubic in log mean (comparable on every scale)}}\\
Percentile & 0.48 & [0.11, 0.88] & \ensuremath{-}0.32 & [\ensuremath{-}0.59, 0.02] & \ensuremath{-}0.38 & & \\
Share of best & 0.20 & [0.01, 0.38] & \ensuremath{-}0.16 & [\ensuremath{-}0.29, \ensuremath{-}0.05] & \ensuremath{-}0.13 & & \\
Raw score & 0.25 & [0.02, 0.45] & \ensuremath{-}0.17 & [\ensuremath{-}0.32, \ensuremath{-}0.02] & \ensuremath{-}0.11 & & \\
Logit-z & 6.36 & [1.78, 11.42] & \ensuremath{-}5.52 & [\ensuremath{-}8.41, \ensuremath{-}1.64] & \ensuremath{-}5.70 & & \\
\addlinespace
\multicolumn{8}{l}{\textit{Panel B. Local curvature $\hat{\tilde\rho}=1+2\hat\gamma/\overline{f'}$ (second-order approximation; interpretable on the percentile scale only)}}\\
Percentile & 0.88 & [\ensuremath{-}1.96, 2.18] & 2.33 & [0.89, 4.05] & 2.24 & 0.050 & 0.104 \\
\addlinespace[2pt]
\multicolumn{8}{l}{\quad\textit{Approximation not accurate at this dispersion (see notes); not CES parameters:}}\\
Share of best & \ensuremath{-}11.09 & [\ensuremath{-}121.41, 152.33] & 3.45 & [2.32, 4.14] & 2.69 & 0.180 & 0.181 \\
Raw score & \ensuremath{-}43.60 & [\ensuremath{-}75.96, 120.25] & 2.72 & [0.85, 3.54] & 2.06 & 0.390 & 0.269 \\
Logit-z & \ensuremath{-}40.13 & [\ensuremath{-}114.21, \ensuremath{-}10.86] & 14.90 & [0.64, 24.15] & 13.67 & 0.000 & 0.005 \\
\bottomrule
\end{tabular}
\begin{tablenotes}[flushleft]\footnotesize
\item \textit{Notes:} Flexible-level estimator (equation~\eqref{eq:flex}) with the same component set (the eight non-agentic components) and the same capability scale for production (log $\tau^2$-bench success, release-quarter effects) and list prices (month and lab effects, open-weights and reasoning controls); the price column `10' uses all ten components. Scales: percentile among all AA models; raw score divided by the best score; raw score; logit-z (logit of the raw score standardised across models and mapped through the normal CDF). Bootstrap over model families (200 draws for production, 500 for prices); $\Pr^*$(pr.\,$\le$\,prod.) compares independent draws. Panel A, the coefficient on the log weakest component given the same cubic in log mean, is the comparison that is meaningful on every scale: positive in production and negative in prices on all four. Panel B: the local curvature comes from a second-order expansion that is accurate only for small dispersion (last column: median $CV^2$ across models); on the share-of-best, raw and logit-z scales its values are artefacts of the approximation, not CES parameters, and do not indicate a near-Leontief production function (Section~\ref{sec:inside}).
\end{tablenotes}
\end{threeparttable}
\end{table}

A model that can rationalise any curvature by the composition of demand is only useful if it restricts something else. Appendix Table~\ref{tab:restrict} collects the restrictions of Section~\ref{sec:restrictions} and the evidence on each. None is rejected, although (R1) is established only for $\tau^2$-bench, and on the percentile scale the flexible-level curvature does not establish it either (\BlTau, $[\BlTaulo,\BlTauhi]$; Table~\ref{tab:baseline}, panel a), even though the weakest component raises $\tau^2$-bench success, given the mean, on every score scale (Table~\ref{tab:scale}).

(R2) rules out markets that penalise weak links more than production does. Production and market curvature must be compared on the same scale and with the same components, so Table~\ref{tab:scale} applies the flexible-level estimator to production ($\tau^2$-bench success on the eight non-agentic components) and to list prices with the same eight components, on four score scales. The sharpest comparison is the sign of the weakest component, given the same cubic in log mean capability. In production it is positive on all four scales, and its 95\% interval excludes zero on each: at a given average, a higher floor raises tool-use success, as complementarity implies. In prices it is negative on all four scales and in both component sets, with a one-sided $p$ of at most 0.05 in \ScMinSig{} of the eight specifications. The curvatures order the same way: the point estimate for prices exceeds that for production on all four scales (on percentiles \ScPrPct{} against \ScProdPct), and a share \ScPlePct{} of independent draws has the price curvature at or below the production curvature (\ScPleSh, \ScPleRaw{} and \ScPleLz{} on the other scales). The levels of the curvature are another matter. The local curvature $1+2\hat\gamma/\overline{f'}$ comes from a second-order expansion around a balanced profile and is accurate only when relative dispersion is small. On percentiles the median $CV^2$ is \ScCvPct. On the share-of-best and raw scales it is \ScCvSh{} and \ScCvRaw, because benchmarks such as Humanity's Last Exam and Terminal-Bench Hard have very low raw scores, so the expansion breaks down. On the logit-z scale the transformation compresses scores so much (median $CV^2$ \ScCvLz) that small changes in $\hat\gamma$ or in the average slope move the ratio a long way. The extreme values in panel B of Table~\ref{tab:scale} on these three scales are artefacts of the approximation and should not be read as CES parameters; in particular they do not mean that production is close to the Leontief limit, which Section~\ref{sec:inside} rules out. The statistic that keeps its meaning on every scale is the sign of the weakest component given the mean, in panel A. The restriction is not rejected on any scale, and what is robust across scales is the opposite sign of the weakest component in production and in prices, together with the ordering of the curvatures, but not their levels.

(R3) would be violated by a market of generalist single-homers, in which the skill composition of displacement would not matter; Section~\ref{sec:mech} shows that it does. (R5) is supported only weakly, as discussed above. Within the application panel the ordering is not informative, because the most concentrated applications are specialised: concentrated applications outside coding, the closest proxy for generalist single-homers, also reveal a curvature above one with the non-linear estimator (\NConcNC{} applications). Whether generalist single-homers value balance, as Proposition~\ref{prop:single} predicts, therefore remains untested.

\subsection{How much generalist demand is there, and how much would overturn the result?}

\FigBound

Proposition~\ref{prop:mix} links the two curvatures. If a value share $x$ of demand is generalist single-homing with curvature $\tilde\rho_S$ and the rest is task-matched with the curvature revealed inside applications, the market curvature is $\tilde\rho(x)=(1-x)\,\tilde\rho_M+x\,\tilde\rho_S$. Figure~\ref{fig:bound} plots $\tilde\rho(x)$ with the baseline estimates: $\tilde\rho_M=\CbRhoMU$ with the labs each application uses (left) and \CbRhoMA{} with all offered models (right), and the bands use the bootstrap draws that resample families and applications. With Cobb-Douglas generalists, the market curvature falls to one when they account for \CbXsUCD{} of value in the left panel and \CbXsACD{} in the right panel, but the bootstrap intervals of both shares cover the whole unit interval. With the baseline estimates, even the share of generalist demand that would remove the premium for peaks is not identified.

The price estimate, \CbRhoP{} ($[\CbRhoPlo,\CbRhoPhi]$), locates the market on these lines only in the left panel, where it implies a generalist share of \CbXhUCD{} with Cobb-Douglas generalists ($[\CbXhUCDlo,\CbXhUCDhi]$). In the right panel the price curvature exceeds the application curvature, which the mixture cannot produce for any $x$, and a share \CbPnegU{} of paired draws in the left panel are in the same position. The conservative estimates are therefore consistent with almost any share of generalist demand, including none; they do not locate the market on the line, and the generalist share cannot be inferred from them. What they rule out is a market in which capabilities aggregate as O-rings. The reading rests on two assumptions: applications represent task-matched demand, and the sources measure curvature on a common scale. Buyers with negotiated contracts and subscription users are not represented in either source; list prices, which are set for the whole API market, are the closest public measure of their valuation.

\emph{A structural illustration.} Estimating the model directly on monthly OpenRouter shares (Appendix Table~\ref{tab:struct}) gives a share of task-matched demand $\hat\pi=\StPi$, but the bootstrap intervals (\StNB{} draws) span almost the whole parameter space: aggregate shares alone do not identify the composition of demand.

\subsection{Summary}

\begin{sidewaystable}\centering\scriptsize\setlength{\tabcolsep}{4pt}
\caption{What the evidence supports: main claims across checks}\label{tab:robsum}
\begin{threeparttable}
\begin{tabular}{>{\raggedright\arraybackslash}p{3.9cm}>{\raggedright\arraybackslash}p{4.35cm}>{\raggedright\arraybackslash}p{4.35cm}>{\raggedright\arraybackslash}p{4.35cm}>{\raggedright\arraybackslash}p{4.35cm}}
\toprule
Check & (C1) Weak-link aggregation rejected & (C2) Market rewards peaks ($\rho>1$) & (C3) Task-matched demand rewards peaks & (C4) Entrants take usage on their strong skills \\
\midrule
Baseline: flexible-level estimator, inference over model families & Yes across families: weakest-link coefficient in prices \PrAcrMin{} ($p=\PrAcrMinP$); applications $\Pr^*(\rho\le0)=\AfUFAPz$; within families: no (\PrWitMin); usage shares uninformative & Not established: prices \PrAcr{} ($\Pr^*(\rho\le1)=\PrAcrP$); usage shares \Mk{} $[\MkFamlo,\MkFamhi]$ & Suggestive: \AfUF{}--\AfAF{}, $\Pr^*(\rho\le1)=\AfUFAP$--\AfAFAP & Yes for challengers: \EvStrB{} (\EvStrSe) \\
\addlinespace[1pt]
Measurement error (Monte Carlo, SIMEX)$^a$ & Yes & -- & -- & -- \\
\addlinespace[1pt]
Selection on unobservables$^b$ & Yes: $\delta=\OsRaceDelta$ & -- & -- & -- \\
\addlinespace[1pt]
Clustering by family or lab$^b$ & Yes & Weak: $p=\FmPUP$ & (apps resampled) & Yes; contrast marginal \\
\addlinespace[1pt]
Control sets and subsamples$^b$ & Yes in every control set; open-weight prices uninformative & Sensitive: \NlsM{} (month only) to \NlsMBase; within classes \SbNR{} and \SbR, imprecise & -- & -- \\
\addlinespace[1pt]
Leave one benchmark out$^b$ & Yes in all ten & Range \LooPmin--\LooPmax & -- & Significant in \LooEsig{} of ten; not without $\tau^2$-bench \\
\addlinespace[1pt]
Buyer-chosen outcomes$^a$ & Yes: usage and applications & -- & Yes & -- \\
\addlinespace[1pt]
Consideration sets not based on choices$^b$ & -- & -- & Yes: \CsAll, \CsPrior & -- \\
\addlinespace[1pt]
Within-model task matching across uses$^c$ & -- & -- & All categories: no ($p=\TmIMP$); well-mapped: yes, \TmISM{} ($p=\TmISMP$) & -- \\
\addlinespace[1pt]
Non-linear CES estimator (upper-biased; Appendix~\ref{app:ces})$^a$ & Yes: prices, costs, usage, applications & Weak: pooled \PoPU, one-sided $p=\PoPUP$ & Yes: \ApAll{} $[\ApAlllo,\ApAllhi]$, applications resampled & -- \\
\addlinespace[1pt]
Common score scales (four)$^b$ & Yes: weakest component lowers prices on every scale ($p\le0.05$ in \ScMinSig{} of eight) and raises production on every scale & Prices above one and above production on every scale; imprecise & -- & -- \\
\addlinespace[1pt]
Task-mix weights$^b$ & Yes: \TwMin{} ($\Pr^*(\ge0)=\TwMinP$) & Not established: \TwRho{} ($\Pr^*(\rho\le1)=\TwP$) & -- & -- \\
\addlinespace[1pt]
Specification curve (\SpcN{} designs)$^b$ & -- & -- & -- & Positive in all; significant in a share \SpcChStrSig{} of challenger designs, none of all-lab designs \\
\addlinespace[1pt]
Contamination-prone benchmarks dropped$^b$ & -- & -- & -- & Yes: \EnClModS{} (\EnClModSSe) \\
\midrule
Assessment & Firm across model families; not within families & Not established & Suggestive; within models only where benchmarks cover the use & Supported for challenger entry, through agentic tool use \\
\bottomrule
\end{tabular}
\begin{tablenotes}[flushleft]\footnotesize
\item \textit{Notes:} $^a$ Part of the original analysis plan. $^b$ Added after the first results, in response to specific concerns; reported as robustness checks rather than as tests of new hypotheses. $^c$ Added after the first results, with the category-to-benchmark mapping fixed before estimation. ``--'' means the check does not bear on the claim. Details: Sections~\ref{sec:hedonic}--\ref{sec:general} and Appendix Tables~\ref{tab:meas}, \ref{tab:family} and~\ref{tab:restrict}, Figure~\ref{fig:spec}.
\end{tablenotes}
\end{threeparttable}
\end{sidewaystable}

Table~\ref{tab:robsum} collects the main claims and the checks that bear on each. The rejection of weak-link aggregation (C1) survives every check that compares model families, in prices and in application choices, on every score scale and with task-mix weights; it does not survive comparisons within families, although jaggedness varies within families, and market-wide usage shares are uninformative once models are resampled. That task-matched demand rewards peaks (C3) is suggestive: the point estimates are above one under both choice sets, but with family-level inference the premium is not established. That the market as a whole rewards peaks (C2) is not established: the price estimate is above one but imprecise, and within reasoning and licensing classes the point estimate is above one (\SbNR{} for non-reasoning and \SbR{} for reasoning models) but imprecise, while open-weight prices, set by competing hosts close to serving cost, carry no information about curvature (\SbO). The entry result (C4) is specific to jagged challenger entry and runs mainly through agentic tool use: dropping $\tau^2$-bench from the capability exposure removes it (\LooEtauS, SE \LooEtauSSe), whereas dropping any other single benchmark leaves it between \LooEotherMin{} and \LooEotherMax.

\section{Implications for measured AI progress}\label{sec:index}

Quality-adjusted price measures for AI inference \citep{gundlach2025,zhu2026price} and demand-based welfare calculations \citep{trajtenberg1989,petrin2002} condition on a scalar quality measure, and the aggregator decides how much an uneven capability profile is worth. Re-estimating a time-dummy hedonic index with each aggregator (Appendix Table~\ref{tab:index} and Figure~\ref{fig:index}) gives one result that matters for practice. Because the market's aggregator is not O-ring, the equal-weight composite is close to the estimated aggregator: the quality-adjusted price of inference fell by \PDAA{}\% per year with the composite and by \PDEst{}\% with the CES at the non-linear estimate between September 2025 and November 2026. An O-ring aggregate would instead cut measured deflation by \IuGap{} percentage points a year (95\% interval $[\IuGaplo,\IuGaphi]$, bootstrap over models with the aggregators held fixed), because the minimum explains little of the cross-section of prices and therefore converts quality improvements into little price-equivalent value. The conclusion that the composite is adequate does not depend on the non-linear CES curvature, which Section~\ref{sec:general} shows to be upper-biased: across CES aggregators with curvature from \IxLoRho{} to \IxHiRho, the range the baseline price estimate allows, the index differs from the composite index by at most \IxMax{} points a year (bootstrap intervals between \IxBoundLo{} and \IxBoundHi; Appendix Table~\ref{tab:final2}). An O-ring index is therefore inconsistent with the data, and the composite is close to any index they allow.

The sample period affects the level of the index much more than the gap between aggregators. The baseline panel includes September and October 2026, restored by matching slugs (Section~\ref{sec:data}), and November 2026 is a single snapshot taken on 4 November. Dropping the restored months gives a composite index of $-\IuCoAA$\% per year and a gap of \IuCoGap{} points; dropping November gives $-\IuNnAA$\% and \IuNnGap{} points, and dropping both gives $-\IuCnAA$\% and \IuCnGap{} points. Measured per task rather than per token, quality-adjusted costs fall more slowly (\IuCAA\% per year with the composite, 95\% interval $[\IuCAAlo,\IuCAAhi]$), because rising token use offsets falling per-token prices, and the O-ring gap is larger (\IuCGap{} points, $[\IuCGaplo,\IuCGaphi]$). These are costs of running a benchmark battery; the cost of completing real work, which depends on how many attempts and how much oversight a task needs, is not measured here. Logit welfare indices show that almost all measured welfare growth comes from the entry of new models (Appendix Table~\ref{tab:index}). Their levels in price-equivalent units scale with the inverse of the price coefficient, which is weakly identified. Growth rates are less sensitive, because the capability coefficient is re-estimated for each price coefficient: for price coefficients between $-0.4$ and $-2.5$, welfare growth with the CES at the baseline price curvature ranges from \AgPtLo\% to \AgPtHi\% per year, and the weakest-link index lies \AgMinLo--\AgMinHi{} points a year below the composite throughout (Appendix Table~\ref{tab:alpha}). What survives every price response is that a weakest-link index would understate welfare growth by a wide margin; the exact rate of welfare growth still moves by several points a year with the price response.

\section{Conclusion}\label{sec:conclusion}

AI models are jagged, and their agentic performance, at least in tool use, reflects complementarity between component skills. When demand is matched to models task by task, through routing within applications or through specialised buyers' own choices, a model's value becomes a sum of rival-relative contributions, and the market need not penalise uneven profiles. Because routing pays only if models differ in what they are good at, buyers' routing and sellers' specialisation reinforce each other. Complementarity in production therefore need not carry over to market valuation.

The evidence for this conclusion is strongest in its negative form. Holding mean capability flexibly fixed, a model's weakest component carries a negative price premium across model families, and on every score scale examined it lowers prices while raising tool-use success in production. That price contrast is a comparison across product lines. It disappears within families and may partly reflect how labs position and cost their lines, so the demand-side case rests on application choices, which buyers make and which also reject Cobb-Douglas or stronger complementarity. These results come from an estimator that does not manufacture curvature in data simulated from the model, and they survive measurement error, selection on unobservables and weights from buyers' task mix. Market-wide usage shares are too noisy to add to them once the same models are allowed to recur across uses.

Point estimates also suggest that markets reward peaks, in prices and especially inside applications. With inference over model families, however, that premium is not established, and the estimates are compatible with almost any share of generalist demand. The evidence on the mechanism is consistent with sorting without testing routing directly. Within a model, usage is higher in the use categories where it leads its rivals on the relevant skills, though only in categories the benchmarks cover, and the pattern replicates only partly in an independent period. When jagged challenger labs release new models, incumbents lose usage on the skills where the entrant is strong, mainly agentic tool use, whereas frontier launches leave no comparable trace. Because agentic tool use is where switching models in the middle of a task is most costly, the sorting the data reveal most likely takes place across whole tasks and applications.

Several implications follow from what the evidence supports. An O-ring quality index is inconsistent with the data and would understate the decline in quality-adjusted inference prices by about \IuGap{} percentage points a year (95\% interval \IuGaplo--\IuGaphi), whereas the equal-weight composite stays within about \IxMax{} points a year of every aggregator the data allow. The gap is robust to the sample period, although the level of the measured decline is not. For industrial organisation, the absence of a weak-link penalty removes one reason for labs to build balanced models, and entry by jagged models erodes incumbents skill by skill. For forecasts of automation, the O-ring logic of production does not transfer automatically to the valuation of AI models. It should bind where demand is generalist and locked in, as when an enterprise standardises on one vendor for many tasks.

The main limitations follow from public data. Most demand evidence comes from a platform whose users route, and the share of generalist single-homers, whose preference for balanced models the theory predicts, is not identified. List prices omit discounts, the November 2026 prices come from a single snapshot, per-task costs measure benchmark runs rather than real work, the price coefficient behind the welfare figures is weakly identified, each model's benchmark scores are held fixed over time, so later re-evaluations are ignored, and the models with the full benchmark battery were all released by January 2026, so their share of usage falls steeply during 2026 and the 2026 frontier models are outside the estimation samples. Routing remains the paper's reading of the evidence rather than something it observes. Task-level logs from applications or enterprises, or an exogenous change in the cost of routing, would allow a direct test and would show whether a premium for peaks emerges where demand is matched task by task.

\clearpage
\singlespacing
\bibliography{references}

\clearpage
\setstretch{1.5}
\appendix
\section{Proofs}\label{app:proofs}

Throughout, $s_k=\bar s(1+x_k)$ with $\sum_kx_k=0$, $CV^2=\frac1K\sum_kx_k^2$, and terms of order three and higher in $x$ are dropped. The revealed curvature $\tilde\rho$ is defined by $\Delta\approx\Delta_0+\Delta_L\,[d\log\bar s+\tfrac{\tilde\rho-1}{2}CV^2]$; a CES aggregator with curvature $\rho$ has $\log V\approx\log\bar s+\frac{\rho-1}{2}CV^2$, so $\tilde\rho=\rho$ for CES. If $\Delta=h(U)$ with $h$ increasing, the first-order term of $U$ in $x$ is proportional to $\sum_kx_k=0$, so the $h''$ term is of third order and $\tilde\rho$ is the same for $\Delta$ and $U$.

\emph{Success probabilities.} $\log s_k=\log\bar s+x_k-\tfrac12x_k^2$ and, for the CES mean of order $r$, $\log G=\log\bar s+\tfrac{r-1}{2}CV^2$ (the Kmenta expansion). Hence $\log P_k=\log\bar s+\theta x_k-\tfrac{\theta}{2}x_k^2+\tfrac{(1-\theta)(r-1)}{2}CV^2$ and
\[
P_k=\bar s\Big[1+\theta x_k+\tfrac{\theta^2-\theta}{2}x_k^2+\tfrac{(1-\theta)(r-1)}{2}CV^2\Big].
\]

\emph{Proposition~\ref{prop:single}.} Averaging over $k$, $\bar P=\bar s\big[1+\tfrac{\theta^2-\theta+(1-\theta)(r-1)}{2}CV^2\big]$, while $\partial\bar P/\partial\log\bar s=\bar s$. $\Delta^S_j$ is increasing in $U_j=v\bar P_j-p_j$, so $\tilde\rho_S-1=\theta^2-\theta+(1-\theta)(r-1)$, i.e.\ $\tilde\rho_S=\theta^2+(1-\theta)r$. Since $r\le0\le\theta\le1$, $r\le\tilde\rho_S\le\theta^2\le1$. $\square$

\emph{Proposition~\ref{prop:multi}.} Write $\Delta^M=\frac1K\sum_k\phi(u_k)$ with $\phi(u)=\sigma\log(1+e^{u/\sigma}/R)$, where $R=\sum_{i\ne j}e^{u_{ik}/\sigma}$ is held fixed. Then $\phi'=w$ and $\phi''=w(1-w)/\sigma$. With $u_k=u_0+\delta_k$, $\delta_k=v\bar s[\theta x_k+\frac{\theta^2-\theta}{2}x_k^2+\frac{(1-\theta)(r-1)}{2}CV^2]$,
\[
\frac1K\sum_k\phi(u_k)\approx\phi(u_0)+\phi'\,v\bar s\,\frac{\tilde\rho_S-1}{2}CV^2+\frac{\phi''}{2}\,(v\bar s\theta)^2CV^2 ,
\]
using $\frac1K\sum_k\delta_k^2\approx(v\bar s\theta)^2CV^2$. The level derivative is $\phi'v\bar s$. Therefore $\tilde\rho_M-1=(\tilde\rho_S-1)+\theta^2v\bar s\,\phi''/\phi'=(\tilde\rho_S-1)+\theta^2\eta$ with $\eta=(1-\bar w)v\bar s/\sigma$, so $\tilde\rho_M=\tilde\rho_S+\theta^2\eta$. The comparisons follow directly. $\square$

\emph{Proposition~\ref{prop:mix}.} Aggregate value is $(1-\pi)\Delta^S+\pi\Delta^M$. Its level derivative is $L=(1-\pi)L_S+\pi L_M$ and its $CV^2$ coefficient is $(1-\pi)L_S\frac{\tilde\rho_S-1}{2}+\pi L_M\frac{\tilde\rho_M-1}{2}$. Dividing, $\tilde\rho=\tilde\rho_S+\lambda(\tilde\rho_M-\tilde\rho_S)$ with $\lambda=\pi L_M/L$, which is increasing in $\pi$ and therefore decreasing in $\kappa$. $\square$

\emph{Proposition~\ref{prop:routing}.} Let $L(z)=\log\sum_je^{z_j/\sigma}$ for a vector $z$ over models, and $d_{jk}=u_{jk}-\bar u_j$, so that $\sum_kd_{jk}=0$ for every $j$. Then $\Gamma/\sigma=\frac1K\sum_kL(\bar u+d_k)-L(\bar u)$. $L$ is convex, so by Jensen's inequality $\frac1K\sum_kL(\bar u+d_k)\ge L(\bar u+\frac1K\sum_kd_k)=L(\bar u)$, which proves $\Gamma\ge0$. $L$ is strictly convex except along the direction $(1,\dots,1)$, so equality holds if and only if each $d_k$ is proportional to that direction, i.e.\ $d_{jk}$ is the same for all $j$. For (ii), $f(\lambda)=\frac1K\sum_kL(\bar u+\lambda d_k)$ is convex in $\lambda$ with $f'(0)=\frac1K\sum_k\nabla L(\bar u)\cdot d_k=0$, so $f$ is minimised at $\lambda=0$ and increasing for $\lambda>0$; hence $\Gamma$ is increasing in $\lambda$ for $\lambda\ge0$. Part (iii) follows because $\pi=F(\Gamma)$ is non-decreasing in $\Gamma$ and decreasing in the cost distribution in the sense of first-order stochastic dominance, and $\lambda$ in Proposition~\ref{prop:mix} is increasing in $\pi$. $\square$

\emph{Proposition~\ref{prop:entry}.} Under multi-homing, entry raises each $R_k$ to $R_k+e^{u_{ek}/\sigma}$, and $\Delta^M_j$ changes by $\frac{\sigma}{K}\sum_k[\log(1+e^{u_{jk}/\sigma}/(R_k+e^{u_{ek}/\sigma}))-\log(1+e^{u_{jk}/\sigma}/R_k)]$, which is large in the types where $e^{u_{ek}/\sigma}$ is large relative to $R_k$. Under single-homing, with $T=\sum_ie^{U_i/\sigma}$, entry gives $1-W_j'=(T-e^{U_j/\sigma}+e^{U_e/\sigma})/(T+e^{U_e/\sigma})$, which depends on the entrant only through $U_e$ and, within a market, on $j$ only through $e^{U_j/\sigma}=W_jT$. $\square$

\emph{Markups.} Under multi-homing, with a unit mass of tasks of each type, model $j$'s demand is $Q_j=\sum_kw_{jk}$ and its profit is $(p_j-c_j)Q_j$. Because $u_{jk}=vP_{jk}-p_j$, $\partial w_{jk}/\partial p_j=-w_{jk}(1-w_{jk})/\sigma$. The first-order condition is $Q_j-(p_j-c_j)\sigma^{-1}\sum_kw_{jk}(1-w_{jk})=0$, so $p_j-c_j=\sigma\sum_kw_{jk}/(\sum_kw_{jk}-\sum_kw_{jk}^2)=\sigma/(1-H_j)$. Holding $\sum_kw_{jk}$ fixed, $\sum_kw_{jk}^2$ rises with the dispersion of $(w_{jk})_k$ (for a fixed sum, the sum of squares is minimised at equal shares). Under single-homing the same steps with one market give $\sigma/(1-W_j)$. $\square$

\emph{Cost.} If $\log p\approx\beta_v\log V+\beta_c\log\bar s$ with $\log V\approx\log\bar s+\frac{\tilde\rho-1}{2}CV^2$, the coefficients on $\log\bar s$ and $CV^2$ are $\beta_v+\beta_c$ and $\beta_v\frac{\tilde\rho-1}{2}$, so the implied curvature satisfies $\hat\rho-1=(\tilde\rho-1)\beta_v/(\beta_v+\beta_c)$. $\square$

\section{Estimation details}\label{app:est}

\emph{Concentrated NLS.} For given $(\rho,w)$, equations \eqref{eq:hedonic} and \eqref{eq:demand} are linear in the remaining parameters. Let $M$ be the annihilator of the fixed effects and controls. The concentrated sum of squared residuals is $SSR(\rho,w)=\|My\|^2-(v'My)^2/\|v\|^2$ with $v=M\log V(\rho,w)$, minimised over $\rho\in[\ensuremath{-}60,15]$ by a grid search followed by bounded refinement. With free weights, the weights are parameterised as a softmax of $K-1$ log-odds with a small ridge penalty ($10^{-4}$ per unit squared log-odds, scaled by the total sum of squares) that keeps unidentified weights from drifting; $\rho$ and the log-odds are then refined jointly by L-BFGS-B. Scores are floored at $10^{-3}$; $\rho=0$ is evaluated as the geometric mean and $\rho\le-200$ as the minimum. The CES is evaluated in logs with a log-sum-exp to avoid overflow.

\emph{Inference.} All intervals are percentile intervals from a nonparametric bootstrap, re-estimating every step. Baseline (flexible-level) intervals resample model families: 500 draws for prices and market-level usage, 200 for production and for application choices (families and applications resampled together), with resampled units entering every choice set in which they are offered. Non-linear estimates resample models (duplicated models are treated as distinct clusters): \NBoot{} draws for the main hedonic estimates, 200 for robustness, the measurement-error simulation, mechanisms and per-task costs, 500 for demand and the agentic test (250 for single categories), 500 resampling applications for the application-level curvature, and 500 joint draws for the pooled estimates; the structural model uses \StNB{} draws. Application-level curvatures are profiled on a grid and refined by a bounded one-dimensional search between neighbouring grid points. Intervals reaching the boundary of the search range are reported as $\pm\infty$. Linear regressions report CR1 standard errors clustered by model.

\emph{Score normalisations.} Percentile: rank among all AA models with the benchmark, divided by the number of such models plus one, pooled over time so that a model's scores are fixed. Logit-z: logit of the raw score, standardised across models, mapped back through the normal CDF. Share of best: raw score divided by the highest score recorded on the benchmark.

\clearpage
\begin{center}{\Large\bfseries Online Appendix}\end{center}

\section{Non-linear CES estimates}\label{app:ces}

This appendix reports the estimates obtained by fitting the CES aggregator \eqref{eq:ces} directly, by concentrated non-linear least squares in prices and usage and by profiled maximum likelihood in application choices. They were the first estimates obtained in this project. Section~\ref{sec:general} shows that this estimator overstates curvature in data simulated from the model, so the main text uses them only to rank aggregators by fit.

\emph{Prices.} With equal weights, the curvature that best explains log prices is $\hat\rho=\RhoH$, with a 95\% model-bootstrap interval of $[\RhoHlo,\RhoHhi]$; \PrHge{} of the bootstrap draws lie at or above one (Table~\ref{tab:hedonic}). The Kmenta expansion implies \KmRho{} (SE \KmRhoSe). In a horse race that adds the log of the weakest component to the log mean (linearly), the weakest link enters with a negative coefficient (\RaceMin, SE \RaceMinSe). Free weights raise the fit (within-$R^2$ \RtwoFree) and the curvature, to \RhoHfree, though individual weights are imprecise (Table~\ref{tab:weights}). With family effects the curvature is \RhoFam{} ($[\RhoFamlo,\RhoFamhi]$).

\begin{table}[htbp]\centering
\small
\caption{Hedonic estimates of the capability aggregator}\label{tab:hedonic}
\begin{threeparttable}
\begin{tabular}{lcccc}
\toprule
& $\hat\rho$ & 95\% CI & $\hat\beta$ & Within-$R^2$ \\
\midrule
CES, equal weights & 1.88 & [0.77, 3.84] & 1.57 & 0.229 \\
CES, free weights & 3.65 & [1.87, $+\infty$] & 1.93 & 0.335 \\
\addlinespace\multicolumn{5}{l}{\textit{Restricted aggregators (equal weights)}}\\
Additive, $\rho=1$ & 1 & & 1.42 & 0.223 \\
Cobb-Douglas, $\rho=0$ & 0 & & 1.14 & 0.197 \\
Weakest link, $\min_k$ & $-\infty$ & & 0.30 & 0.061 \\
AA reported index (v3) & & & 1.72 & 0.202 \\
\addlinespace\multicolumn{5}{l}{\textit{Linear approximations (cluster-robust SE)}}\\
Kmenta: $\log\bar s$ & & & 1.55 (0.25) & \\
Kmenta: $CV^2$ & & & 0.46 (0.52) & \\
Implied $\rho$ (delta method) & 1.59 & (0.61) & & \\
Horse race: $\log\bar s$ & & & 1.98 (0.29) & \\
Horse race: $\log\min_k s_k$ & & & \ensuremath{-}0.30 (0.11) & \\
\bottomrule
\end{tabular}
\begin{tablenotes}[flushleft]\footnotesize
\item \textit{Notes:} Dependent variable: log blended price (3:1 input:output, USD per million tokens). 2592 model-months, 226 models, 29 labs, 15 months (2025-09--2026-11). All rows include month and lab fixed effects and open-weights and reasoning indicators. Scores are within-benchmark percentiles. Confidence intervals: percentile bootstrap over models (200 draws); $\rho$ is searched on $[\ensuremath{-}60,15]$. Kmenta: second-order expansion $\log V\approx\log\bar s+\tfrac{\rho-1}{2}CV^2$ so $\rho=1+2\gamma/\beta$.
\end{tablenotes}
\end{threeparttable}
\end{table}

\emph{Usage.} The demand equation \eqref{eq:demand} is estimated in two steps in the spirit of \citet{nevo2001}: $\alpha$ from within-model price changes with model and category-month effects, imposed in a second step that estimates $(\rho,\beta)$ with category-month and lab effects. Pooling all categories, $\hat\rho=\RhoD$ ($[\RhoDlo,\RhoDhi]$; Table~\ref{tab:demand}). Treating price as exogenous gives \RhoDols, family effects \RhoDfam, and restricting to models observed in at least six months \TruncRho. With free weights the curvature rises to \RhoDfree. In coding, $\hat\rho=\RhoGCode$ with an uninformative interval, and technical uses give \RhoGTech{} ($[\RhoGTechlo,\RhoGTechhi]$).

\begin{table}[htbp]\centering
\scriptsize
\caption{Demand-side estimates of the capability aggregator}\label{tab:demand}
\begin{threeparttable}
\begin{tabular}{lrrrcccccc}
\toprule
Sample & $N$ & Models & $\hat\rho$ & 95\% CI & $\Pr^*(\rho\ge1)$ & $R^2_{\hat\rho}$ & $R^2_{\rho=1}$ & $R^2_{\min}$ \\
\midrule
All categories & 5375 & 107 & 1.39 & [\ensuremath{-}0.64, 4.32] & 0.69 & 0.072 & 0.072 & 0.030 \\
Coding (agentic) & 363 & 75 & 1.89 & [\ensuremath{-}4.47, 10.23] & 0.71 & 0.079 & 0.078 & 0.033 \\
Knowledge & 2386 & 103 & 1.33 & [\ensuremath{-}5.62, $+\infty$] & 0.68 & 0.068 & 0.068 & 0.030 \\
Language/chat & 1809 & 94 & 0.78 & [\ensuremath{-}10.72, $+\infty$] & 0.52 & 0.036 & 0.036 & 0.020 \\
Technical & 817 & 82 & 2.15 & [0.52, 4.45] & 0.94 & 0.234 & 0.225 & 0.089 \\
\bottomrule
\end{tabular}
\begin{tablenotes}[flushleft]\footnotesize
\item \textit{Notes:} OpenRouter usage: dependent variable is log average weekly tokens of model $j$ in category $c$ and month $m$ (2025-09--2026-10, top-50 models per category-week matched to AA). Two-step estimator: the price coefficient comes from within-model price changes with model and category-month fixed effects ($\hat\alpha=-0.38$, SE 0.13); it is imposed in a second step with category-month and lab fixed effects, open-weights, reasoning and log model age. Intervals from a bootstrap over models of both steps.
\end{tablenotes}
\end{threeparttable}
\end{table}

\emph{Pooling.} The non-linear estimators share models, and their bootstrap draws are correlated (\PoCorrPU{} between prices and usage, \PoCorrPC{} between per-token and per-task prices). Table~\ref{tab:pooled} resamples models jointly across them, resamples applications separately and combines the estimates by minimum distance. Prices and usage reveal a common curvature (overidentification $p=\JpPU$) and pool to $\bar\rho=\PoPU$ ($[\PoPUlo,\PoPUhi]$); a share \PoPUPz{} of pooled draws is at or below zero (\FmPUPz{} when families are resampled), and additivity is rejected at a one-sided $p$ of \PoPUP{} (\FmPUP{} by family). Application choices reveal more curvature (\ApAll; between \CsAll{} and \CsPrior{} under consideration sets that do not condition on the application's choices), and a common curvature across all three sources is rejected at about the 5\% level ($J=\JPUA$, $p=\JpPUA$). With the flexible-level estimator these differences are imprecise (Section~\ref{sec:general}).

\begin{table}[htbp]\centering
\scriptsize
\caption{Pooling the curvature estimates}\label{tab:pooled}
\begin{threeparttable}
\begin{tabular}{lcccl}
\toprule
& $\hat\rho$ & 95\% CI & $\Pr^*(\rho\le1)$ & Weights \\
\midrule
\multicolumn{5}{l}{\textit{(a) Single estimates, joint bootstrap}}\\
Hedonic, per-token price & 1.88 & [0.87, 3.90] & 0.054 & \\
Hedonic, per-task cost & 1.91 & [1.07, 3.64] & 0.010 & \\
OpenRouter usage & 1.39 & [\ensuremath{-}1.57, 4.62] & 0.298 & \\
Application choices & 4.67 & [2.90, 7.20] & 0.000 & \\
\addlinespace
\multicolumn{5}{l}{\textit{(b) Pooled, minimum distance}}\\
Price + usage & 1.76 & [0.59, 3.69] & 0.070 & P 0.76, U 0.24 \\
Price + usage + applications & 2.55 & [1.50, 4.19] & 0.016 & P 0.56, U 0.17, A 0.27 \\
Cost + usage + applications & 2.44 & [1.58, 4.31] & 0.016 & C 0.63, U 0.15, A 0.22 \\
Price + usage + applications, diagonal weights & 2.55 & [1.49, 4.17] & 0.016 & P 0.55, U 0.18, A 0.27 \\
Price + usage + applications, equal weights & 2.65 & [1.42, 4.16] & 0.018 & P 0.33, U 0.33, A 0.33 \\
\addlinespace
\multicolumn{5}{l}{\textit{(c) Overidentification: common curvature across sources}}\\
& $J$ & df & $p$ & \\
Price + usage & 0.13 & 1 & 0.723 & \\
Price + usage + applications & 6.55 & 2 & 0.038 & \\
Cost + usage + applications & 6.84 & 2 & 0.033 & \\
\bottomrule
\end{tabular}
\begin{tablenotes}[flushleft]\footnotesize
\item \textit{Notes:} Joint nonparametric bootstrap (500 draws): models are resampled once per draw and the same draw is used for the hedonic, per-task cost and usage estimators, so that their correlation is preserved; applications are resampled independently. Single-estimate intervals therefore differ slightly from those in the main tables. Pooled estimates are weighted averages $\bar\rho=\omega'\hat\rho$ with minimum-distance weights $\omega\propto\Sigma^{-1}\iota$, where $\Sigma$ is the bootstrap covariance of the estimates winsorised at the 2.5th and 97.5th percentiles; diagonal weights ignore the correlation; equal weights ignore precision. $\Pr^*(\rho\le1)$ is the share of bootstrap draws of the (pooled) estimate at or below one. Weights: P price, C per-task cost, U usage, A applications. Panel (c): minimum-distance $J$ statistic $(\hat\rho-\bar\rho\iota)'\Sigma^{-1}(\hat\rho-\bar\rho\iota)$, chi-square with $k-1$ degrees of freedom under a common curvature.
\end{tablenotes}
\end{threeparttable}
\end{table}

\section{Additional results}\label{app:cf}

\emph{Components and jaggedness.} Table~\ref{tab:desc} describes the ten capability components and Figure~\ref{fig:jagged} the dispersion of capability profiles summarised in Section~\ref{sec:data}. Figure~\ref{fig:profile} shows how the fit of the hedonic, usage and agentic-score equations varies with the CES curvature.

\begin{table}[htbp]\centering
\small
\caption{Artificial Analysis Intelligence Index components (models with all ten scores)}\label{tab:desc}
\begin{threeparttable}
\begin{tabular}{lrrrrr}
\toprule
Component & Mean & SD & Min & Max & Weakest for \# models \\
\midrule
MMLU-Pro & 0.722 & 0.163 & 0.055 & 0.898 & 4 \\
GPQA Diamond & 0.616 & 0.180 & 0.196 & 0.908 & 6 \\
Humanity's Last Exam & 0.086 & 0.065 & 0.027 & 0.372 & 62 \\
LiveCodeBench & 0.503 & 0.244 & 0.003 & 0.917 & 3 \\
SciCode & 0.291 & 0.119 & 0.000 & 0.561 & 22 \\
AIME 2025 & 0.511 & 0.313 & 0.000 & 0.990 & 15 \\
IFBench & 0.426 & 0.149 & 0.121 & 0.796 & 32 \\
AA-LCR (long context) & 0.308 & 0.239 & 0.000 & 0.756 & 64 \\
$\tau^2$-bench (agentic tool use) & 0.379 & 0.270 & 0.000 & 0.959 & 39 \\
Terminal-Bench Hard (agentic coding) & 0.118 & 0.119 & 0.000 & 0.470 & 14 \\
\bottomrule
\end{tabular}
\begin{tablenotes}[flushleft]\footnotesize
\item \textit{Notes:} Raw scores (share correct) of the 261 AA models with all ten v3 components, median over the months in which each score is reported. The last column counts models whose lowest within-benchmark percentile is on that component. Mean off-diagonal correlation of percentile scores: 0.77; first principal component share: 0.80.
\end{tablenotes}
\end{threeparttable}
\end{table}
\FigJagged
\FigProfile

\emph{Rival-relative contribution and applications.} Table~\ref{tab:mech} reports the regressions of usage and prices on the rival-relative contribution of Section~\ref{sec:mech}, and Table~\ref{tab:apps} the application-level curvature estimates.

\begin{table}[htbp]\centering
\scriptsize
\caption{Own capability versus rival-relative contribution}\label{tab:mech}
\begin{threeparttable}
\begin{tabular}{llccccc}
\toprule
& Temperature $\tau$ & $R^2_w$: own level & $R^2_w$: rival margin & $R^2_w$: both & Own level (SE) & Rival margin (SE) \\
\midrule
Log price & 0.02 & 0.223 & 0.095 & 0.247 & 1.25 (0.19) & 0.13 (0.04) \\
Log price & 0.05 & 0.223 & 0.105 & 0.228 & 1.28 (0.21) & 0.06 (0.05) \\
Log price & 0.1 & 0.223 & 0.176 & 0.226 & 1.20 (0.27) & 0.08 (0.09) \\
Log price & 0.2 & 0.223 & 0.203 & 0.227 & 1.06 (0.34) & 0.22 (0.21) \\
Log price & top-3 count & -- & -- & 0.239 & 1.34 (0.19) & 0.17 (0.06) \\
\addlinespace
Log usage & 0.02 & 0.072 & 0.045 & 0.091 & 1.02 (0.29) & 0.14 (0.05) \\
Log usage & 0.05 & 0.072 & 0.075 & 0.094 & 0.75 (0.35) & 0.20 (0.08) \\
Log usage & 0.1 & 0.072 & 0.090 & 0.090 & 0.08 (0.55) & 0.37 (0.16) \\
Log usage & 0.2 & 0.072 & 0.087 & 0.087 & \ensuremath{-}0.20 (0.68) & 0.78 (0.35) \\
Log usage & top-3 count & -- & -- & 0.074 & 1.20 (0.29) & 0.06 (0.06) \\
\bottomrule
\end{tabular}
\begin{tablenotes}[flushleft]\footnotesize
\item \textit{Notes:} Own level: log mean percentile score. Rival margin: log of $MC_j=-\tau\sum_k\log(1-w_{jk})$ with $w_{jk}=e^{s_{jk}/\tau}/\sum_i e^{s_{ik}/\tau}$ over the models offered in the month, the loss in routed value if model $j$ were withdrawn when each skill's tasks go to the best available model with logit noise $\tau$. Top-3 count: number of components on which the model ranks among the month's three best. Price: month and lab FE. Usage: log weekly tokens net of the within-model price effect, category-month and lab FE, log age. SE clustered by model.
\end{tablenotes}
\end{threeparttable}
\end{table}
\begin{table}[htbp]\centering
\scriptsize
\caption{Capability aggregation inside applications}\label{tab:apps}
\begin{threeparttable}
\begin{tabular}{lrrrrcccc}
\toprule
Group & Apps & App-mo. & Eff.\ $N$ & $\hat\rho$ & 95\% CI & $\Pr^*(\rho\ge1)$ & $\ell_{\hat\rho}-\ell_{\rho=1}$ & $\ell_{\hat\rho}-\ell_{\min}$ \\
\midrule
All apps & 52 & 210 & 5.8 & 4.67 & [2.90, 7.20] & 1.00 & 5.3 & 40.5 \\
Concentrated apps & 25 & 107 & 2.7 & 4.31 & [2.72, 6.69] & 1.00 & 3.3 & 22.6 \\
Diversified apps & 27 & 103 & 8.6 & 5.31 & [0.25, $+\infty$] & 0.95 & 1.9 & 16.6 \\
Coding/agent apps & 28 & 113 & 5.5 & 5.04 & [3.05, 7.79] & 1.00 & 4.7 & 30.4 \\
Other apps & 24 & 97 & 6.1 & 3.77 & [\ensuremath{-}0.97, $+\infty$] & 0.82 & 0.8 & 9.1 \\
Concentrated non-coding apps & 11 & 40 & 2.7 & 3.90 & [2.06, $+\infty$] & 1.00 & 1.0 & 7.5 \\
Eff.\ $N<2.5$ & 13 & 60 & 1.8 & 2.35 & [1.23, 4.44] & 0.99 & 0.5 & 14.1 \\
\bottomrule
\end{tabular}
\begin{tablenotes}[flushleft]\footnotesize
\item \textit{Notes:} Fractional multinomial logit of each application's token shares across the full-component AA models offered in the month by the labs the application uses, with the CES aggregate, log price and open-weights and reasoning indicators; $\rho$ profiled on a grid and refined between neighbouring grid points. Data: Wayback captures of OpenRouter application pages (2026-04--2026-11), top models per application; 86\% of tokens matched to AA. Effective $N$: inverse Herfindahl index of the application's model shares; concentrated apps are below the median (5.7). $\ell$: log-likelihood. The log-price coefficient is between \ensuremath{-}0.71 and \ensuremath{-}0.53 across groups. Intervals: bootstrap over applications (500 draws).
\end{tablenotes}
\end{threeparttable}
\end{table}

\emph{Robustness of the hedonic curvature.} Table~\ref{tab:meas} reports the measurement-error simulation summarised in Section~\ref{sec:hedonic}; Tables~\ref{tab:robust} and~\ref{tab:ident} report the full set of normalisations, samples, fixed effects, cost controls, launch prices, alternative batteries, within-family first differences and quarterly cross-sections. Quarterly cross-sections rise from \RhoQfirst{} in \QFirst{} to \RhoQlast{} in \QLast, with overlapping intervals; crowded and sparse regions of capability space give similar estimates (\RhoCrowd{} and \RhoSparse).

\begin{table}[htbp]\centering
\small
\caption{Can measurement error in benchmark scores produce the estimates?}\label{tab:meas}
\begin{threeparttable}
\begin{tabular}{llcccc}
\toprule
True $\rho$ & Noise & Median $\hat\rho$ & 10th--90th pct. & $\Pr(\hat\rho\ge1)$ & $\Pr(R^2_{\min}>R^2_{\rho=1})$ \\
\midrule
\ensuremath{-}5 & none & \ensuremath{-}6.37 & -- & 0.00 & 1.00 \\
\ensuremath{-}5 & calibrated & \ensuremath{-}1.23 & [\ensuremath{-}3.18, \ensuremath{-}0.80] & 0.00 & 0.97 \\
\ensuremath{-}5 & 3$\times$ calibrated & \ensuremath{-}0.04 & [\ensuremath{-}0.45, 0.36] & 0.03 & 0.01 \\
\addlinespace
\ensuremath{-}1 & none & \ensuremath{-}1.03 & -- & 0.00 & 1.00 \\
\ensuremath{-}1 & calibrated & \ensuremath{-}0.45 & [\ensuremath{-}0.67, \ensuremath{-}0.24] & 0.00 & 0.03 \\
\ensuremath{-}1 & 3$\times$ calibrated & 0.25 & [\ensuremath{-}0.06, 0.66] & 0.01 & 0.00 \\
\addlinespace
0 & none & 0.38 & -- & 0.00 & 0.00 \\
0 & calibrated & 0.16 & [\ensuremath{-}0.04, 0.47] & 0.00 & 0.00 \\
0 & 3$\times$ calibrated & 0.52 & [0.23, 0.87] & 0.07 & 0.00 \\
\addlinespace
1 & none & 0.97 & -- & 0.00 & 0.00 \\
1 & calibrated & 0.91 & [0.58, 1.23] & 0.33 & 0.00 \\
1 & 3$\times$ calibrated & 0.86 & [0.48, 1.29] & 0.34 & 0.00 \\
\addlinespace
2 & none & 2.24 & -- & 1.00 & 0.00 \\
2 & calibrated & 1.76 & [1.25, 2.26] & 0.98 & 0.00 \\
2 & 3$\times$ calibrated & 1.15 & [0.73, 1.61] & 0.70 & 0.00 \\
\midrule
\multicolumn{6}{l}{Observed data: $\hat\rho=1.97$; SIMEX-corrected $\hat\rho=1.88$ (quadratic), 2.03 (linear)}\\
\bottomrule
\end{tabular}
\begin{tablenotes}[flushleft]\footnotesize
\item \textit{Notes:} Monte Carlo with the observed scores of the full-component models as truth. Prices are simulated from the hedonic equation with the true $\rho$, the estimated month and lab effects and a slope and residual variance that reproduce the observed within-$R^2$. Scores are then perturbed with binomial sampling noise $\sqrt{s(1-s)/n_k}$ based on each benchmark's item count (calibrated) or three times that, re-ranked into percentiles, and $\rho$ is re-estimated; 100 replications per cell. Percentiles here are within the full-component sample. SIMEX: extra noise of $\lambda$ times the calibrated variance ($\lambda=0.5,1,2,3$; 30 draws each), extrapolated to $\lambda=-1$.
\end{tablenotes}
\end{threeparttable}
\end{table}
\begin{table}[htbp]\centering
\scriptsize
\caption{Hedonic curvature: robustness}\label{tab:robust}
\begin{threeparttable}
\begin{tabular}{p{5.6cm}rrrcccc}
\toprule
Specification & $N$ & Models & $\hat\rho$ & 95\% CI & $\Pr^*(\rho\ge1)$ & $R^2_{\rho=1}$ & $R^2_{\min}$ \\
\midrule
Baseline: percentile scores, month + lab FE & 2592 & 226 & 1.88 & [0.86, 3.31] & 0.94 & 0.223 & 0.061 \\
Logit-z scores & 2592 & 226 & 2.67 & [1.16, $+\infty$] & 0.98 & 0.212 & 0.048 \\
Share of best score & 2592 & 226 & $15^{\dagger}$ & [0.81, $+\infty$] & 0.94 & 0.209 & 0.050 \\
Month + model-family FE (within family) & 2592 & 226 & 0.86 & [\ensuremath{-}0.02, 1.81] & 0.40 & 0.263 & 0.080 \\
Month FE only (no lab FE) & 2592 & 226 & 1.98 & [1.04, 3.54] & 0.98 & 0.198 & 0.059 \\
Reasoning models only & 1281 & 110 & 3.55 & [1.90, $+\infty$] & 0.99 & 0.202 & 0.085 \\
Open-weight models only & 1522 & 136 & 0.04 & [\ensuremath{-}0.88, $+\infty$] & 0.18 & 0.177 & 0.099 \\
Proprietary models only & 1070 & 90 & 2.00 & [0.81, 3.69] & 0.94 & 0.406 & 0.070 \\
Upper half of mean capability & 1296 & 107 & 1.88 & [$-\infty$, $+\infty$] & 0.73 & 0.060 & 0.000 \\
Single cross-section (2026-11) & 137 & 137 & 3.19 & [1.48, $+\infty$] & 0.99 & 0.233 & 0.049 \\
Eight non-agentic components & 2592 & 226 & 2.03 & [0.75, 5.99] & 0.93 & 0.207 & 0.076 \\
Six-component subset (no HLE, SciCode, LCR, TB-Hard) & 2592 & 226 & 3.16 & [\ensuremath{-}0.33, $+\infty$] & 0.81 & 0.203 & 0.109 \\
Output-token price & 2592 & 226 & 2.03 & [0.94, 3.50] & 0.96 & 0.239 & 0.065 \\
\bottomrule
\end{tabular}
\begin{tablenotes}[flushleft]\footnotesize
\item \textit{Notes:} Each row re-estimates the equal-weight CES curvature in the hedonic log-price equation. $\Pr^*$ is the share of model-bootstrap draws (100) with $\rho\ge1$. The last two columns report within-$R^2$ under the additive and weakest-link restrictions. $^{\dagger}$Estimate at the boundary of the search range. The baseline interval differs slightly from Table~\ref{tab:hedonic}, which uses 200 draws.
\end{tablenotes}
\end{threeparttable}
\end{table}
\begin{table}[htbp]\centering
\scriptsize
\caption{Hedonic curvature: scale, costs, price-setters and timing}\label{tab:ident}
\begin{threeparttable}
\begin{tabular}{p{6.1cm}rrrcccc}
\toprule
Specification & $N$ & Models & $\hat\rho$ & 95\% CI & $\Pr^*(\rho\ge1)$ & $R^2_{\rho=1}$ & $R^2_{\min}$ \\
\midrule
\multicolumn{8}{l}{\textit{Scale and battery}}\\
Raw accuracy (scores as success probabilities) & 2592 & 226 & $15^{\dagger}$ & [0.79, $+\infty$] & 0.91 & 0.202 & 0.055 \\
Alternative battery (GDPval, Omniscience, CritPt, \dots) & 2944 & 342 & 1.81 & [0.62, 3.17] & 0.93 & 0.271 & 0.098 \\
\addlinespace\multicolumn{8}{l}{\textit{Costs and price-setters}}\\
Cost controls (speed, context, active parameters) & 2592 & 226 & 2.92 & [1.65, 9.90] & 1.00 & 0.191 & 0.047 \\
Lab x month fixed effects & 2592 & 226 & 1.86 & [1.02, 3.42] & 0.98 & 0.229 & 0.061 \\
Launch prices only (first priced month) & 226 & 226 & 1.53 & [0.55, 3.06] & 0.88 & 0.297 & 0.099 \\
Later months only & 2366 & 220 & 1.93 & [0.87, 3.81] & 0.95 & 0.218 & 0.057 \\
\addlinespace\multicolumn{8}{l}{\textit{Competition}}\\
Crowded segments (rivals nearby >= median) & 1332 & 171 & 1.91 & [0.46, 3.72] & 0.88 & 0.078 & 0.001 \\
Sparse segments (rivals nearby < median) & 1260 & 199 & 2.09 & [0.67, 7.25] & 0.91 & 0.235 & 0.079 \\
\addlinespace\multicolumn{8}{l}{\textit{Successive versions within a family (first differences)}}\\
Consecutive releases, month-adjusted model price & 128 & 59 fam. & 0.75 & [\ensuremath{-}0.25, 1.50] & 0.39 & 0.255 & 0.043$^{\ddagger}$ \\
\addlinespace\multicolumn{8}{l}{\textit{Cross-sections by quarter}}\\
Quarter 2025Q3 & 140 & 140 & 1.34 & [0.36, 2.78] & 0.78 & 0.315 & 0.107 \\
Quarter 2025Q4 & 541 & 215 & 1.49 & [0.53, 3.09] & 0.88 & 0.285 & 0.101 \\
Quarter 2026Q1 & 581 & 204 & 2.01 & [0.94, 3.82] & 0.96 & 0.229 & 0.061 \\
Quarter 2026Q2 & 548 & 187 & 1.97 & [0.72, 4.07] & 0.94 & 0.205 & 0.057 \\
Quarter 2026Q3 & 498 & 172 & 2.16 & [0.98, 4.79] & 0.96 & 0.167 & 0.028 \\
Quarter 2026Q4 & 284 & 147 & 3.15 & [1.85, $+\infty$] & 1.00 & 0.236 & 0.049 \\
\bottomrule
\end{tabular}
\begin{tablenotes}[flushleft]\footnotesize
\item \textit{Notes:} Equal-weight CES curvature in the hedonic log-price equation (month and lab fixed effects, open-weights and reasoning controls) unless stated. Cost controls: log median output speed, log context window and log active parameters from the AA archive, each with a missing indicator. Launch prices: each model's first priced month. Crowding: number of other labs' models within 0.10 of own mean percentile in the month. Intervals: model bootstrap (60--100 draws; families for first differences). $^{\dagger}$At the boundary of the search range. $^{\ddagger}$Fit at $\rho=-40$.
\end{tablenotes}
\end{threeparttable}
\end{table}
\begin{table}[htbp]\centering
\scriptsize
\caption{Per-token prices versus per-task costs}\label{tab:cost}
\begin{threeparttable}
\begin{tabular}{lrrrcccccc}
\toprule
Dependent variable & $N$ & Models & $\hat\rho$ & 95\% CI & $\Pr^*(\rho\ge1)$ & $R^2_{\hat\rho}$ & $R^2_{\rho=1}$ & $R^2_{\rho=0}$ & $R^2_{\min}$ \\
\midrule
Per-token price (same sample) & 2584 & 225 & 1.89 & [0.81, 4.03] & 0.93 & 0.230 & 0.225 & 0.198 & 0.062 \\
Per-token price, verbosity control & 2584 & 225 & 2.03 & [1.13, 3.90] & 0.99 & 0.259 & 0.251 & 0.216 & 0.064 \\
Per-task cost & 2584 & 225 & 1.91 & [1.12, 3.86] & 0.98 & 0.314 & 0.306 & 0.266 & 0.079 \\
\midrule
\multicolumn{10}{l}{\textit{Annual change in quality-adjusted prices (time-dummy index, \%)}}\\
& \multicolumn{3}{c}{AA composite} & \multicolumn{3}{c}{Estimated CES} & \multicolumn{3}{c}{Weakest link} \\
Per-token price & \multicolumn{3}{c}{\ensuremath{-}16.5} & \multicolumn{3}{c}{\ensuremath{-}16.4} & \multicolumn{3}{c}{\ensuremath{-}6.7} \\
Per-task cost & \multicolumn{3}{c}{\ensuremath{-}11.9} & \multicolumn{3}{c}{\ensuremath{-}11.0} & \multicolumn{3}{c}{3.8} \\
\bottomrule
\end{tabular}
\begin{tablenotes}[flushleft]\footnotesize
\item \textit{Notes:} Per-task cost: the cost of running AA's Intelligence Index battery, (input tokens $\times$ input price $+$ output tokens $\times$ output price)$/10^6$, with each model's median token counts and the month's list prices. Verbosity control: log output tokens. Month and lab fixed effects, open-weights and reasoning controls; model bootstrap (100 draws). Price indices: annualised trend of month coefficients with the stated quality aggregate.
\end{tablenotes}
\end{threeparttable}
\end{table}

\emph{Families and labs.} Table~\ref{tab:family} repeats the main inference treating model families or labs, rather than models, as independent units, and re-estimates the challenger-entry contrast with capability exposure built without AIME 2025 and LiveCodeBench, the components most exposed to test contamination.

\begin{table}[htbp]\centering
\scriptsize
\caption{Inference at the level of model families and labs}\label{tab:family}
\begin{threeparttable}
\begin{tabular}{llccc}
\toprule
& Clustering & $\hat\rho$ or coefficient & 95\% CI or (SE) & $\Pr^*(\rho\le1)$ \\
\midrule
\multicolumn{5}{l}{\textit{(a) Curvature, bootstrap over model families}}\\
Per-token price & family & 1.88 & [0.77, 4.33] & 0.090 \\
Per-token price, no lab effects & family & 1.98 & [0.93, $+\infty$] & 0.055 \\
Per-task cost & family & 1.91 & [0.83, 3.21] & 0.060 \\
OpenRouter usage & family & 1.39 & [\ensuremath{-}1.23, 3.70] & 0.310 \\
Price + usage, pooled & family & 1.71 & [0.44, 3.89] & 0.090 \\
\addlinespace
\multicolumn{5}{l}{\textit{(b) Horse race: log weakest component given log mean}}\\
Coefficient on log minimum & model & \ensuremath{-}0.30 & (0.11) & \\
Coefficient on log minimum & family & \ensuremath{-}0.30 & (0.11) & \\
Coefficient on log minimum & lab & \ensuremath{-}0.30 & (0.13) & \\
\addlinespace
\multicolumn{5}{l}{\textit{(c) Rival entry, challenger releases: strong-minus-weak displacement}}\\
All ten components & model (111) & 4.27 & (1.60) & \\
All ten components & family (66) & 4.27 & (2.17) & \\
All ten components & lab (18) & 4.27 & (2.28) & \\
Without AIME 2025 and LiveCodeBench & model (111) & 2.97 & (1.59) & \\
Without AIME 2025 and LiveCodeBench & family (66) & 2.97 & (1.93) & \\
\bottomrule
\end{tabular}
\begin{tablenotes}[flushleft]\footnotesize
\item \textit{Notes:} Panel (a): nonparametric bootstrap resampling model families (creator and base model name; 98 families for 226 priced models), 200 draws, all estimation steps repeated, the same family draw used for all estimators; pooled estimate with minimum-distance weights as in Table~\ref{tab:pooled}. Panel (b): specification of Table~\ref{tab:hedonic} (month and lab effects, open-weights and reasoning indicators), CR1 standard errors. Panel (c): challenger-release design of Table~\ref{tab:events}, coefficient on strong-minus-weak displacement with common displacement controlled; number of clusters in parentheses.
\end{tablenotes}
\end{threeparttable}
\end{table}

\emph{Baseline estimates: further inference.} Table~\ref{tab:final2} reports further inference for the flexible-level estimator of Section~\ref{sec:estimator}: market-level shares with models, families or labs resampled and with variants of the category set; prices with lab effects, family effects or family-month means; price indices under the range of curvatures the conservative price estimate allows; and application choices with model families, or families and applications, resampled.

\begin{table}[htbp]\centering
\scriptsize
\caption{Conservative estimates: inference, families and price indices}\label{tab:final2}
\begin{threeparttable}
\begin{tabular}{lccc}
\toprule
& Estimate & 95\% CI & $\Pr^*(\rho\le1)$ \\
\midrule
\multicolumn{4}{l}{\textit{(a) Market-level curvature, category shares, flexible-level logit}}\\
Point estimate & 1.78 & & \\
\quad Resampling models (226) & & [\ensuremath{-}2.59, 3.46] & 0.294 \\
\quad Resampling model families (98) & & [\ensuremath{-}3.34, 3.86] & 0.336 \\
\quad Resampling labs (29) & & [\ensuremath{-}12.64, 3.93] & 0.382 \\
Without the five highest-usage models & \ensuremath{-}1.47 & [\ensuremath{-}6.53, 1.01] & 0.970 \\
Without programming & 1.73 & [\ensuremath{-}3.22, 3.76] & 0.365 \\
Well-mapped categories only & 2.19 & [\ensuremath{-}1.25, 3.98] & 0.195 \\
\addlinespace
\multicolumn{4}{l}{\textit{(b) Prices, flexible-level local curvature}}\\
Lab effects (baseline) & 2.24 & [0.44, 4.20] & 0.068 \\
Family effects (within family) & 1.58 & [\ensuremath{-}2.29, 2.65] & 0.406 \\
Family-month means (between families) & 3.71 & [\ensuremath{-}1.68, 6.75] & 0.080 \\
\addlinespace
\multicolumn{4}{l}{\textit{(c) Price index minus composite index, percentage points per year}}\\
CES at lower end of price curvature ($\rho=0.44$) & 0.1 & [\ensuremath{-}0.6, 1.0] & \\
Additive ($\rho=1.00$) & \ensuremath{-}0.2 & [\ensuremath{-}0.8, 0.6] & \\
CES at market-level curvature ($\rho=1.78$) & \ensuremath{-}0.0 & [\ensuremath{-}0.9, 0.9] & \\
CES at price curvature ($\rho=2.24$) & 0.2 & [\ensuremath{-}0.9, 1.2] & \\
CES at upper end of price curvature ($\rho=4.20$) & 1.2 & [\ensuremath{-}0.4, 2.7] & \\
Weakest link & 9.8 & [4.4, 14.6] & \\
\addlinespace
\multicolumn{4}{l}{\textit{(d) Application-level curvature, flexible-level logit}}\\
Labs used; resampling families & 2.87 & [0.83, 4.95] & 0.045 \\
Labs used; families and applications & 2.87 & [\ensuremath{-}0.28, 5.14] & 0.090 \\
All models; resampling families & 2.08 & [0.10, 4.01] & 0.120 \\
All models; families and applications & 2.08 & [0.05, 4.44] & 0.180 \\
\bottomrule
\end{tabular}
\begin{tablenotes}[flushleft]\footnotesize
\item \textit{Notes:} Panel (a): flexible-level fractional logit of OpenRouter category-month token shares (Table~\ref{tab:estcheck}); resampled units enter every choice set in which they are offered, with multiplicity weights; variants use a bootstrap over model families. Panel (b): flexible-level estimator in log prices with month effects and lab effects, family effects, or on family-month means; bootstrap over families. Panel (c): annualised time-dummy price index with each aggregator minus the index with the equal-weight composite; bootstrap over models with the aggregators held fixed. Panel (d): flexible-level fractional logit of application shares; resampled model families enter every choice set in which they are offered, and resampled applications weight their choice sets.
\end{tablenotes}
\end{threeparttable}
\end{table}

\emph{Usage.} Figure~\ref{fig:event} shows usage around large price cuts; Figure~\ref{fig:demandcat} shows the demand-side curvature by category. Table~\ref{tab:entry} reports month-on-month usage responses to rival-driven changes in $MC_j$ over the full sample, and Table~\ref{tab:gaps} the skill-group shortfall regressions.

\FigEvent
\FigDemandCat
\begin{table}[htbp]\centering
\scriptsize
\caption{Usage responses to rival-driven displacement}\label{tab:entry}
\begin{threeparttable}
\begin{tabular}{lccccc}
\toprule
 & (1) & (2) & (3) & (4) & (5) \\
\midrule
$\Delta\log MC$ ($\tau=0.10$) & 0.762 & 0.774 &  &  &  \\
 & (0.529) & (0.526) &  &  &  \\
$\Delta\log MC$ ($\tau=0.05$) &  &  & 0.082 &  &  \\
 &  &  & (0.120) &  &  \\
Overtaken on a top-3 skill &  &  &  & \ensuremath{-}0.072 &  \\
 &  &  &  & (0.152) &  \\
$\Delta\log MC$, coding skills &  &  &  &  & 0.973 \\
 &  &  &  &  & (0.342) \\
$\Delta\log MC$, general skills &  &  &  &  & \ensuremath{-}0.695 \\
 &  &  &  &  & (0.581) \\
\quad $\times$ programming &  &  &  &  & 0.606 \\
 &  &  &  &  & (1.090) \\
\quad $\times$ programming (general) &  &  &  &  & \ensuremath{-}0.943 \\
 &  &  &  &  & (1.389) \\
$\Delta$ generic standing &  & 1.659 & 1.663 & 2.101 & 1.349 \\
 &  & (2.569) & (2.568) & (2.647) & (2.465) \\
$\Delta\log p$ &  & \ensuremath{-}0.175 & \ensuremath{-}0.175 & \ensuremath{-}0.175 & \ensuremath{-}0.175 \\
 &  & (0.075) & (0.074) & (0.074) & (0.075) \\
\midrule
Observations & 4194 & 4194 & 4194 & 4194 & 4194 \\
Models & 97 & 97 & 97 & 97 & 97 \\
\bottomrule
\end{tabular}
\begin{tablenotes}[flushleft]\footnotesize
\item \textit{Notes:} Dependent variable: month-on-month change in log weekly tokens of a model in a category. Capability vectors are fixed, so changes in $\log MC$ (equation~\ref{eq:mc}) arise only from entry and exit of rivals. Generic standing: percentile of the model's mean capability among models offered in the month. Overtaken: the model loses a top-3 rank on some component between months. Coding skills: LiveCodeBench, SciCode, Terminal-Bench Hard, $\tau^2$-bench; general skills: the other six. All columns include category-month fixed effects; SE clustered by model.
\end{tablenotes}
\end{threeparttable}
\end{table}
\begin{table}[htbp]\centering
\scriptsize
\caption{Which weak links are penalised?}\label{tab:gaps}
\begin{threeparttable}
\begin{tabular}{lccccr}
\toprule
Sample & Agentic & Knowledge & Reasoning & Instruction/context & $N$ \\
\midrule
Price & \ensuremath{-}1.69 (1.39) & \ensuremath{-}1.83 (2.89) & \ensuremath{-}3.90 (3.11) & 0.66 (1.41) & 2592 \\
Usage: all & \ensuremath{-}2.71 (1.87) & \ensuremath{-}2.57 (3.17) & 3.62 (2.99) & 1.40 (1.44) & 5375 \\
Usage: Coding (agentic) & \ensuremath{-}5.65 (3.19) & 3.77 (5.59) & 0.02 (7.52) & 1.81 (3.35) & 363 \\
Usage: Knowledge & \ensuremath{-}2.10 (1.82) & \ensuremath{-}3.28 (3.19) & 5.87 (2.84) & 0.61 (1.47) & 2386 \\
Usage: Language/chat & \ensuremath{-}2.56 (2.00) & \ensuremath{-}3.68 (3.76) & 2.51 (4.04) & 2.38 (1.50) & 1809 \\
Usage: Technical & \ensuremath{-}2.87 (2.22) & \ensuremath{-}0.87 (3.66) & 1.59 (3.38) & 1.70 (2.14) & 817 \\
\addlinespace
Usage: shortfall $\times$ chain score & \ensuremath{-}0.96 (1.20) & 3.26 (2.62) & 2.63 (2.83) & 2.78 (1.24) & 5375 \\
\bottomrule
\end{tabular}
\begin{tablenotes}[flushleft]\footnotesize
\item \textit{Notes:} Coefficients on skill-group shortfalls, the average of $\max(0,\bar s_j-s_{jk})$ over the group's components, in equations that also contain the log mean percentile. Agentic: $\tau^2$-bench, Terminal-Bench Hard; knowledge: MMLU-Pro, GPQA, HLE; reasoning: LiveCodeBench, SciCode, AIME; instruction/context: IFBench, LCR. A negative coefficient means a shortfall lowers price or usage at a given mean. Chain score: programming 2, technology and science 1, other categories 0 (authors' coding). SE clustered by model in parentheses.
\end{tablenotes}
\end{threeparttable}
\end{table}

\emph{DeepSeek releases.} Table~\ref{tab:ds} and Figure~\ref{fig:ds} report the DeepSeek-only design in full, including the baseline without erosion controls, in which the most exposed incumbents show a pre-trend, and a specification that removes series-specific linear trends estimated on the eight pre-event weeks, under which the estimates become noisy and insignificant (\DsDtB, SE \DsDtSe).

\begin{table}[htbp]\centering
\scriptsize
\caption{Incumbents' responses to DeepSeek releases}\label{tab:ds}
\begin{threeparttable}
\begin{tabular}{lccccc}
\toprule
 & (1) Usage & (2) Usage & (3) Usage & (4) Usage, detrended & (5) Price \\
\midrule
DeepSeek displacement $\times$ post & 7.20 & 10.96 &  & \ensuremath{-}2.27 &  \\
 & (2.79) & (3.58) &  & (6.35) &  \\
\quad on DeepSeek's strong skills &  &  & 11.43 &  & 0.45 \\
 &  &  & (3.22) &  & (0.65) \\
\quad on DeepSeek's weak skills &  &  & 1.55 &  & 0.29 \\
 &  &  & (4.67) &  & (0.76) \\
Other entrants' displacement $\times$ post &  & 0.60 & 0.13 &  &  \\
 &  & (0.57) & (0.57) &  &  \\
Past erosion $\times$ post &  & \ensuremath{-}7.63 & \ensuremath{-}11.67 &  &  \\
 &  & (10.02) & (10.11) &  &  \\
Similar capability $\times$ post & 0.15 & 0.16 & 0.13 & 0.12 & \ensuremath{-}0.00 \\
 & (0.18) & (0.17) & (0.18) & (0.34) & (0.03) \\
Similar price $\times$ post & 0.08 & 0.10 & 0.11 & \ensuremath{-}0.26 & \ensuremath{-}0.03 \\
 & (0.11) & (0.11) & (0.11) & (0.28) & (0.02) \\
DeepSeek better on average $\times$ post & \ensuremath{-}0.06 & \ensuremath{-}0.04 & \ensuremath{-}0.09 & \ensuremath{-}0.44 & 0.05 \\
 & (0.17) & (0.16) & (0.18) & (0.30) & (0.05) \\
\midrule
Model age $\times$ post & & yes & yes & yes & \\
Observations & 14916 & 14916 & 14916 & 14916 & 2209 \\
\bottomrule
\end{tabular}
\begin{tablenotes}[flushleft]\footnotesize
\item \textit{Notes:} Stacked difference-in-differences around three DeepSeek releases (V3.1, 21 August 2025; V3.1 Terminus and V3.2-Exp, 22 September 2025; V3.2 and V3.2 Speciale, 1 December 2025). Displacement: change in an incumbent's log rival-relative contribution $\log MC_j$ when only the DeepSeek models are added to the previous month's offered set (more negative = more displaced); strong (weak) skills: components on which the release scores above (below) its own mean. Usage: log weekly OpenRouter tokens by model and category, weeks $-8$ to $+7$, with model-category-event and category-week-event fixed effects. Column (4) removes series-specific linear trends estimated on pre-event weeks. Price: log monthly list price, months $-3$ to $+3$, model-event and month-event fixed effects. SE clustered by model.
\end{tablenotes}
\end{threeparttable}
\end{table}
\FigDs

\emph{Specification curve.} Figure~\ref{fig:spec} re-estimates the challenger-release design under \SpcN{} combinations of entrant labs (challenger labs, challengers without DeepSeek, all labs), strong-release threshold (top 50, 40 or 30\% of mean capability), grouping window (7, 14 or 28 days) and temperature ($\tau=0.05$, 0.10, 0.20). Section~\ref{sec:mech} summarises the results.

\FigSpec

\emph{Applications and restrictions.} Table~\ref{tab:appstruct} reports the application-level entry and demand-composition tests of Section~\ref{sec:mech}; Table~\ref{tab:restrict} collects the evidence on the model's testable restrictions discussed in Section~\ref{sec:general}.

\begin{table}[htbp]\centering
\scriptsize
\caption{Entry and demand composition inside applications}\label{tab:appstruct}
\begin{threeparttable}
\begin{tabular}{lccc}
\toprule
\multicolumn{4}{l}{\textit{(a) Changes in application shares (percentage points) on rival-driven displacement}}\\
& Coefficient & SE & $N$ \\
\midrule
$\Delta\log MC_j$, all applications & \ensuremath{-}0.05 & 12.48 & 1741 \\
$\Delta\log MC_j$, concentrated applications & 1.11 & 20.42 & 587 \\
$\Delta\log MC_j$, diversified applications & \ensuremath{-}0.86 & 10.85 & 1154 \\
DeepSeek V4/V4.1 displacement (reduced form) & \ensuremath{-}47.88 & 97.11 & 1741 \\
$\Delta\log MC_j$ instrumented by DeepSeek displacement & \ensuremath{-}24.31 & 49.09 & 1741 \\
\midrule
\multicolumn{4}{l}{\textit{(b) Routing model on application choices}}\\
& $\hat\pi$ & $2\Delta\ell$: $\pi=1$ vs.\ $\pi=0$ & 95\% CI of $2\Delta\ell$ \\
\midrule
All applications (210 app-months) & 1.00 & 9.3 & [\ensuremath{-}0.1, 18.8] \\
Concentrated applications (107 app-months) & 1.00 & 4.5 & [\ensuremath{-}1.2, 12.3] \\
Diversified applications (103 app-months) & 1.00 & 4.1 & [\ensuremath{-}5.2, 13.8] \\
\bottomrule
\end{tabular}
\begin{tablenotes}[flushleft]\footnotesize
\item \textit{Notes:} Panel (a): consecutive monthly captures of OpenRouter application pages (2026-05, 2026-06, 2026-07, 2026-08); capabilities on the newer ten-component AA battery so that 2026 entrants count; application-month fixed effects; models the application uses in at least one of the two months; SE clustered by model. Panel (b): fractional logit of application token shares with the routing structure of Section~\ref{sec:model}; $\pi$ is the share of task-matched demand, estimated separately by group; $2\Delta\ell$ compares the fits with $\pi$ fixed at one and at zero; intervals from a bootstrap over applications.
\end{tablenotes}
\end{threeparttable}
\end{table}
\begin{table}[htbp]\centering\scriptsize
\caption{Testable restrictions of the routing model}\label{tab:restrict}
\begin{threeparttable}
\begin{tabular}{>{\raggedright\arraybackslash}p{3.6cm}>{\raggedright\arraybackslash}p{5.6cm}>{\raggedright\arraybackslash}p{3.6cm}}
\toprule
Restriction & Evidence & Rejected? \\
\midrule
(R1) Production complementary & Agentic scores on components, non-linear CES: $\hat\rho=\RhoTau$ for $\tau^2$-bench (interval excludes one), \RhoTB{} for Terminal-Bench Hard; weakest link predicts worst out of sample. Flexible-level, percentile scores: \BlTau{} $[\BlTaulo,\BlTauhi]$ and \BlTb{} $[\BlTblo,\BlTbhi]$ & No. For $\tau^2$-bench the weakest component raises success on every scale (Table~\ref{tab:scale}); flexible-level curvature imprecise (Section~\ref{sec:inside}) \\
\addlinespace
(R2) Market at least as convex as production & Same components and scale (Table~\ref{tab:scale}): price curvature exceeds production curvature on all four scales; price at or below production in a share \ScPlePct{} of independent draws on percentiles (\ScPleSh, \ScPleRaw, \ScPleLz{} on the other scales) & Not rejected on any scale; levels scale-dependent \\
\addlinespace
(R3) Entry bites on entrant's strong skills & Strong-skill displacement \EvStrB{} (SE \EvStrSe{} by model, \EnFamSSe{} by family), weak \EvWkB{} (\EvWkSe); strong-minus-weak difference \WkDiff{} (SE \WkDiffSe{} by model, \EnFamDSe{} by family; \EnClFamD{}, SE \EnClFamDSe, without AIME 2025 and LiveCodeBench); random skill sets: $p=\WkPermD$ & Not rejected for challenger entry; strong-skill effect robust but runs mainly through $\tau^2$-bench; contrast marginal under family clustering; not detected for frontier launches \\
\addlinespace
(R4) Rival-relative value & Usage: within-$R^2$ \McUseRmc{} for $MC_j$ vs.\ \McUseRmean{} for own level; own level insignificant once both enter; within models, usage follows category-relevant rival-relative contribution in well-mapped categories (\TmISM, $p=\TmISMP$) but not across all categories ($p=\TmIMP$) & Not rejected where benchmarks match the use (Section~\ref{sec:mech}) \\
\addlinespace
(R5) Ordering by buyer type & Flexible-level: applications \AfUF{} (labs used) and \AfAF{} (all models) vs.\ prices \PrAcr; non-linear: \ApAll{} vs.\ \RhoH, $\Pr^*[\rho_{\rm app}\le\rho_{\rm price}]=\PAppLePrice$. Concentrated non-coding applications (non-linear) \PoConcNC{} & Not rejected; ordering holds in point estimates with the labs used, not with all models, and is imprecise; generalist single-homers not observed directly \\
\bottomrule
\end{tabular}
\begin{tablenotes}[flushleft]\footnotesize
\item \textit{Notes:} Restrictions as stated in Section~\ref{sec:restrictions}. Flexible-level estimates from Tables~\ref{tab:baseline} and~\ref{tab:scale}; non-linear bootstrap shares from the joint bootstrap of Table~\ref{tab:pooled}; entry estimates from Table~\ref{tab:events} and the long-difference permutation of Section~\ref{sec:mech}; rival-relative contribution from Table~\ref{tab:mech}.
\end{tablenotes}
\end{threeparttable}
\end{table}

\emph{Structural estimates.} Table~\ref{tab:struct} reports the structural model of Section~\ref{sec:general}. In month $t$, a share $\pi$ of demand is matched task by task, choosing among the offered models with logit shares $w_{jkt}\propto\exp[(P_{jk}+x_j'\gamma+\lambda_{\ell(j)}-\kappa\log p_{jt})/\tau]$ for each task type $k$; the remaining $1-\pi$ are generalist single-homers with shares based on average success $\bar P_j$. Success probabilities are $P_{jk}=s_{jk}^\theta G_j^{1-\theta}$ on percentile scores, $\lambda$ are lab effects and $\tau=\sigma/v$; the predicted token share is fitted by fractional maximum likelihood to monthly OpenRouter shares. Across bootstrap draws the data trade off a high bottleneck weight and a high routing share against low values of both, and the likelihood is nearly flat between them. In the lock-in counterfactual ($\pi=0$), \StRealloc\% of tokens move across models, away from dispersed profiles (change in log share per unit of profile dispersion \StDsd), and measured welfare growth falls from \StWfEst\% to \StWfLock\% per year. Because $\pi$ is not identified, these counterfactual figures only illustrate the model at the point estimate and should not be read as estimates of the effect of lock-in. Markups implied by the remark in Section~\ref{sec:model} are essentially uncorrelated with observed list prices (correlation \StMkCorr): list prices are driven mostly by costs, brand and pricing strategy that the logit model does not capture, so the paper does not rely on the supply side.

\begin{table}[htbp]\centering
\small
\caption{Structural estimates of the task-routing model}\label{tab:struct}
\begin{threeparttable}
\begin{tabular}{lcc}
\toprule
Parameter / object & Estimate & 95\% CI \\
\midrule
$\theta$: task-specific bottleneck weight & 1.00 & [0.02, 1.00] \\
$\tau=\sigma/v$: matching noise & 0.144 & [0.08, 1.27] \\
$\kappa$: price coefficient (quality units) & 0.073 & [0.03, 0.64] \\
$\pi$: share of routing / specialised demand & 0.99 & [0.00, 1.00] \\
\addlinespace\multicolumn{3}{l}{\textit{Implied revealed curvature}}\\
Generalist single-homers, $\tilde\rho_S=\theta^2$ ($r=0$) & 1.00 & \\
Routing / specialised buyers, $\tilde\rho_M$ & 4.33 & [0.00, 6.89] \\
Market, $\tilde\rho_S+\pi(\tilde\rho_M-\tilde\rho_S)$ & 4.30 & [0.00, 6.20] \\
\addlinespace\multicolumn{3}{l}{\textit{Lock-in counterfactual ($\pi=0$)}}\\
Share of tokens reallocated across models & 4.4\% & \\
Change in log share per unit of profile dispersion & \ensuremath{-}2.85 & \\
Welfare growth, estimated $\pi$ (\% per year) & 42.6 & \\
Welfare growth, lock-in (\% per year) & 41.0 & \\
\addlinespace\multicolumn{3}{l}{\textit{Untargeted check (markups, Section~\ref{sec:model})}}\\
Correlation of implied log markup with log list price & \ensuremath{-}0.05 & \\
\bottomrule
\end{tabular}
\begin{tablenotes}[flushleft]\footnotesize
\item \textit{Notes:} Fractional maximum likelihood on monthly OpenRouter token shares across the full-component models offered in each month (2455 model-months, 226 models, 14 months), with lab effects and open-weights and reasoning indicators. Success probabilities $P_{jk}=s_{jk}^\theta G_j^{1-\theta}$ on percentile scores. Implied curvature from Propositions~\ref{prop:single}--\ref{prop:mix} at the median model. Welfare: trend of expected surplus (inclusive values) divided by the price coefficient. Intervals: bootstrap over models (100 draws).
\end{tablenotes}
\end{threeparttable}
\end{table}

\emph{Measured progress.} Table~\ref{tab:index} and Figure~\ref{fig:index} report the price and welfare indices summarised in Section~\ref{sec:index}. Over July 2024--November 2026 the composite and estimated-CES price indices fall by \PDxAA\% and \PDxEst\% per year. The welfare index grows by \WFAA\% per year with the composite, \WFEst\% with the estimated CES and \WFMin\% with the minimum; an inclusive value chained over models offered in consecutive months, which captures only gains on models already available, grows by just \WCAA\% per year, so almost all measured welfare growth comes from the entry of new models. The welfare levels rest on a small price elasticity ($|\hat\alpha|=\AlphaD$), which scales all price-equivalent figures.

\begin{table}[htbp]\centering
\scriptsize
\caption{Measured AI progress under alternative capability aggregators (\% per year)}\label{tab:index}
\begin{threeparttable}
\begin{tabular}{lrrrr}
\toprule
Quality aggregate & Price index & Price index & Frontier quality & Welfare \\
 & 2025-09--2026-11 & 2024-07--2026-11 & (price-equiv.) & (price-equiv.) \\
\midrule
AA composite (raw mean) & \ensuremath{-}16.7 & \ensuremath{-}27.8 & 6.4 & 27.8 \\
Additive percentile, $\rho$ = 1 & \ensuremath{-}16.8 & \ensuremath{-}28.2 & 5.5 & 20.2 \\
Estimated CES, $\rho$ = 1.88 & \ensuremath{-}16.7 & \ensuremath{-}29.4 & 6.0 & 18.8 \\
Estimated CES, free weights, $\rho$ = 3.65 & \ensuremath{-}17.0 & \ensuremath{-}27.9 & 16.8 & 6.2 \\
Cobb-Douglas, $\rho$ = 0 & \ensuremath{-}15.9 & \ensuremath{-}25.5 & 4.6 & 17.9 \\
CES, $\rho$ = \ensuremath{-}5 & \ensuremath{-}7.5 & \ensuremath{-}14.1 & 1.5 & \ensuremath{-}6.4 \\
Weakest link (min) & \ensuremath{-}6.8 & \ensuremath{-}13.4 & 1.6 & \ensuremath{-}7.3 \\
\bottomrule
\end{tabular}
\begin{tablenotes}[flushleft]\footnotesize
\item \textit{Notes:} Annualised log-linear trends. Price index: month coefficients of a time-dummy hedonic regression with lab fixed effects and open-weights/reasoning controls. Frontier quality: $\hat\beta\times$ trend of the month's maximum $\log V$ among offered models. Welfare: trend of the logit inclusive value over offered models divided by $|\hat\alpha|=0.38$, i.e. the equivalent uniform price cut; demand quality slopes are re-estimated for each aggregator.
\end{tablenotes}
\end{threeparttable}
\end{table}
\FigIndex

\emph{Price response and welfare.} The welfare index scales with $1/|\alpha|$ and the capability coefficient is re-estimated for each $\alpha$. Table~\ref{tab:alpha} reports it for $\alpha$ between $-0.4$ and $-2.5$. With the CES at the point estimate of the flexible price curvature, welfare growth ranges from \AgPtLo\% to \AgPtHi\% per year across the grid (composite: \AgAaLo\% to \AgAaHi\%); the weakest-link index lies \AgMinLo--\AgMinHi{} points a year below the composite at every $\alpha$. The levels are sensitive to the price response; at every $\alpha$ the composite gives the fastest growth and the weakest link by far the slowest.

\begin{table}[htbp]\centering
\scriptsize
\caption{Welfare growth under alternative price responses}\label{tab:alpha}
\begin{threeparttable}
\begin{tabular}{lcccccc}
\toprule
Aggregator & $\alpha=-0.38$$^*$ & $\alpha=-0.40$ & $\alpha=-0.75$ & $\alpha=-1.00$ & $\alpha=-1.50$ & $\alpha=-2.50$ \\
\midrule
Composite (raw mean) & 27.8 & 28.0 & 28.4 & 27.0 & 24.6 & 24.0 \\
CES, lower end & 19.8 & 20.3 & 23.9 & 23.8 & 22.7 & 22.7 \\
CES, point & 18.0 & 18.5 & 22.7 & 22.7 & 21.8 & 22.6 \\
CES, upper end & 13.9 & 14.4 & 19.2 & 19.2 & 18.1 & 18.2 \\
Additive & 20.2 & 20.6 & 24.3 & 24.2 & 23.2 & 23.7 \\
Cobb-Douglas & 17.9 & 18.4 & 22.3 & 22.3 & 21.3 & 20.9 \\
Weakest link & \ensuremath{-}7.3 & \ensuremath{-}6.6 & 0.5 & 1.6 & 0.8 & \ensuremath{-}4.5 \\
\addlinespace
\multicolumn{7}{l}{\textit{Difference from the composite, percentage points per year}}\\
CES, point & \ensuremath{-}9.8 & \ensuremath{-}9.5 & \ensuremath{-}5.6 & \ensuremath{-}4.3 & \ensuremath{-}2.9 & \ensuremath{-}1.4 \\
Cobb-Douglas & \ensuremath{-}9.9 & \ensuremath{-}9.6 & \ensuremath{-}6.1 & \ensuremath{-}4.7 & \ensuremath{-}3.3 & \ensuremath{-}3.1 \\
Weakest link & \ensuremath{-}35.1 & \ensuremath{-}34.6 & \ensuremath{-}27.9 & \ensuremath{-}25.4 & \ensuremath{-}23.9 & \ensuremath{-}28.5 \\
\bottomrule
\end{tabular}
\begin{tablenotes}[flushleft]\footnotesize
\item \textit{Notes:} Annualised growth of the logit inclusive value (Section~\ref{sec:index}), in percent per year, for the within-model estimate $\hat\alpha=-0.38$ (marked $^*$) and a grid of imposed price coefficients. For each $\alpha$, the capability coefficient is re-estimated from usage with category-month and lab effects. CES aggregators at the lower end, point estimate and upper end of the flexible price curvature (0.44, 2.24, 4.20).
\end{tablenotes}
\end{threeparttable}
\end{table}

\begin{table}[htbp]\centering
\scriptsize
\caption{Free-weight CES estimates}\label{tab:weights}
\begin{threeparttable}
\begin{tabular}{lccccc}
\toprule
Component & Hedonic $\hat w$ & 95\% CI & Usage $\hat w$ & $\tau^2$ $\hat w$ & TB-Hard $\hat w$ \\
\midrule
MMLU-Pro & 0.257 & [0.000, 0.940] & 0.000 & 0.002 & 0.004 \\
GPQA Diamond & 0.002 & [0.000, 0.034] & 0.000 & 0.271 & 0.001 \\
Humanity's Last Exam & 0.088 & [0.000, 0.239] & 0.000 & 0.014 & 0.525 \\
LiveCodeBench & 0.000 & [0.000, 0.001] & 0.000 & 0.000 & 0.000 \\
SciCode & 0.544 & [0.001, 0.998] & 0.000 & 0.000 & 0.255 \\
AIME 2025 & 0.000 & [0.000, 0.002] & 0.000 & 0.003 & 0.000 \\
IFBench & 0.001 & [0.000, 0.001] & 0.000 & 0.710 & 0.001 \\
AA-LCR (long context) & 0.002 & [0.000, 0.160] & 0.194 & 0.000 & 0.212 \\
tau2-bench (agentic tool use) & 0.084 & [0.001, 0.350] & 0.325 & -- & -- \\
Terminal-Bench Hard (agentic coding) & 0.022 & [0.000, 0.387] & 0.480 & -- & -- \\
\midrule
$\hat\rho$ & 3.65 & [1.87, $+\infty$] & 11.12 & \ensuremath{-}1.50 & 2.57 \\
\bottomrule
\end{tabular}
\begin{tablenotes}[flushleft]\footnotesize
\item \textit{Notes:} Weights on the simplex estimated jointly with $\rho$ by concentrated NLS (small ridge penalty on the log-odds of the weights). Hedonic: equation of Table~\ref{tab:hedonic}; interval from the model bootstrap. Usage: two-step demand equation of Table~\ref{tab:demand}. Agentic columns: the eight non-agentic components explaining each agentic score (Table~\ref{tab:mult}).
\end{tablenotes}
\end{threeparttable}
\end{table}
\begin{table}[htbp]\centering
\small
\caption{Demand estimates under alternative treatments of price}\label{tab:cf}
\begin{threeparttable}
\begin{tabular}{lccc}
\toprule
Estimator & $\hat\alpha$ (SE) & First-stage $F$ & $\hat\rho$ \\
\midrule
Two-step (within-model $\alpha$), lab FE & \ensuremath{-}0.38 (0.13) & -- & 1.39 \\
Two-step, family FE & \ensuremath{-}0.38 (0.13) & -- & 1.01 \\
Control function, differentiation IVs & 0.52 (0.29) & 1.6 & 2.17 \\
OLS (price exogenous) & \ensuremath{-}0.21 (0.08) & -- & 0.98 \\
\bottomrule
\end{tabular}
\begin{tablenotes}[flushleft]\footnotesize
\item \textit{Notes:} All rows: log weekly tokens with category-month fixed effects, open-weights, reasoning and log-age controls; lab fixed effects unless noted. Instruments in the control-function row: number of other labs' models within 0.10 of own mean percentile capability, number of own-lab models, and the sum of rival capability, all in the month. $F$: cluster-robust Wald statistic of the excluded instruments divided by their number.
\end{tablenotes}
\end{threeparttable}
\end{table}
\begin{table}[htbp]\centering
\scriptsize
\caption{Measured progress: components}\label{tab:indexfull}
\begin{threeparttable}
\begin{tabular}{lcccc}
\toprule
Aggregate & $\hat\beta$ hedonic & Mean quality & $\hat\beta_d$ demand (SE) & Welfare, quality only \\
\midrule
AA composite (raw mean) & 1.71 & 30.3 & 1.71 (0.38) & 24.9 \\
Additive percentile, $\rho$ = 1 & 1.42 & 30.7 & 1.22 (0.29) & 16.0 \\
Estimated CES, $\rho$ = 1.88 & 1.57 & 30.7 & 1.30 (0.32) & 15.2 \\
Estimated CES, free weights, $\rho$ = 3.65 & 1.93 & 30.7 & 1.20 (0.31) & 3.4 \\
Cobb-Douglas, $\rho$ = 0 & 1.14 & 28.2 & 0.99 (0.24) & 13.5 \\
CES, $\rho$ = \ensuremath{-}5 & 0.34 & 11.5 & 0.30 (0.08) & \ensuremath{-}6.9 \\
Weakest link (min) & 0.30 & 10.6 & 0.28 (0.08) & \ensuremath{-}7.5 \\
\bottomrule
\end{tabular}
\begin{tablenotes}[flushleft]\footnotesize
\item \textit{Notes:} Mean quality: $\hat\beta\times$ trend of the mean $\log V$ across offered models, \% per year. Welfare, quality only: inclusive-value trend holding the price term out, divided by $|\hat\alpha|$. $\hat\alpha=-0.385$ (SE 0.133) from within-model price changes.
\end{tablenotes}
\end{threeparttable}
\end{table}

Table~\ref{tab:weights} reports the free-weight estimates. Individual weights are poorly determined: bootstrap intervals for most hedonic weights span from near zero to large values, because weights and curvature are partly substitutable. Table~\ref{tab:cf} compares demand estimators. The control function \citep{petrintrain2010} with differentiation instruments has a first-stage $F$ of \FDcf{} and a positive price coefficient, which is why the main text uses the within-model estimate of $\alpha$; the curvature estimates are similar across estimators (\RhoDcf{} with the control function, \RhoDols{} with OLS). Table~\ref{tab:indexfull} reports the slopes behind Table~\ref{tab:index}.

\section{Data construction}\label{app:data}

The AA archive consists of Wayback Machine captures of AA's leaderboard, models and home pages, at most one per day, from 16 January 2024 to 25 October 2026, and daily snapshots of AA's free API from 24 October to 4 November 2026, parsed into model-level records with benchmark scores, the composite index and prices. Captures are not available on every day, mostly in 2024. AA's headline blended price weighted input and output tokens 3:1 until May 2026, when it began to include cached input; where the 3:1 blend is not reported we compute it from the listed input and output prices, so all prices in the panel use the same 3:1 weights. The monthly panel keeps, for each month, the last snapshot that lists at least 90\% of the month's models. Model identifiers are AA's internal identifiers; OpenRouter models are matched to AA through a crosswalk between OpenRouter model slugs and AA slugs. OpenRouter weekly category tokens come from its Data API (weekly rankings by category) and are summed to months and divided by the number of weeks observed. Model age is months since AA's reported release date. Lab is AA's creator field; model family is the creator plus the first two tokens of the model name with parenthetical variants removed. The whole pipeline, from the raw snapshots to every table, figure and number in the text, is scripted. The scripts build the monthly and application panels; estimate production, price, usage and application-choice curvatures with their family-level bootstrap intervals; run the measurement-error, mechanism, entry, per-task cost, structural, task-matching and price-index analyses and the robustness checks; and write every reported number directly into the manuscript, so no estimate is transcribed by hand. The mapping from OpenRouter use categories to AA components used in the within-model task-matching test (Table~\ref{tab:taskmatch}) was written down before that test was estimated. The replication package, containing the code and the pre-specified mapping, is available from the authors upon request. Serving-cost covariates (median output speed, context window, active parameters) are medians over the archive's snapshots of each model. Per-task costs use each model's median input and output token counts for AA's Intelligence Index battery.

\emph{Application panel.} We list OpenRouter application pages in the Wayback CDX index (URLs of the form \nolinkurl{openrouter.ai/apps/<slug>}), keep one capture per application and month, download the raw capture and parse the server-rendered \texttt{appModelAnalytics} block, which contains the date, the model identifier and the application's tokens for each of its top models (usually 20) in the current month. Archived payloads are gzip-encoded and are decompressed before parsing. Model identifiers are OpenRouter permaslugs and are matched to AA through the same crosswalk as the category data. Category badges on each page (for example ``Coding Agents'') classify applications. Application pages in this URL form are archived from April 2026; earlier captures use a different URL form and are not used.

\end{document}